\documentclass[12pt]{article}
\usepackage[T1]{fontenc}
\usepackage[utf8]{inputenc}
\usepackage{microtype}
\usepackage[a4paper,margin=1in]{geometry}
\usepackage{setspace}
\usepackage[sc]{mathpazo}
\microtypesetup{expansion=false,nopatch=footnote}
\usepackage{amsmath,amsthm,mathrsfs,mathtools,bm,amssymb}
\usepackage{dsfont}
\usepackage{booktabs,tabularx,array}
\usepackage{enumitem}
\usepackage{tikz}
\usepackage{flafter}
\usepackage{needspace}
\usepackage{xcolor}
\usepackage[authoryear,round]{natbib}
\usepackage{ragged2e}
\usepackage{tocloft}
\usepackage{etoc}
\usepackage{comment}
\usepackage{aliascnt}
\usepackage{titlesec}
\usepackage{hyperref}
\usepackage[nameinlink,noabbrev]{cleveref}

\definecolor{linkblue}{RGB}{30,70,120}
\hypersetup{
  colorlinks=true,
  linkcolor=linkblue,
  citecolor=linkblue,
  urlcolor=linkblue,
  pdfauthor={Elena Pisanelli and Federico Vaccari},
  pdfkeywords={harassment, mobbing, fragmented accountability, evidence linkage, workplace competition, organizational design},
  pdftitle={The Organization of Harassment}
}
\setlist{nosep,leftmargin=*}
\ifdefined\pdfmapfile
  \pdfmapfile{}
  \pdfmapfile{+cm.map}
  \pdfmapfile{+cmextra.map}
  \pdfmapfile{+symbols.map}
  \pdfmapfile{+dstroke.map}
  \pdfmapfile{+pazo.map}
  \pdfmapfile{+fpls.map}
  \pdfmapfile{+pdftex35.map}
\fi

\newtheorem{proposition}{Proposition}

\newaliascnt{lemma}{proposition}
\newtheorem{lemma}[lemma]{Lemma}
\aliascntresetthe{lemma}

\newaliascnt{corollary}{proposition}
\newtheorem{corollary}[corollary]{Corollary}
\aliascntresetthe{corollary}

\newaliascnt{theorem}{proposition}

\aliascntresetthe{theorem}

\newaliascnt{assumption}{proposition}
\newtheorem{assumption}[assumption]{Assumption}
\aliascntresetthe{assumption}

\crefname{supplement}{supplement}{supplementary sections}
\Crefname{supplement}{Supplement}{Supplementary sections}
\crefname{proposition}{proposition}{propositions}
\Crefname{proposition}{Proposition}{Propositions}
\crefname{lemma}{lemma}{lemmas}
\Crefname{lemma}{Lemma}{Lemmas}
\crefname{corollary}{corollary}{corollaries}
\Crefname{corollary}{Corollary}{Corollaries}
\crefname{theorem}{theorem}{theorems}
\Crefname{theorem}{Theorem}{Theorems}
\crefname{assumption}{assumption}{assumptions}
\Crefname{assumption}{Assumption}{Assumptions}
\newcommand*{\bracelabel}[2]{\substack{\text{#1}\\\text{#2}}}
\newcommand{\E}{\mathbb{E}}

\newcommand{\Cov}{\operatorname{Cov}}
\newcommand{\ind}{\mathds{1}}
\newcommand{\dd}{\mathrm{d}}

\newcommand{\argmax}{\operatorname*{arg\,max}}

\newcommand{\afront}{a^{D}}

\titleformat{\section}[block]
  {\normalfont\large\scshape\filcenter}
  {\thesection.}
  {1em}
  {}

\titleformat{\subsection}[block]
  {\normalfont\normalsize\scshape\filcenter}
  {\thesubsection.}
  {1em}
  {}

\title{\textsc{The Organization of Harassment}}
\author{Elena Pisanelli\thanks{Department of Economics, University of Bergamo.\\Email: \texttt{elena.pisanelli@unibg.it}.} \and Federico Vaccari\thanks{Corresponding author. Department of Economics, University of Bergamo.\\Email: \texttt{vaccari.econ@gmail.com}.}}
\date{}

\begin{document}
\maketitle

\begin{abstract}
When establishing misconduct requires at least two records naming the same person, sharing the harassment among colleagues lowers their combined expected sanction. Then, higher penalties can backfire by inducing recruitment and increasing total harassment. By contrast, linking records of misconduct against the same target discourages recruitment without altering the expected sanction for acting alone, provided that the employer can establish who organized the harassment. Because recruitment lowers the cost of driving out a rival, more accurate performance assessments in promotion contests can induce incumbents to recruit perpetrators, and reduce the chances of promoting stronger candidates.


\bigskip


\end{abstract}


\thispagestyle{empty}


\clearpage
\pdfbookmark[1]{Contents}{article-contents}
\begingroup
\singlespacing
\hypersetup{linkcolor=black}
\etocsettagdepth{introduction}{subsection}
\etocsettagdepth{main}{subsection}
\etocsettagdepth{appendix}{none}
\etocsettagdepth{supplement}{none}
\tableofcontents
\endgroup
\clearpage

\etocdepthtag.toc{introduction}

\section{Introduction}
\label{sec:introduction}

Suppose that a worker wants a rival to quit her job, and plans to exclude her from two important meetings. Why would she ask a colleague to arrange the second exclusion? The rival misses the same meetings either way, and a colleague who gains nothing from her departure may want a favor in return.

Consider what an investigator would find. If the perpetrator acts alone, then the evidence---e.g., the two invitation lists---may establish that she repeatedly excluded her rival. If instead a colleague arranges the second exclusion, then each list implicates a different person. An employer who requires at least two records against the same person may be unable to substantiate either charge. The resulting reduction in expected sanctions can pay for the colleague's help.\footnote{If the mistreatment persists and the targeted worker has difficulty defending herself, it can amount to workplace bullying whether it comes from one colleague or several \citep{einarsenetal2020,GlambekEtAl2020}. Our notion of harassment includes mobbing and bullying.}

This paper studies how the rules for establishing misconduct affect who participates in it, and how employers can reduce harassment by setting procedures for evidence evaluation. A worker, the \emph{organizer}, benefits if a colleague quits her job. To this end, she chooses how much harassment to undertake, and whom to recruit. Of course, accomplices must be compensated for the costs of engaging in these
activities, including the expected sanctions. Recruitment can pay because sharing a given amount of misconduct can lower the group's combined expected sanction. The procedure by which the employer evaluates
evidence affects both the extent of harassment and the number of perpetrators involved in it.

We compare combinations of two rules to evaluate the same evidence. Under \emph{individual corroboration},  two different records must flag the same perpetrator. Under \emph{joint corroboration}, records naming different workers can establish a pattern of conduct against the same target. To sanction the organizer for the pattern, the employer must separately establish her responsibility. An employer can expand the use of joint corroboration, for instance, by devoting more resources to a central office authorized to investigate conduct across departments.

Suppose that the employer can establish responsibility, and that targets with access to protected reporting can file a complaint. Our first result is that a more frequent use of joint review weakly reduces both the number of participants and, more importantly, total harassment. For a perpetrator acting alone, both rules impose exactly the same expected sanction at every level of conduct. When successive recruits are weakly more costly, it suffices to make the first accomplice unprofitable. Whether the employer should go that far depends on the relative cost of joint review.

Larger groups of perpetrators have more to lose from joint review at any given level of harassment. They also tend to choose more harassment, which makes it more likely that investigators will find two usable records. These effects reinforce each other, and explain why joint review deters recruitment even after groups can adjust how much they harass the target. 

Our second result is that a higher penalty can increase harassment even when the evidence rule remains fixed. Compare the probability of a finding for a pair of accomplices against that for a lone perpetrator, each at their chosen level of harassment. If the pair faces a finding less often, then the higher penalty makes acting alone relatively less convenient. In our benchmark with constant marginal benefits, a pair expands harassment to such an extent that it faces a finding more often. Diminishing returns can reverse that ranking. A higher penalty can then induce the organizer to recruit and expose the target to more harassment.

The option to recruit accomplices also affects the returns to rewarding merit. In promotion contests, improving the accuracy of performance assessments naturally helps the stronger candidate if she stays. However, it also makes her departure more valuable to her rivals. We show an example in which the same improvement raises expected output when the rival must act alone, whereas it lowers it when she can recruit accomplices. This reversal occurs even when the two candidates value promotion equally.

Finally, we allow for the cost of filing a complaint and the risk of retaliation. A group can then divide its conduct to keep the target from filing. More frequent joint reviews can prompt an organizer who already recruits to add another accomplice. Once joint review deters recruitment altogether, however, further increases preserve that outcome. Complaints can rise or fall when recruitment ends, and so assessing the effects of a reform requires information on workers who leave without reporting.

\paragraph{Related literature.}
In \citet{Basu2003}, workers differ in the premium that they require to accept a risk of harassment. Allowing employers to offer such jobs can lower wages, even in jobs free of harassment. In \citet{FariaEtAl2012}, an administrator harasses a tenured professor to induce her to quit.\footnote{Linking Swedish survey responses to employment records, \citet{FolkeRickne2022} find that workers who reported sexual harassment by a colleague were more likely to change workplaces.} We ask when a perpetrator who wants to damage a colleague will recruit others who have no interest in that outcome.

Likewise, \citet{Sawyer2015} argues that a bully can spread risk by involving others.\footnote{\citet{Leymann1996} describes sustained hostile treatment of a worker by one or several people. \citet{Salin2003} separates motives for bullying from conditions that make it less costly.} \citet{Dillbary2013} shows how sharing liability for a fixed injury can make misconduct worthwhile for several people.\footnote{In the defamation example of \citet[p.~1077]{Dillbary2017}, publication becomes profitable once two sponsors agree to share the damages.} In our model, the organizer compensates each accomplice for her expected sanction. Merely transferring liability to an accomplice would leave the organizer's costs unchanged. Dividing the conduct can also reduce the probability of a finding against anyone.

The level and type of enforcement can affect the number of people engaged in misconduct. In \citet{PoretTejedo2006}, stricter enforcement can induce incumbents to admit competitors, offsetting the reduction in individual supply. In \citet{MansourEtAl2006}, stronger deterrence can increase both the number of gangs and total illicit output. In \citet{AcconciaEtAl2014}, leniency can encourage an accomplice to testify against the organizer.\footnote{Leniency also reduces the wage she requires. \citet[p.~111, n.~20]{PoretTejedo2006} observe that dividing sales among employees may reduce a trafficker's expected penalties. A cooperating employee can still implicate her in the whole operation. In \citet{BaccaraBarIsaac2008}, incriminating information helps members of a criminal organization to sustain cooperation, but the capture of one member can expose the others.} By contrast, here records naming different workers can establish a pattern even if no accomplice testifies. Our comparison of evidence rules identifies a way to discourage participation while holding the expected sanction for acting alone fixed.

In \citet{ChengHsiaw2022}, a victim may stay silent if she doubts that other victims will report. \citet{LeeSuen2020} show how repeat offending can lend credibility to an allegation. In \citet{ChassangPadro2019}, an intervention can reveal that someone reported the wrongdoer, making retaliation easier. \citet{PeiStrulovici2020} study how assessing several allegations against the same defendant affects offending and witness reporting. We study evidence against different workers who share the same target. The organizer of misconduct knows which records will count together when deciding whom to involve.

Stronger contestants can attract more sabotage \citep{chen2003} and may opt out of promotion contests \citep{Muenster2007}. In \citet{GuertlerEtAl2013}, disclosing interim performance lets contestants identify and sabotage the leader. In our setting, workers already know who is more productive. However, a better assessment of workers' productivity or quality changes the value of inducing the stronger worker to quit via harassment. The effect on expected output can change direction when the organizer has the option to recruit.

\paragraph{Synopsis.} \Cref{sec:core} presents the model and discusses its assumptions. \Cref{sec:analysis_main} studies recruitment, evidence rules and penalties. \Cref{sec:applications} examines reporting and promotions. \Cref{sec:implications} relates the predictions to workplace records. \Cref{sec:conclusion} discusses further results and concludes.


\etocdepthtag.toc{main}
\section{The model}
\label{sec:core}

A worker, the \emph{organizer}, gains $\beta>0$ if a colleague, the \emph{target}, leaves the workplace. She can harass the target alone or recruit \emph{accomplices}, who have no stake in the target's departure. There are $N\geq1$ potential participants, including the organizer. The \emph{employer} chooses evidentiary rules. All players are risk-neutral.

\paragraph{Recruitment and conduct.}
The employer first announces its rule for assessing complaints. The organizer then chooses whom to approach. An offer to worker $\ell$ specifies an assignment $\overline x_\ell\in[0,1]$ and a fixed payment that is conditional on compliance. Both parties can verify compliance. We assume that the organizer can commit to the payment and that it also faces no binding financing constraint.

A worker who refuses to participate earns a normalized payoff of zero. Instead, a worker who accepts incurs a fixed participation cost. The organizer instead bears the coordination cost. Let $\Gamma_n$ denote the minimum total cost of participation and coordination for a coalition of size $n\in\{1,\ldots,N\}$ consisting of the organizer and $n-1$ accomplices. Acting alone entails no recruitment cost, so $\Gamma_1=0$. For $1\leq n<N$, the cost of adding an accomplice, $\gamma_n\coloneqq\Gamma_{n+1}-\Gamma_n$, is nonnegative and weakly increasing in $n$.

The organizer ($\ell=1$) and her recruits simultaneously choose their conduct $x_\ell\in[0,1]$ at cost $\chi x_\ell$, where $\chi\geq0$. We cap exposure at one by scaling contributions proportionally whenever the actions sum to more than one. Participant $\ell$'s contribution and the target's total exposure are
\[
\eta_\ell=\frac{x_\ell}{\max\left\{1,\sum_{j=1}^n x_j\right\}},
\]
\[
\eta=\sum_{\ell=1}^n\eta_\ell\in[0,1].
\]
We call harassment \emph{mobbing} when at least two contributions are positive. At zero exposure, no one is active.


\paragraph{Reporting and departure.}
The target's \emph{attachment}, $\theta\sim U[0,1]$, is the value of staying relative to leaving in the absence of harassment. Independently of $\theta$, the target has access to protected reporting with probability $\rho\in[0,1]$. The participants know both distributions. Only the target observes her attachment and whether she has access to protected reporting.

After observing $\eta$, the target can leave for a payoff of zero, or alternatively stay silent and get a payoff of  $\theta-\eta$. With protected access, she can also file a costless complaint. By doing so, she can stay for $\theta$ regardless of the investigation's outcome. She stays when indifferent, and remains silent at zero exposure. At positive exposure, a protected target files and stays. An unprotected target leaves if and only if $\theta<\eta$. Therefore, the probability of departure is $(1-\rho)\eta$.

\paragraph{Evidence and sanctions.}
A complaint triggers an investigation. The employer draws two records. Each record flags participant $\ell$ with probability $\eta_\ell$, but contains no usable trace with probability $1-\eta$. Conditional on conduct, record draws are independent of one another and of the target's attachment and reporting access. A finding comes with an expected monetary sanction of $\lambda/2$, where $\lambda\geq0$.

Under \emph{individual corroboration}, the punishment of misconduct requires that both records must flag the same participant, who pays the sanction. Under \emph{joint corroboration}, also called \emph{target-level corroboration}, both records must document misconduct against the same target, but they may name different participants. Then, the employer sanctions the organizer if it can separately establish her responsibility for the pattern. We assume that it can always do so in the benchmark.

The employer uses joint corroboration with probability $\alpha\in[0,1]$, i.e., the announced \emph{linkage share}, and individual corroboration otherwise. The choice of standard is independent of conduct and the records. Conditional on an investigation, the probabilities of individual and joint corroboration are, respectively,
\[
q_{\mathrm I}=\sum_{\ell=1}^n\eta_\ell^2
\qquad\text{and}\qquad
q_{\mathrm P}=\eta^2.
\]

\Needspace{8\baselineskip}
\paragraph{Payoffs and equilibrium.}
Let $\widetilde\beta\coloneqq(1-\rho)\beta-\chi$ be the net return per unit of exposure, and $\Lambda\coloneqq\rho\lambda$ the enforcement scale weighted by the probability of investigation at positive exposure. Write $\kappa\coloneqq(1-\alpha)\Lambda$ for \emph{individual accountability} and $\tau\coloneqq\alpha\Lambda$ for \emph{pattern accountability}.

As usual, payments among participants cancel out. For a least-cost coalition with $\sum_\ell x_\ell\leq1$, the joint private payoff at $\boldsymbol\eta=(\eta_1,\ldots,\eta_n)$ is
\begin{equation}
\pi_n(\boldsymbol\eta)=\widetilde\beta\eta
-\frac{\kappa}{2}\sum_{\ell=1}^{n}\eta_\ell^2
-\frac{\tau}{2}\eta^2-\Gamma_n.
\label{eq:core:payoff}
\end{equation}
The promised payment covers the recruit's participation cost, her effort cost $\chi\overline x_\ell$, and the expected individual sanction on her assignment, $\kappa\overline x_\ell^2/2$. The organizer may add a nonnegative premium. The recruit receives the payment only if $x_\ell=\overline x_\ell$.

We use subgame-perfect equilibrium. At indifference, a worker accepts the offer and carries out her assignment. \Cref{app:recruitment} shows that the organizer can attain the maximum joint payoff by offering zero premiums. The equilibrium coalition size and misconduct contributions satisfy
\begin{equation}
(n^*,\boldsymbol\eta^*)\in
\argmax_{\substack{1\leq n\leq N,\ n\in\mathbb N\\
                   \eta_\ell\geq0,\ \sum_{\ell=1}^n\eta_\ell\leq1}}
\pi_n(\boldsymbol\eta).
\label{eq:core:equilibrium}
\end{equation}
The organizer breaks ties in favor of the smallest coalition, then the lowest exposure, and finally the lowest total before the cap applies.

\subsection{Discussion of the model}
\label{sec:model-discussion}

\paragraph{Exposure and reporting.}
One perpetrator may exclude the target from meetings, and another may interfere with her assignments. We measure both acts by the extent to which they reduce the target's value of staying in the job. Dividing a given exposure $\eta$ among more workers leaves the probability of departure and the total effort cost, $\chi\eta$, unchanged. The organizer never needs to assign more than one unit in total, and scaling a higher total down to one preserves exposure and expected sanctions, while weakly reducing effort costs.

The employer can protect the target while it investigates her complaint, even if it never establishes who was responsible.\footnote{Articles 9 and 10 of the International Labour Organization's Violence and Harassment Convention address prevention, safe complaint procedures, protection from retaliation, and remedies \citep{ILO1902019}. See also \citet{ChassangPadro2019} on protection for reporting.} At positive exposure, all protected targets file, so the probability of a complaint is $\rho$. Since attachment is uniform, a fraction $\eta$ of unprotected targets quit the job. Thus, each unit of exposure brings the organizer an expected benefit of $(1-\rho)\beta$.\footnote{If relief succeeds independently with probability $s\in(0,1]$ and the target can leave if it fails, filing raises her expected payoff by $s\min\{\theta,\eta\}$ (relative to her best alternative). Almost every target with access still files when the exposure is positive. The probability of departure is $(1-\rho s)\eta$, and that of filing and then leaving is $\rho(1-s)\eta$. The recruitment analysis applies with the corresponding net return. The welfare analysis assumes $s=1$. \Cref{sec:reporting-choice} considers costly or risky filing.}

\Needspace{6\baselineskip}
\paragraph{What the records establish.}
We call the joint use of records concerning the same target \emph{evidence linkage}. Two records naming different workers can corroborate misconduct only under a joint review process. The probability of drawing such a pair is
\[
q_{\mathrm P}-q_{\mathrm I}=2\sum_{j<k}\eta_j\eta_k.
\]
If the organizer acts alone, then both standards yield a finding with probability $\eta^2$ conditional on investigation. By contrast, if she shares the same total equally with an accomplice, then the probability falls to $\eta^2/2$ under individual corroboration, and remains $\eta^2$ under joint corroboration.

Two records may prove that different colleagues have excluded the target from meetings, without revealing who actually organized such exclusions. Finding a message instructing both colleagues to exclude the target may instead establish who gave the order, without proving that either colleague has actually followed it. To hold the organizer responsible for a pattern of misconduct, the employer needs both the corroboration of harassment and some separate evidence that she orchestrated it. \Cref{sec:link:attribution} allows this separate evidence to be unavailable.

\paragraph{Joint investigative capacity.}
Why would an employer randomize between two standards for establishing misconduct? Of course, the employer need not literally toss a coin to make such decisions. Deterministic procedures for assigning complaints can generate the same uncertainty from the workers' perspective. Even when workers know the procedure, they may be unable to predict which evidentiary standard will apply to their conduct.

Consider, for instance, an employer whose local investigators assess each worker's conduct separately, whereas a central office reviews the same two records jointly. When a complaint arrives, the employer automatically refers it to the central office if one of its investigators is available. Otherwise, a local investigator takes the case.

By setting the central office's staffing budget before recruitment, the employer determines the probability $\alpha$ that the office can take a new case. Uncertainty arises from fluctuations in the volume of other complaints, which we assume are independent of conduct and of the records in the case at hand. Workers know $\alpha$ before recruitment but learn who will investigate only after the target files a complaint.\footnote{Several other institutional arrangements can give rise to such uncertainty. For example, an employer may assign complaints in rotation to investigative teams, only some of which are authorized to assess records jointly; it may contract with an external firm specializing in collective harassment to investigate the first $K$ complaints received each quarter, leaving subsequent complaints to local investigators; or, a disciplinary panel may be authorized to establish a pattern of misconduct only when its membership includes a qualified specialist. Alternatively, an independent office may undertake joint reviews of all complaints received during unannounced audit periods. In each example, the employer can influence the probability of joint corroboration through its choice of institutional arrangements.}

What matters for deterrence is the probability of joint review that workers anticipate when deciding whether to participate. If, for instance, the organizer knew before recruitment that complaints originating from her department were always handled locally, she would face $\alpha=0$, regardless of the employer's overall referral rate.

\paragraph{Commitment and the cost of review.}
By committing to a joint review process, the employer can reduce the organizer's incentive to share the conduct among several workers. Once a complaint arrives, the conduct has already occurred, and the target has already secured protection. Under the welfare criterion in \Cref{sec:policy:welfare}, sanctions are transfers. An employer that could freely choose at that point would prefer individual review if it saved even a small expense.

We assume that the employer can bind itself in advance. In the example, referral is automatic, and the investigators have final authority to apply the prescribed standard and impose sanctions. The employer pays in advance to keep investigators available to establish responsibility across departments. It bears this cost even if the procedure deters all recruitment. The cost, $C(\alpha)$, can also include losses from erroneous findings when investigators link unrelated incidents in other cases.

We ask which linkage share is optimal within this class of procedures. The employer assigns cases before examining the records and holds reporting protection and the sanction per finding fixed. We can thus vary the incentive to recruit at a fixed expected sanction for acting alone.

\paragraph{Who bears the sanction?}
Each participant faces an expected individual sanction of $\kappa\eta_\ell^2/2$. The organizer also faces an expected sanction of $\tau\eta^2/2$ for the pattern. Together, these give the group's expected sanction in \cref{eq:core:payoff},
\[
\frac{\Lambda}{2}\bigl[(1-\alpha)q_{\mathrm I}+\alpha q_{\mathrm P}\bigr]
=\frac{\kappa}{2}\sum_{\ell=1}^{n}\eta_\ell^2+\frac{\tau}{2}\eta^2.
\]
A lone perpetrator faces the same expected sanction, $\Lambda\eta^2/2$, at every linkage share. At zero exposure, there are no complaints and no sanctions. In the benchmark, the employer could give risk-neutral participants the same incentives by applying both standards in every case and weighting the individual and pattern sanctions by $1-\alpha$ and $\alpha$, respectively. In \Cref{sec:reporting-choice}, the probability of a finding also affects the target's decision to file.

An accomplice has no direct stake in the target's departure. An increase in her expected sanction raises the payment she requires by exactly the same amount. Thus, the organizer bears the cost of sanctions imposed on her recruits as well as her own. The target's losses do not enter the group's payoff. Monetary sanctions are a private cost to the group even when the employer treats them as transfers in its welfare calculation.

\paragraph{Recruitment contracts.}
Suppose that the organizer offers to cover an evening shift for the colleague who sends out meeting invitations. She can check the invitation list herself even if the employer lacks a second record corroborating the exclusion. The colleague must also be able to count on the favor once she has sent the invitations.\footnote{\citet[p.~257]{PosnerWeyl2014} discuss the difficulty of verifying a purchased vote under a secret ballot. Here, a worker who can collect the reward regardless of performance can avoid the cost of acting. If she discloses a message directing the exclusion, the employer can use it as evidence of the organizer's role. \citet{ImmordinoEtAl2020} study how leniency for members who disclose information affects a criminal group's choice between a hierarchy and a partnership.}

One reason to honor the promise is that the two workers regularly exchange shifts. Reneging saves the organizer the cost of covering one shift but may cost her the benefit of future exchanges. If that loss exceeds the saving, she has reason to keep her word. We take the ability to commit as given. We express compensation in money. The same analysis applies to favors when the parties can adjust their size and their value to the recipient equals their cost to the organizer.

The organizer need only be able to promise the compensation required for the optimal assignments. Larger promises cannot raise her payoff above the maximum joint surplus. For example, if the most she can credibly offer is one shift, an assignment is feasible only if that shift compensates the recruit for joining, carrying it out and bearing the risk of a sanction. A higher penalty could put the required compensation beyond reach. Our comparisons assume that this constraint does not bind.

Participation and coordination costs can differ across workers. Since any group of a given size can undertake the same conduct, the organizer can choose the least costly group of that size. A positive premium makes acceptance and compliance strictly optimal. As premiums fall to zero, the organizer's payoff approaches the maximum joint payoff.


\section{Analysis}
\label{sec:analysis_main}


\subsection{Fragmentation and recruitment}
\label{sec:analysis}

We call the division of conduct across separately accountable participants \emph{fragmentation}. When the participants divide a given total, two records are less likely to name the same person than if the organizer supplies it all. The saving in expected sanctions can change both the organizer's chosen exposure and her willingness to pay an accomplice.

Fix total exposure at $\eta$. Equal division minimizes the sum of squared individual contributions. With $n$ participants, their combined expected sanction under individual accountability is then $\kappa\eta^2/(2n)$. The organizer still bears the expected sanction $\tau\eta^2/2$ under pattern accountability. Write $a_n=\tau+\kappa/n$ for the coefficient in the combined sanction $a_n\eta^2/2$. The largest payoff a group of size $n$ can earn before recruitment costs is
\begin{equation}
G_n=\max_{0\leq\eta\leq1}\left\{\widetilde\beta\eta-\frac{a_n}{2}\eta^2\right\}.
\label{eq:core:gross-value}
\end{equation}
Let $\eta_n$ denote the chosen total, $\eta_{\ell,n}$ the contribution of participant $\ell$, and $\Pi_n=G_n-\Gamma_n$ the optimized payoff after recruitment costs. To see how group size affects conduct before exposure reaches its cap, suppose $\kappa>0$ and
\begin{equation}
0<\widetilde\beta<a_N=\tau+\frac{\kappa}{N}.
\label{eq:core:interiority}
\end{equation}
Because $a_n\geq a_N$, each group chooses positive conduct below the cap. The comparison of evidence rules in \Cref{sec:linkage} allows the cap to bind.\footnote{For a given coalition, $0<\widetilde\beta<a_n$ suffices for an interior solution. \Cref{prop:app:capped} gives the bounded solution, including zero conduct and zero accountability.}

\begin{proposition}
\label{prop:core:fragmentation}
Suppose that $\kappa>0$ and \cref{eq:core:interiority} holds. Each coalition has a unique optimal allocation and divides its conduct equally. Total exposure, each participant's contribution, and the optimized payoff are
\begin{align}
\eta_n&=\frac{\widetilde\beta}{a_n}=\frac{\widetilde\beta n}{\kappa+\tau n},
\label{eq:core:eta-n}\\
\eta_{\ell,n}&=\frac{\eta_n}{n}=\frac{\widetilde\beta}{\kappa+\tau n},
\label{eq:core:eta-person}\\
\Pi_n&=\frac{\widetilde\beta\eta_n}{2}-\Gamma_n
=\frac{\widetilde\beta^2}{2a_n}-\Gamma_n.
\label{eq:core:value}
\end{align}
Holding the net return and both accountability coefficients fixed, adding a participant strictly raises the target's total exposure and weakly lowers each participant's contribution. The individual contribution falls strictly if and only if $\tau>0$.
\end{proposition}

The gain from an accomplice has two parts. First, the organizer can deliver the exposure she would choose alone at a lower expected sanction. Dividing that conduct equally with an accomplice halves their combined individual sanction without changing the exit probability, the real cost of conduct, or the pattern sanction. Second, the organizer can profitably increase the target's exposure. At the exposure the organizer would choose alone, the marginal return after effort costs just covers the marginal sanction. Sharing lowers the marginal individual sanction at that exposure, making an increase in conduct worthwhile.

Whether each participant contributes less as the group grows depends on pattern accountability. With $\tau=0$, each participant contributes $\widetilde\beta/\kappa$ at every size. With $\tau>0$, a larger total also raises the marginal pattern sanction the organizer bears. Total exposure then grows less than in proportion to group size. The target experiences more harassment even as each participant contributes less.

To decide whether to add an accomplice, the organizer compares two coalitions, each at its own optimal exposure. Expanding from $n$ to $n+1$ participants increases the payoff before recruitment costs by $\Delta_n=G_{n+1}-G_n$ and costs $\gamma_n$. The larger coalition earns a strictly higher payoff if and only if $\Delta_n>\gamma_n$. When both groups choose interior conduct, \cref{eq:core:value} gives $G_n=\widetilde\beta\eta_n/2$. The gross gain from the additional participant is
\begin{equation}
\Delta_n
=\frac{\widetilde\beta}{2}\left(\eta_{n+1}-\eta_n\right)
=\frac{\widetilde\beta^2\kappa}
{2(\kappa+\tau n)[\kappa+\tau(n+1)]}.
\label{eq:core:delta}
\end{equation}

\begin{proposition}
\label{prop:core:recruitment}
Suppose that $\kappa>0$, \cref{eq:core:interiority} holds, and incremental recruitment costs are weakly increasing. Let $\ind\{\Delta_n>\gamma_n\}$ equal one if the gross gain from adding an accomplice exceeds her cost, and zero otherwise. Then, the selected coalition has size
\begin{equation}
n^*=1+\sum_{n=1}^{N-1}\ind\{\Delta_n>\gamma_n\}.
\label{eq:core:nstar}
\end{equation}
The gross gain from adding a participant strictly decreases with group size if $\tau>0$ and is constant if $\tau=0$. Within the interior region, a higher net return weakly increases the selected size, and higher pattern accountability weakly reduces it, holding the other parameters fixed. If no incremental cost falls and the new increments remain weakly increasing in size, the organizer selects a weakly smaller group.
\end{proposition}

The additions counted in \cref{eq:core:nstar} are consecutive. Successive gains weakly decline and successive costs weakly rise. Once an addition earns at most its cost, no later addition can raise the organizer's payoff. Thus, whenever an accomplice is available, the organizer acts alone exactly when the gross gain from the first accomplice is at most her cost.\footnote{With $\tau=0$, the interior gain from each accomplice is $\widetilde\beta^2/(2\kappa)$. If every addition costs the same, the organizer either recruits everyone or acts alone. A binding cap can support an intermediate size. \Cref{app:core} proves both propositions.} The employer can change that first recruitment decision by changing which records corroborate a finding, even at a fixed level of reporting protection and a fixed sanction per finding.

\subsection{Linking evidence across perpetrators}
\label{sec:linkage}

An employer can change which records count together or change the penalty for a finding. Allowing two records naming different workers to corroborate a complaint leaves the expected sanction for a lone perpetrator unchanged at every level of conduct. Raising the penalty increases that sanction at every positive level of conduct when the target has a positive probability of reporting.

\paragraph{Pattern assessment at fixed solo accountability.}

Hold reporting access $\rho$, the enforcement scale $\lambda$, the private value of exit, and the costs of conduct and recruitment fixed. Increase the share $\alpha$ of investigations that use target-level corroboration. When the organizer acts alone, any pair of usable records names her and supports a finding under either standard. Her sanction schedule $\Lambda\eta^2/2$ and the net return $\widetilde\beta$ are unchanged. For a group that divides conduct equally among $n$ members, the coefficient $a_n=\tau+\kappa/n$ in \cref{eq:core:gross-value} becomes
\[
a_n(\alpha)=\Lambda\left(\alpha+\frac{1-\alpha}{n}\right).
\]
For $n>1$, an increase in $\alpha$ raises the group's expected sanction at every positive total it divides equally.

\begin{proposition}
\label{prop:link:linkage}
Suppose that $\Lambda>0$ and a coalition of size $n$ incurs a fixed recruitment cost $\Gamma_n\geq\Gamma_1=0$. First consider a positive net return $\widetilde\beta$. The coalition chooses total conduct $\eta_n=\min\{\widetilde\beta/a_n(\alpha),1\}$. For $\alpha<1$, equal division is uniquely optimal. As linkage increases, each coalition's chosen total weakly decreases and each multi-person coalition's optimized value strictly decreases. The gross gain from each additional recruit strictly decreases and reaches zero at full linkage. The selected coalition size and the target's total exposure both weakly decrease, including when the cap binds.

At $\alpha=1$, every coalition chooses the solo total, and all divisions of that total yield the same payoff. The rule selecting the smaller coalition at a tie gives the solo outcome. If $\widetilde\beta\leq0$, the organizer chooses zero conduct at every linkage share.
\end{proposition}

Increasing linkage costs a larger coalition more than a smaller one. At a given total exposure, a pair of usable records occurs with the same probability at every size. When $n$ participants divide the conduct equally, the records in such a pair name different people with probability $1-1/n$. These are precisely the pairs that corroborate the conduct only under the target-level standard. A larger coalition also chooses weakly greater total exposure, which makes usable pairs at least as likely. Adjusting conduct at an interior optimum has no first-order effect on the coalition's payoff, and a coalition constrained by the cap keeps its conduct fixed until the cap ceases to bind. The larger coalition loses more from a small increase in linkage in either case.

When groups of sizes $n$ and $n+1$ both choose interior conduct, the gross value of size $n$ is $\widetilde\beta\eta_n/2$. The gain from the next recruit is
\begin{equation}
\Delta_n(\alpha)
=\frac{\widetilde\beta^2(1-\alpha)}
{2\Lambda[1+\alpha(n-1)][1+\alpha n]} .
\label{eq:link:delta-alpha}
\end{equation}
If $0<\widetilde\beta<\Lambda/N$, every size chooses interior conduct at every linkage share. The ratio of group to solo intensity is then $n/[1+\alpha(n-1)]$. For a multi-person coalition, this ratio falls from $n$ under individual corroboration to one under full linkage.\footnote{\Cref{app:proof:linkage} also covers the case in which the cap holds conduct fixed as the return to recruitment falls.}

\paragraph{Beyond two records.}
How much of this argument relies on the quadratic sanction generated by two records? Suppose individual review assesses each contribution $x$ according to a strictly convex schedule $\varphi(x)$ with $\varphi(0)=0$, and joint review applies the same schedule to the total. When a group of size $n$ optimally divides conduct equally, the envelope theorem gives its marginal loss from an increase in linkage,
\[
 -\frac{\partial \Pi_n}{\partial\alpha}=
 \Lambda\left[
 \underbrace{\varphi(\eta_n)}_{\bracelabel{assessment of}{the pattern}}
 -
\underbrace{n\varphi(\eta_n/n)}_{\bracelabel{sum of individual}{ assessments}}.
\right]
\]

The loss is zero for a lone organizer. At any positive exposure, the difference in brackets increases with group size. For a group of two or more, it also increases with exposure. When each person’s cost including sanctions is strictly convex, sharing the work among more people lowers the marginal cost of increasing exposure. Larger groups therefore choose more harassment at an interior optimum. Both effects make them lose more from joint review. \Cref{prop:general:generality} establishes the comparison for concave benefits under these conditions. Increasing linkage then reduces the payoff advantage of every larger group over every smaller one.

\paragraph{The minimum linkage that prevents recruitment.}

Let $\bar\alpha$ be the smallest linkage share at which the organizer acts alone. The gross gain from adding a participant weakly decreases with group size, even when some groups reach the conduct cap. If successive recruits cost weakly more, each later recruit offers at most the first recruit's gain and costs at least as much. It suffices to compare the gain from the first recruit with her cost.

\begin{proposition}
\label{prop:link:minimum}
Suppose that $N\geq2$, $\Lambda>0$, and incremental recruitment costs are nonnegative and weakly increasing. Whether or not conduct reaches its cap, the organizer acts alone if and only if the optimized gross gain from the first recruit is at most $\gamma_1$. She recruits at least one accomplice for $\alpha<\bar\alpha$ and acts alone for $\alpha\geq\bar\alpha$. If $0<\widetilde\beta\leq\Lambda/2$, the threshold is
\begin{equation}
\bar\alpha=\max\left\{\frac{\widetilde\beta^2-2\Lambda\gamma_1}{\widetilde\beta^2+2\Lambda\gamma_1},0\right\}.
\label{eq:link:alpha-bar}
\end{equation}
\end{proposition}

Under the conditions for \cref{eq:link:alpha-bar}, individual corroboration already prevents recruitment if $\gamma_1\geq\widetilde\beta^2/(2\Lambda)$. If the first recruit costs nothing, the organizer strictly prefers recruiting at every share below one. At an interior threshold the first recruit's gross gain equals her cost, and the organizer acts alone under the tie rule. Every share strictly above that threshold makes acting alone strictly preferable to any group with an accomplice. With a costless first recruit and a positive net return, even full linkage leaves the organizer indifferent about adding her. Holding the other primitives fixed, a higher net return raises an interior threshold, and a higher enforcement scale or recruitment cost lowers it.\footnote{\Cref{app:robustness:capped} gives the comparison for the remaining net returns.}

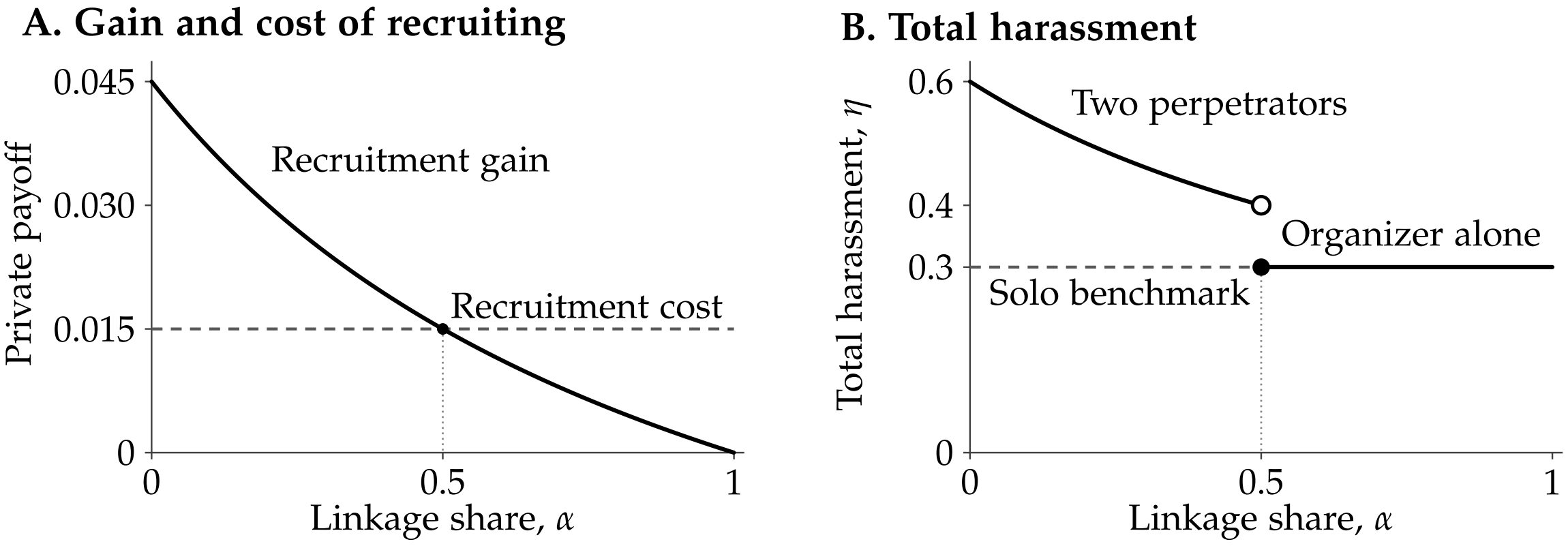
\begin{figure}[htbp]
\centering
\begin{tikzpicture}[
  x=1cm,y=1cm,
  every node/.style={font=\footnotesize,inner sep=1.5pt},
  axis/.style={draw=black!75,line width=.45pt},
  tick/.style={draw=black!75,line width=.45pt},
  selected/.style={draw=black,line width=1.15pt,line cap=round},
  fixed/.style={draw=black!65,dash pattern=on 3pt off 2.3pt,line width=.8pt},
  guide/.style={draw=black!48,densely dotted,line width=.5pt},
  heading/.style={font=\small\bfseries,anchor=west,inner sep=0pt}
]
\begin{scope}
  \node[heading] at (-1.27,4.14) {A. Gain and cost of recruiting};
  \draw[axis] (0,3.8) -- (0,0) -- (5.75,0);
  \foreach \v/\t in {0/0,1.2/0.015,2.4/0.030,3.6/0.045}{
    \draw[tick] (-.065,\v) -- (0,\v);
    \node[anchor=east] at (-.10,\v) {$\t$};
  }
  \foreach \x/\t in {0/0,2.825/0.5,5.65/1}{
    \draw[tick] (\x,0) -- (\x,-.065);
    \node[anchor=north] at (\x,-.10) {$\t$};
  }
  \node[rotate=90] at (-1.25,1.93) {Private payoff};
  \node at (2.825,-.67) {Linkage share, $\alpha$};
  \draw[guide] (2.825,.02) -- (2.825,1.20);
  \draw[fixed] (0,1.2) -- (5.65,1.2);
  \draw[selected] plot[domain=0:1,samples=81,variable=\a]
    ({5.65*\a},{3.6*(1-\a)/(1+\a)});
  \fill (2.825,1.2) circle[radius=1.6pt];
  \node[anchor=south west] at (1.10,2.57) {Recruitment gain};
  \node[anchor=south east] at (5.60,1.24) {Recruitment cost};
\end{scope}
\begin{scope}[shift={(7.94,0)}]
  \node[heading] at (-1.27,4.14) {B. Total harassment};
  \draw[axis] (0,3.8) -- (0,0) -- (5.75,0);
  \foreach \v/\t in {0/0,1.8/0.3,2.4/0.4,3.6/0.6}{
    \draw[tick] (-.065,\v) -- (0,\v);
    \node[anchor=east] at (-.10,\v) {$\t$};
  }
  \foreach \x/\t in {0/0,2.825/0.5,5.65/1}{
    \draw[tick] (\x,0) -- (\x,-.065);
    \node[anchor=north] at (\x,-.10) {$\t$};
  }
  \node[rotate=90] at (-1.13,1.93) {Total harassment, $\eta$};
  \node at (2.825,-.67) {Linkage share, $\alpha$};
  \draw[guide] (2.825,.02) -- (2.825,1.8);
  \draw[fixed] (0,1.8) -- (2.825,1.8);
  \draw[selected] plot[domain=0:.5,samples=41,variable=\a]
    ({5.65*\a},{3.6/(1+\a)});
  \draw[selected] (2.825,1.8) -- (5.65,1.8);
  \draw[black,fill=white,line width=.9pt] (2.825,2.4) circle[radius=2.4pt];
  \fill (2.825,1.8) circle[radius=2.4pt];
  \node[anchor=south west] at (.92,3.12) {Two perpetrators};
  \node[anchor=south east] at (5.60,1.85) {Organizer alone};
  \node[anchor=north west] at (.13,1.75) {Solo benchmark};
\end{scope}
\end{tikzpicture}
\caption{Evidence linkage and recruitment. Panel A compares the gross gain from the first recruit with her cost. Panel B shows the target's exposure under the selected coalition (solid) and under the solo option when the organizer recruits (dashed). At $\alpha=0.5$ the organizer acts alone. Exposure falls from a left-hand limit of $0.4$ (open point) to $0.3$ (filled point). Parameters are $N=2$, $\widetilde\beta=0.3$, $\Lambda=1$, and $\gamma_1=0.015$.}
\label{fig:linkage}
\end{figure}

In \Cref{fig:linkage}, the organizer gives up the accomplice when half of all investigations use target-level corroboration. Harassment falls at that share and remains positive. \Cref{sec:policy:welfare} compares this reduction with the cost of reaching the threshold.

\subsubsection{Establishing the organizer's responsibility}
\label{sec:link:attribution}

Corroborating a pattern against the target does not necessarily establish who organized it. Suppose separate evidence establishes the organizer's responsibility with probability $p_{\mathrm A}\in[0,1]$ conditional on a usable pair under target-level review. For now, this probability is the same across all conduct profiles, whether the records name one person or two. If attribution succeeds, the employer charges the organizer. If it fails, two records naming the same person still support a charge against her. Two records naming different people support no charge.

The probability that a usable pair leads to a pattern charge against the organizer is $\alpha p_{\mathrm A}$. The individual and pattern coefficients become $\Lambda(1-\alpha p_{\mathrm A})$ and $\Lambda\alpha p_{\mathrm A}$, respectively. Both the recruitment contract and the coalition's payoff use $\alpha p_{\mathrm A}$ in place of $\alpha$. If $\bar\alpha>0$, then preventing recruitment requires $\alpha p_{\mathrm A}\geq\bar\alpha$. The minimum share is $\bar\alpha/p_{\mathrm A}$ when $p_{\mathrm A}\geq\bar\alpha$. If $p_{\mathrm A}<\bar\alpha$, then the organizer strictly prefers recruiting even when every investigation uses target-level review. If $\bar\alpha=0$, then individual review already prevents recruitment.

Once the organizer chooses to act alone, stronger linkage preserves that choice even when attribution depends on how much each contributed. Hold the evidence distribution fixed at each conduct profile as linkage changes, and suppose that the organizer can implement the joint payoff, for instance by verifying the full profile and reimbursing each recruit's expected sanction. Target-level review supports a charge whenever individual review does and may also support a charge on a cross-person pair. Then, increasing linkage weakly raises the expected sanction for each profile while leaving solo sanctions unchanged. Even after each coalition adjusts its conduct, its payoff advantage over acting alone can only fall. Two groups that both recruit can lose different amounts relative to acting alone, and the larger group can become more attractive.

With certain attribution, full linkage removes the sanction saving from division because a given total exposure produces two usable records with the same probability however many people contribute. If division makes two usable records less likely, counting every cross-person pair can still leave a saving. In the benchmark, division also leaves real costs and the target's departure probability unchanged. Recruitment can remain profitable if splitting effort lowers its real cost or if the target is more likely to leave when several people supply the same total.\footnote{\Cref{app:generality} examines nonlinear costs and benefits.}

\subsubsection{Raising the penalty at a fixed evidence rule}
\label{sec:severity}

Suppose the employer raises the penalty per finding while keeping the evidence rule and access to reporting fixed. At a given positive exposure, dividing conduct equally between two workers makes a finding less likely whenever some investigations use individual corroboration. But the pair may also choose more harassment. Which effect dominates?

Take $N=2$, fix $\rho\in(0,1)$ and $\alpha<1$, and vary $\lambda$ alone. The enforcement scale $\Lambda=\rho\lambda$ then rises in proportion to the penalty per finding. Write $b=(1+\alpha)/2$. Conditional on investigation, the probability of a finding at exposure $\eta$ is $\eta^2$ for the organizer alone and $b\eta^2$ for a pair that divides the conduct equally.

In this subsection, allow attachment to have a continuously differentiable distribution function $F$ on $[0,1]$, with $F(0)=0$. Attachment remains independent of reporting access. The return before sanctions and recruitment costs is
\[
 R(\eta)=(1-\rho)\beta F(\eta)-\chi\eta.
\]
Assume $R$ is concave with $R'(0)>0$. The gross payoff $G_n$ in \cref{eq:core:gross-value} now has $R(\eta)$ in place of $\widetilde\beta\eta$. The two coincide under uniform attachment.

\begin{proposition}
\label{prop:severity}
At a fixed evidence rule, raising the penalty weakly reduces harassment at each coalition size. For $\Lambda>0$, the gross gain from recruitment $\Delta_1=G_2-G_1$ satisfies
\begin{equation}
2\cdot \frac{\partial\Delta_1}{\partial\Lambda}
= 
\underbrace{\eta_1^2}_{\bracelabel{solo finding}{probability}}
-
\underbrace{b\eta_2^2}_{\bracelabel{pair finding}{probability}},
\label{eq:severity:gain}
\end{equation}
where each probability is conditional on investigation and evaluated at the corresponding optimal exposure.

Suppose further that $R$ is strictly concave and $R'(1)<0$. For every sufficiently small $\gamma_1>0$, the organizer acts alone at low penalties and recruits as the penalty rises past a first threshold. Total exposure jumps up at this threshold even though conduct at each fixed size strictly decreases with the penalty. At sufficiently high penalties the organizer acts alone again.
\end{proposition}

The organizer compensates an accomplice for her expected sanction. The organizer therefore bears the cost of a finding against either worker. Since changes in conduct have no first-order effect on either optimized payoff, a higher penalty favors recruitment precisely when the pair faces a finding less often than the lone organizer, each at its chosen exposure.

With uniform attachment and both choices interior, the pair expands exposure by a factor of $1/b$. Its probability of a finding is then $1/b$ times the solo probability, and recruitment becomes less attractive as the penalty rises. The cap can limit this expansion. For example, under individual corroboration a pair at the cap faces a finding with probability $1/2$. If the solo organizer chooses exposure between $1/\sqrt{2}$ and one, the pair harasses more and faces a finding less often.

With diminishing returns, both groups can be close to the same interior maximizer of $R$ when penalties are low. Sharing then lowers the probability of a finding even after the pair adjusts its conduct. As the penalty rises, the saving can cover the cost of recruiting.

\begin{figure}[htbp]
\centering
\begin{tikzpicture}[
 axis/.style={black!85,line width=0.55pt},
 guide/.style={black!45,line width=0.55pt,densely dotted},
 chosen/.style={black,line width=1.05pt},
 other/.style={black!65,line width=0.8pt,dash pattern=on 3pt off 2pt},
 every node/.style={font=\footnotesize,inner sep=1pt}]
\path[use as bounding box] (0,-1.02) rectangle (15.48,4.24);
\foreach \left/\heading in {0/{A. Incentive to recruit},7.85/{B. Total harassment}}{
  \begin{scope}[shift={(\left,0)}]
    \node[anchor=west,font=\small\bfseries] at (0,4.03) {\heading};
    \begin{scope}[shift={(-0.705,0)},x=2.86cm,y=1cm]
      \draw[axis] (0.75,3.54) -- (0.75,0) -- (2.75,0);
      \foreach \x in {1,1.5,2,2.5}{
        \draw[axis] (\x,0)--++(0,-2pt) node[below=2pt] {$\x$};
      }
      \foreach \x in {1,2}{\draw[guide] (\x,0)--(\x,3.54);}
    \end{scope}
    \node at (4.30,-0.77) {Penalty per finding, $\lambda/2$};
  \end{scope}
}
\node[rotate=90] at (0.17,1.77) {Gain relative to cost};
\node[rotate=90] at (8.02,1.77) {Total harassment, $\eta$};
\begin{scope}[shift={(-0.705,0)},x=2.86cm,y=1cm]
  \foreach \y/\tick in {0.15/0.92,1.25/0.96,2.35/1.00,3.45/1.04}{
      \draw[axis] (0.75,\y)--++(-2pt,0) node[left=2pt] {$\tick$};
  }
  \draw[other] (0.75,2.35)--(2.75,2.35);
  \draw[chosen] plot[domain=0.75:2.75,samples=140,variable=\x]
      (\x,{2.35+27.5*(6*\x/((1+\x)*(2+\x))-1)});
  \foreach \x in {1,2}{\fill (\x,2.35) circle[radius=1.55pt];}
  \node at (1.5,1.83) {Recruit};
  \node at (2.38,3.01) {Act alone};
\end{scope}
\begin{scope}[shift={(7.145,0)},x=2.86cm,y=1cm]
  \foreach \y/\tick in {0/0.10,1.15/0.20,2.30/0.30,3.45/0.40}{
    \draw[axis] (0.75,\y)--++(-2pt,0) node[left=2pt] {$\tick$};
  }
  \foreach \lo/\hi in {0.75/1,2/2.75}{
    \draw[chosen] plot[domain=\lo:\hi,samples=60,variable=\x]
      (\x,{11.5*(1/(2*(1+\x))-0.1)});
    \draw[other] plot[domain=\lo:\hi,samples=60,variable=\x]
      (\x,{11.5*(1/(2+\x)-0.1)});
  }
  \draw[chosen] plot[domain=1:2,samples=70,variable=\x]
      (\x,{11.5*(1/(2+\x)-0.1)});
  \draw[other] plot[domain=1:2,samples=70,variable=\x]
      (\x,{11.5*(1/(2*(1+\x))-0.1)});
  \foreach \x in {1,2}{
    \draw[fill=white,line width=0.75pt] (\x,{11.5*(1/(2+\x)-0.1)}) circle[radius=2pt];
    \fill (\x,{11.5*(1/(2*(1+\x))-0.1)}) circle[radius=1.75pt];
  }
  \node at (1.56,3.04) {Two perpetrators};
  \node at (1.43,0.45) {Organizer alone};
\end{scope}
\end{tikzpicture}
\caption{A higher penalty under individual corroboration. Panel A plots $\Delta_1/\gamma_1$. The organizer recruits when the curve lies above the dashed line at one. In Panel B, solid curves show the chosen exposure and dashed curves the alternative. At each threshold the organizer acts alone (filled point) and forgoes the pair's higher exposure (open point). Here $N=2$, $\alpha=0$, $\rho=1/2$, $\beta=2$, $\chi=1$, $\gamma_1=1/48$, and $F(\theta)=(3\theta-\theta^2)/2$.}
\label{fig:severity}
\end{figure}
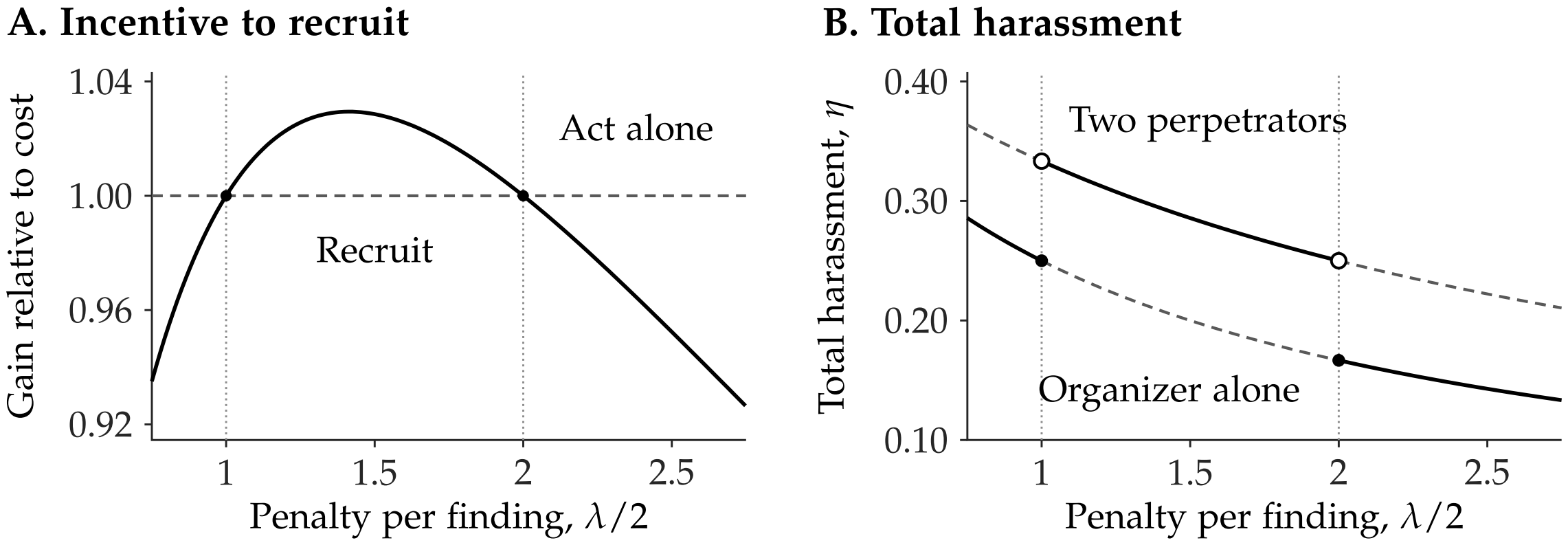

\Cref{fig:severity} illustrates this case under individual corroboration. Here $F(\theta)=(3\theta-\theta^2)/2$ and $R(\eta)=(\eta-\eta^2)/2$. The organizer recruits precisely when $1<\lambda/2<2$. As the penalty rises through one, exposure jumps from $1/4$ to $1/3$. At the switch, the conditional probability of a finding falls from $1/16$ to $1/18$. The target faces a third more harassment even though each participant does less than the organizer previously did alone.

\Needspace{5\baselineskip}
\Cref{app:severity:fixed-rule} proves \Cref{prop:severity}, gives the exact condition for a jump under uniform attachment, and derives the example. \Cref{app:proof:induced} considers a different policy. Increasing individual accountability $\kappa$ at a fixed $\tau>0$ raises the penalty per finding and lowers the linkage share $\alpha=\tau/(\kappa+\tau)$. This joint change can induce recruitment even with uniform attachment and both choices interior.


\subsubsection{When preventing recruitment is worth its cost}
\label{sec:policy:welfare}

Return to uniform attachment. The employer may prefer a less costly evidence rule even when it can prevent recruitment. In \Cref{fig:linkage}, using target-level corroboration in half of all investigations prevents recruitment. Any smaller positive share reduces harassment within the two-person coalition compared with individual corroboration. To compare these policies, consider one potential accomplice and hold reporting protection and the sanction per finding fixed. Assume the employer can establish the organizer's responsibility whenever it corroborates the pattern.

In evaluating the policy, the employer counts losses to the target, losses to others from her departure, and the real resources used for conduct and recruitment. An unprotected target who stays bears the loss $\eta$. If she leaves, she gives up her attachment $\theta$, and her departure imposes an additional social loss of $A-1$, where $A\geq1$. This loss can include forgone output. Under uniform attachment, those with $\theta<\eta$ leave and the others stay. Averaging over all unprotected targets gives an expected loss, including the cost to others from departures, of $h_A(\eta)=A\eta-\eta^2/2$. Protected targets receive relief. Adding the time or effort spent on conduct gives a loss of
\[
H(\eta,\rho)=(1-\rho)h_A(\eta)+\chi\eta.
\]
Recruiting the accomplice adds the real participation and coordination cost $\gamma_1$. Compensation and monetary sanctions are transfers. The employer assigns no social gain to the organizer's private interest in the target's departure.

Let $C(\alpha)$ be the continuous, strictly increasing cost of choosing linkage share $\alpha$. It can include resources devoted to review and losses from erroneous findings. For example, the same rule may govern other investigations in which no misconduct occurred. Two spurious records naming different employees could corroborate a pattern against a common target. The employer can incur costs in responding to that erroneous finding even if it sanctions no individual.

\begin{proposition}
\label{prop:supp:design-frontier}
Fix $(\rho,\lambda)$. Denote solo conduct by $\eta_1$ and conduct with an accomplice by $\eta_2(\alpha)$. The smallest share that prevents recruitment, $\bar\alpha$, uniquely minimizes social loss among policies that prevent recruitment. If $\gamma_1>0$ and $\bar\alpha>0$, the threshold is a strict local minimum of social loss over all linkage shares. Loss falls by at least $\gamma_1$ from its limit immediately below the threshold. At the given protection and enforcement levels, $\bar\alpha$ is globally optimal if and only if, for every $\alpha<\bar\alpha$,
\begin{equation}
C(\bar\alpha)-C(\alpha)
\;\leq\;
H(\eta_2(\alpha),\rho)-H(\eta_1,\rho)+\gamma_1.
\label{eq:policy:prevention}
\end{equation}
If $0<\bar\alpha<1$, $0<\widetilde\beta<\rho\lambda/2$, and $\gamma_1>0$, the threshold falls as reporting protection increases at fixed enforcement scale and as enforcement scale increases at fixed protection, holding the other primitives fixed.
\end{proposition}

At a positive threshold the organizer is indifferent, and the tie rule selects acting alone. This saves the real cost of recruiting and can also reduce the target's exposure. If both groups reach the conduct cap, the drop in loss equals the recruitment cost saved. Further linkage leaves solo conduct unchanged and costs the employer more.\footnote{If an indifferent organizer recruited, a positive recruitment cost would still allow the employer to make solo conduct strictly preferable by choosing a share just above a positive threshold. In that case the costs of policies that prevent recruitment would approach their infimum without attaining it. With a costless first recruit and a positive net return, even full linkage only makes the organizer indifferent.}

To decide whether to pay for enough linkage to prevent recruitment, the employer must compare the threshold with every lower share. In \cref{eq:policy:prevention}, the left side is the additional review cost relative to a lower share. The right side is the reduction in losses from conduct and exit, plus the real resources saved by avoiding recruitment. A lower share is preferable if the extra cost of reaching the threshold exceeds these savings.

In the example in \Cref{fig:linkage}, let $C(\alpha)=0.005\alpha+\psi\alpha^2/2$ with $\psi=0.5$.\footnote{The remaining parameters are $\rho=0.5$, $\lambda=2$, $\beta=0.8$, $\chi=0.1$, and $A=1.5$.} Omitting reporting and enforcement costs common to all shares, the best share that permits recruitment is about $0.386$ and gives social loss $0.375$. Just below the $0.5$ threshold, the loss approaches $0.380$. At the threshold, exposure drops from a left-hand limit of $0.4$ to $0.3$, and the organizer incurs no recruitment cost. The loss falls to $0.298$, below the minimum of $0.375$ attainable with recruitment.

Raising the quadratic cost coefficient $\psi$ from $0.5$ to $2$ makes the review more expensive for the employer while leaving the organizer's choice at each share unchanged. The loss at the threshold rises to $0.485$, above the $0.435$ attainable at zero linkage. The threshold remains a strict local minimum, but the employer prefers a share at which the organizer recruits.


\section{Applications}
\label{sec:applications}


\subsection{When the target decides whether to report}
\label{sec:reporting-choice}

In our benchmark, a worker with protected access obtains relief when she files a complaint, regardless of what the investigation finds. Here, filing is costly, and an unsuccessful complaint can expose her to retaliation. If two records must name the same perpetrator, dividing conduct among colleagues can make the target less willing to file. An organizer deciding whether to recruit takes into account both the chance of a complaint and the chance of a finding if the target files.

\paragraph{Filing, remaining silent, or leaving.}

Every target can file a complaint. The worker privately knows her attachment $\vartheta$ and filing cost $\xi_R$, which are independent and uniform on $[0,1]$. Before choosing their conduct, the perpetrators know the distributions but observe neither realization. The worker experiences total exposure $\eta$, and observes each person's contribution. She can infer the probability $q$ that an investigation would substantiate her complaint if she filed. Staying silent yields $\vartheta-\eta$, and leaving yields zero. If she reports and stays, then she pays $\xi_R$. Relative to staying silent, a successful complaint gives her a benefit $\iota>0$, and an unsuccessful complaint exposes her to retaliation at a cost $\varpi\geq0$. We assume $\iota+\varpi\leq1$. She stays if indifferent between staying and leaving, and chooses silence if indifferent between reporting and staying silent.

Reporting must be preferable to staying silent and at least as attractive as leaving. Compared with silence, filing yields an expected gain of $q\iota-(1-q)\varpi$ before accounting for the filing cost. Write $r(q)=\max\{(\iota+\varpi)q-\varpi,0\}$ for the positive part of that gain. A worker with $\xi_R<r(q)$ prefers reporting to silence. She reports if $\vartheta\geq\eta-r(q)+\xi_R$, and otherwise leaves. A worker with $\xi_R\geq r(q)$ stays silent if $\vartheta\geq\eta$ and otherwise leaves.

A finding requires usable traces in both independent records, an event with probability $\eta^2$. Because $q\leq\eta^2$ and $\iota+\varpi\leq1$, the gain $r(q)$ is at most $\eta^2\leq\eta$. These bounds keep the attachment cutoff in $[0,1]$ for every filing cost below $r(q)$.

\begin{proposition}
\label{prop:supp:rich-target}
At exposure $\eta$ and substantiation probability $q\leq\eta^2$, write $r=r(q)$. The probabilities of reporting, staying silent, and leaving are, respectively,
\[
R(\eta,q)=r(1-\eta)+\frac{r^2}{2},\quad
S(\eta,q)=(1-r)(1-\eta),\; \text{ and } \;
X(\eta,q)=\eta-\frac{r^2}{2}.
\]
At fixed exposure, an increase in the probability of substantiation weakly raises reporting and weakly lowers exit. Both responses are strict wherever $r>0$.
\end{proposition}

The two terms in the reporting probability distinguish workers who would stay silent if they could not file from those who would leave. Of the share $1-\eta$ willing to stay silent, a fraction $r$ finds filing worthwhile. Reporting also retains workers whose attachment falls short of $\eta$ but whose expected gain from a complaint covers both that shortfall and the filing cost. These workers account for the reduction $r^2/2$ in exit. At fixed $q$, greater exposure can make leaving preferable to filing.\footnote{\Cref{supp:proof:rich-target} derives the probabilities from the two cutoffs.}

\paragraph{Recruitment when complaints are costly.}

An investigation draws the two independent records described in \Cref{sec:core}. With probability $1-\alpha$, both must name the same participant. With probability $\alpha$, both must document conduct against the same target. The choice of standard is independent of the records. Conditional on conduct, the standard and the records are independent of the target's attachment and filing cost. As in the benchmark, attributing a corroborated pattern to the organizer requires separate evidence of her responsibility. We assume that this evidence is available whenever the pattern is corroborated. For an $n$-person group dividing $\eta$ equally, a complaint succeeds with probability $q_n(\eta,\alpha)=b_n(\alpha)\eta^2$, where $b_n(\alpha)=\alpha+(1-\alpha)/n$.

Let $\beta_R>0$ be the organizer's value of exit, $\chi_R\geq0$ the marginal real cost of conduct, and $\lambda_R>0$ the sanction per finding. Let $\Gamma_n$ be the cost of recruiting a group of size $n$, weakly increasing in $n$ with $\Gamma_1=0$. The group incurs a sanction only if the worker files and the investigation substantiates her complaint, an event with probability $R(\eta,q_n)q_n$. The expected joint payoff under equal division is
\begin{equation}
\mathcal U_n(\eta,\alpha)
=\beta_R X(\eta,q_n)-\chi_R\eta-\lambda_R R(\eta,q_n)q_n-\Gamma_n .
\label{eq:supp:rich:offender}
\end{equation}
To implement the joint optimum, the organizer commits to reimbursing a recruit for her real conduct cost and expected individual sanction if she carries out her assignment. The expected sanction depends on the chance that the target files. Because that chance depends on all contributions, the organizer must be able to verify everyone's conduct to calculate the payment.\footnote{An offer specifies a raw action and a fixed participation payment in addition to reimbursement. Setting the payment equal to the recruit's participation cost induces acceptance and compliance under the benchmark tie rules. \Cref{supp:proof:rich-conduct} verifies the incentives.}

Write $B_R=\beta_R-\chi_R$ for the marginal return to conduct when nobody files. At a given size the group's maximum payoff is $V_n^\dagger(\alpha)=\max_{0\leq\eta\leq1}\mathcal U_n(\eta,\alpha)$. We select the smallest maximizing exposure if several totals give the same payoff.

\begin{proposition}
\label{prop:supp:rich-conduct}
At fixed size and exposure, equal division is optimal. It is uniquely optimal if $\alpha<1$ and $r(q_n)>0$. If $\beta_R\leq\chi_R$, selected conduct is zero and no perpetrator is active. If $\beta_R>\chi_R$, every fixed-size optimum has positive conduct. The selected size $n^\dagger$ is the smallest maximizer of $V_n^\dagger(\alpha)$ over $n$. Increasing linkage weakly reduces each multi-person group's maximized payoff and leaves the solo payoff unchanged. Full linkage selects the solo option. Once the organizer selects that option, she also selects it at every higher linkage share.
\end{proposition}

Equal division minimizes the chance that both records name the same person. When workers are willing to file, making a complaint harder to substantiate gives the organizer two gains. Some workers who would have reported and stayed now leave, and the chance of paying a sanction falls. Under full linkage, a given total exposure yields the same chance of a finding regardless of how many people contributed. Recruitment offers no gain to cover a positive participation cost, and the organizer acts alone if indifferent.

An organizer who already recruits can respond differently to a partial increase in linkage. A pair may have to reduce exposure to keep filing unattractive once the employer reviews more complaints under the target-level standard. Three participants may still be able to divide conduct finely enough to reach the cap without drawing a complaint. Then, the organizer can recruit a third participant and increase the target's total exposure.\footnote{The continuous payoff attains a maximum on $[0,1]$.}

Retaliation can limit deterrence even when all cases receive target-level review. Under full linkage, $q=\eta^2$. If $\varpi>0$, no worker files at any exposure up to and including $\sqrt{\varpi/(\iota+\varpi)}$. Even a worker with zero filing cost has no positive expected gain in this range. Below the cutoff, the organizer earns $B_R$ per additional unit of exposure and faces no sanction. If $B_R>0$, the organizer chooses at least the cutoff exposure at every sanction per finding.

\subsection{Promotions}
\label{sec:promotion}

An incumbent and a target compete for one internal promotion. The workers know that the target would produce $\omega$ in the new position, and that the incumbent would produce $\omega_0<\omega$. If the target stays, the promotion committee observes noisy scores and promotes the higher-scoring candidate. More precise assessment raises the probability $p$ that the stronger target wins. If the target leaves, the incumbent takes the position for certain. Her departure raises the incumbent's probability of promotion from $1-p$ to one, and is worth $Vp$ to the incumbent when the prize is $V>0$. Potential accomplices are outside the contest. Harassment and monetary sanctions leave scores and eligibility unchanged.

Return to the benchmark with protected reporting. A share $\rho\in(0,1)$ of targets has protected access and stays. Net attachment to the job is uniform on $[0,1]$, independently of access and promotion prospects. An unprotected target leaves if harassment exceeds her attachment. A group choosing intensity $\eta_n$ induces exit with probability $e_n=(1-\rho)\eta_n$. With an exit value of $Vp$ and a real conduct cost of $\chi$ per unit, the group's net marginal return to harassment is $(1-\rho)Vp-\chi$. Fix costs and enforcement, with $\Lambda>0$. At size $n$, a group choosing positive conduct below the cap sets intensity equal to this return divided by the sanction coefficient $a_n=\tau+\kappa/n$. Its target leaves with probability
\begin{equation}
e_n(p)=\frac{(1-\rho)^2V}{a_n}p-d_n,
\label{eq:supp:promotion:exit}
\end{equation}
where
\[
d_n=\frac{(1-\rho)\chi}{a_n}.
\]
The term $d_n$ reflects the real cost of conduct, and is zero when $\chi=0$. When $\kappa>0$, sharing conduct among more people reduces $a_n$. On this interior range, a recruited group raises harassment by more than a lone incumbent in response to the same improvement in assessment.

\begin{proposition}
\label{prop:promotion:precision}
\label{prop:supp:meritocracy}
Fix the two candidates' qualities in the benchmark. For a group of fixed size $n$ with positive conduct below the cap, expected output in the promoted position and its response to a rise in $p$ are
\begin{align}
Y_n(p)&=\omega_0+(\omega-\omega_0)p[1-e_n(p)],\label{eq:supp:promotion:Y}\\
Y_n'(p)&=(\omega-\omega_0)[1-2e_n(p)-d_n].\label{eq:supp:promotion:derivative}
\end{align}
If greater precision induces recruitment from $n$ to $m>n$ at a positive net return, with $\kappa>0$ and both choices interior, the drop in output immediately above the threshold is $(\omega-\omega_0)p[e_m(p)-e_n(p)]>0$, evaluated at the threshold.
\end{proposition}

The target takes the position with probability $p(1-e_n)$. Holding departures fixed, the rate at which this probability increases with $p$ is $1-e_n$, the share who stay. An increase in $p$ also induces further departures. Each costs the target a chance $p$ of promotion, reducing the rate of increase by $p e_n'(p)$. When the selected group keeps the same size and the conduct remains interior, \cref{eq:supp:promotion:exit} yields $p e_n'=e_n+d_n$. The loss from departures can exceed the gain from better assessment among those who stay.

A change in group size can cause a discrete loss. The incumbent chooses the smaller group at the recruitment threshold. Just above it, she divides conduct among more people and increases total harassment. The target's probability of winning if she stays changes continuously, but the probability that she stays falls at the switch.\footnote{\Cref{app:proof:meritocracy} gives the proof.}

Recruitment can reverse the local effect of assessment even away from a change in group size. Compare the same two candidates under the same evidence rule, first with a lone incumbent and then with an incumbent who can and does recruit. Starting from the same $p$, a marginal increase in precision raises output in the first case and lowers it in the second if both choices are interior and
\[
2e_1+d_1<1<2e_n+d_n.
\]

This reversal can occur even when both candidates value the promotion equally. Give the target a prize $V_T\geq0$ in addition to her non-career attachment. Staying preserves an expected prize $V_Tp$. An unprotected target now leaves only when harassment exceeds the sum of her attachment and that expected prize. At any intensity that induces exit, the target's chance of leaving is $(1-\rho)V_Tp$ lower than in the benchmark. At fixed $p$, this subtracts the same expected benefit from each exit-inducing campaign. If such a campaign is profitable, the incumbent still chooses the benchmark group and intensity. On a profitable interior campaign, exit remains affine in $p$ with intercept $-d_n$, which preserves the output test in \cref{eq:supp:promotion:derivative}.

For example, take equal prizes, $p=0.8$, and $\chi=0$. A lone incumbent chooses intensity $0.4$ and induces exit with probability $0.24$. Given one potential accomplice and otherwise identical conditions, she strictly prefers to recruit. The pair chooses intensity $0.8$ and induces exit with probability $0.56$. With zero marginal conduct cost, the output slope divided by the quality gap is $1-2e_n$. It equals $0.52$ when the incumbent must act alone and $-0.12$ when she can recruit. Both choices remain profitable and below the cap for nearby assessment probabilities. Under full linkage, the saving from dividing conduct disappears. In this example, the incumbent acts alone and the positive slope returns.

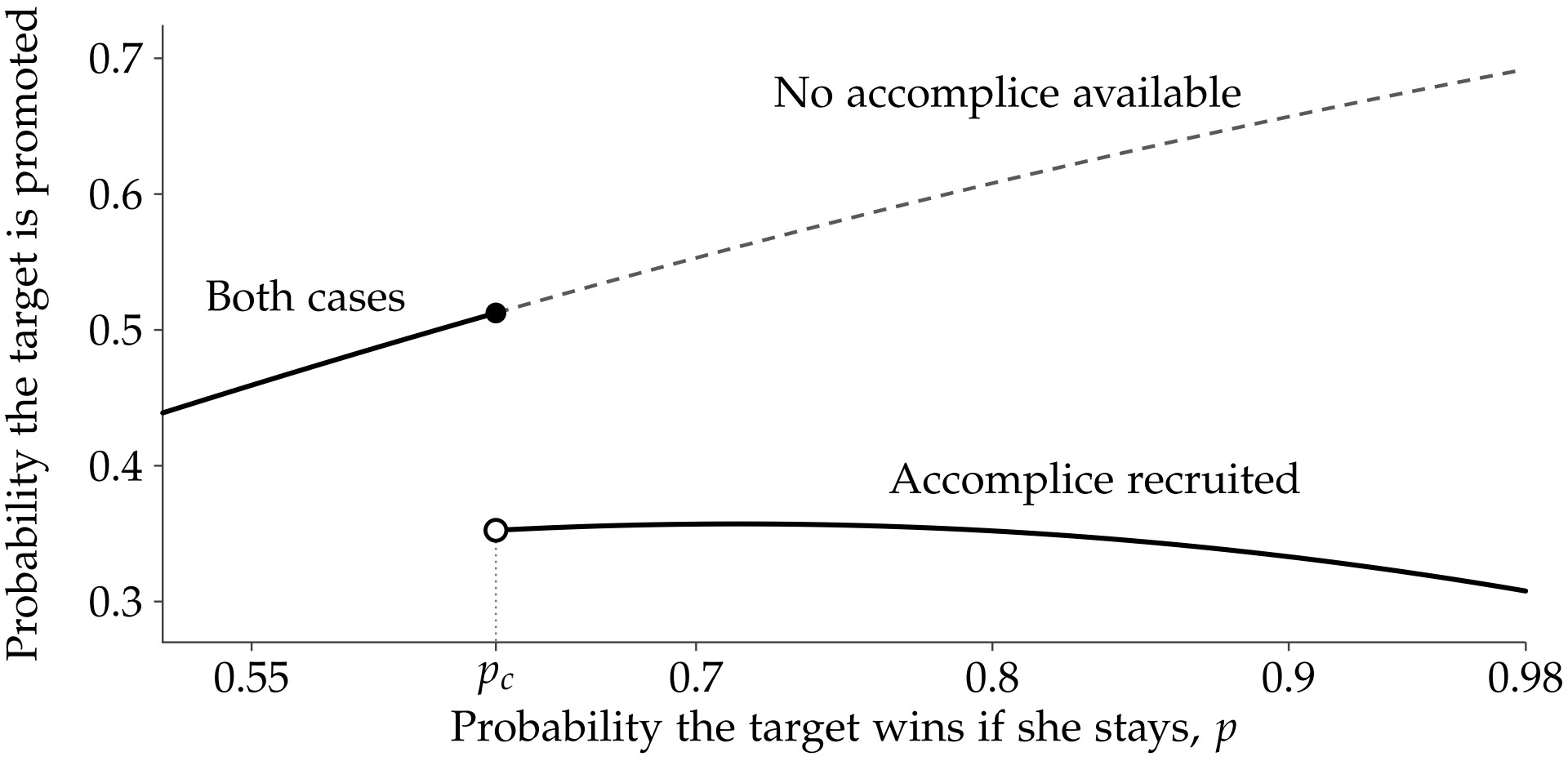
\begin{figure}[htbp]
\centering
\begin{tikzpicture}[
  every node/.style={font=\footnotesize,inner sep=1.5pt},
  axis/.style={draw=black!75,line width=.45pt},
  selected/.style={draw=black,line width=1.15pt,line cap=round},
  solo/.style={draw=black!65,dash pattern=on 3pt off 2.3pt,line width=.85pt}]
\pgfmathsetmacro{\pc}{sqrt(.4)}
\pgfmathsetmacro{\xc}{24*(\pc-.52)}
\pgfmathsetmacro{\ys}{11*(\pc-.3*\pc^2-.27)}
\pgfmathsetmacro{\yp}{11*(\pc-.7*\pc^2-.27)}
\draw[axis] (0,5.0) -- (0,0) -- (11.04,0);
\foreach \v in {.3,.4,.5,.6,.7}{
  \draw[axis] (0,{11*(\v-.27)}) -- ++(-.07,0);
  \node[anchor=east] at (-.10,{11*(\v-.27)}) {$0\v$};
}
\foreach \v in {.55,.7,.8,.9,.98}{
  \draw[axis] ({24*(\v-.52)},0) -- ++(0,-.07);
  \node[anchor=north] at ({24*(\v-.52)},-.10) {$0\v$};
}
\draw[axis] (\xc,0) -- ++(0,-.07);
\node[anchor=north] at (\xc,-.10) {$p_c$};
\node[rotate=90] at (-1.10,2.50) {Probability the target is promoted};
\node at (5.52,-.72) {Probability the target wins if she stays, $p$};
\draw[black!50,densely dotted,line width=.5pt] (\xc,.01) -- (\xc,\yp);
\draw[selected] plot[domain=.52:\pc,samples=32,variable=\u]
  ({24*(\u-.52)},{11*(\u-.3*\u^2-.27)});
\draw[solo] plot[domain=\pc:.98,samples=55,variable=\u]
  ({24*(\u-.52)},{11*(\u-.3*\u^2-.27)});
\draw[selected] plot[domain=\pc:.98,samples=60,variable=\u]
  ({24*(\u-.52)},{11*(\u-.7*\u^2-.27)});
\fill (\xc,\ys) circle[radius=2.4pt];
\draw[draw=black,fill=white,line width=.9pt] (\xc,\yp) circle[radius=2.4pt];
\node[anchor=south east] at (2.03,2.62) {Both cases};
\node[anchor=south east] at (8.80,4.18) {No accomplice available};
\node[anchor=south] at (7.55,1.05) {Accomplice recruited};
\end{tikzpicture}
\caption{Assessment precision and promotion of the stronger candidate. Both candidates value promotion equally. The incumbent acts alone at $p_c=\sqrt{2/5}$ (filled point). Recruitment just above $p_c$ lowers the target's promotion probability by 16 percentage points (open point). At $p=0.8$, greater precision raises her promotion probability if the incumbent must act alone (dashed) and lowers it if she can recruit (solid). Parameters are $V=V_T=1/8$, $\rho=0.2$, $\lambda=1$, $\alpha=0$, $\chi=0$, and $\gamma_1=0.01$.}
\label{fig:promotion}
\end{figure}

\Cref{fig:promotion} follows these two cases as assessment improves. Up to and including the recruitment threshold $p_c=\sqrt{2/5}$, the incumbent acts alone in both. Just above $p_c$ she recruits if an accomplice is available, and the stronger candidate's chance of promotion drops. It recovers slightly before further improvements in assessment induce enough departures to lower it again.

\section{What workplace records can show}
\label{sec:implications}

Applying both evidence standards to the same case file would show which findings depend on the rule. Consider two records that name different colleagues and document conduct against the same worker. Individual review corroborates neither colleague's conduct because neither person is named twice. Target-level review can corroborate a pattern, and separate evidence that someone directed the conduct can support a charge against the organizer. In the model, the two records name at most two participants and support at most one charge. An employer that also starts collecting records across departments may see more names in its files simply because it gathers more evidence.

For the new rule to deter recruitment, the organizer must anticipate its use before she decides whether to recruit. Suppose an employer assigns comparable workplaces by lot to announce and adopt target-level review at different dates, keeping reporting protections and the sanction per finding fixed. Surveys conducted in the same way across workplaces could compare those that have adopted the rule with those that have yet to do so. The benchmark predicts weak declines in the share of workers who experience harassment by several people and in average total exposure per worker.

Such a survey could ask current and former employees who worked at each workplace during the same period what happened, how often, and how many people took part, whether or not they filed a complaint. How the survey protects respondents affects disclosure \citep{BoudreauEtAl2026}. \citet{DahlKnepper2026} found that weaker outside options increased underreporting of workplace sexual harassment. When recruitment ends and harassment falls, some workers who would have left may stay and file a complaint. Recorded complaints can then rise even as fewer workers leave. Lower exposure also makes it less likely that both records contain usable evidence. If workers fear retaliation after an unsuccessful complaint, the lower chance of success can make staying silent more attractive. Recorded complaints can then fall even as fewer workers leave.

The same survey could examine changes in the penalty per finding at workplaces that keep individual corroboration and reporting protections fixed. In the example with private participation costs in \Cref{app:severity:fixed-rule}, there is a range over which a higher penalty raises both the share of targets facing several perpetrators and mean exposure per target. Mean conduct per active perpetrator falls over the same range. For the latter mean, the denominator counts each perpetrator once for each target she harassed.

Linking reports of harassment or workplace violence to employment records helps trace subsequent departures \citep{FolkeRickne2022,AdamsPrasslEtAl2024}. A study of promotion needs personnel records for all candidates eligible before the conduct began. In the benchmark with full relief, every target who files stays. A sample drawn from complaints would miss all harassment-induced departures. If earlier appraisals measure productivity in the new position, linking them to departures for the full pool could show whether stronger candidates leave disproportionately. After a change in assessment precision, the employer could test whether the stronger candidate wins more often when she stays yet takes the post less often across all contests.

In a five-year follow-up, \citet{GlambekEtAl2020} found that the number of reported perpetrators predicted a broad measure of exclusion from working life after accounting for measured bullying exposure. If facing more perpetrators at the same exposure itself makes a target more likely to leave, an accomplice can still raise the organizer's expected benefit under full linkage. Then, recruitment could remain profitable. Establishing that someone enlisted the others would require separate evidence.

Case files can distinguish evidence of conduct against a common target from evidence that someone directed it. French labor law specifies when acts by several people can together constitute sexual harassment. Qualifying sexual or sexist conduct against one employee can satisfy the repetition requirement when several people act in concert or at one participant's instigation, even if each acts only once \citep[art.~L1153-1, 1$^\circ$(a)]{FranceLabourCode2022}. In \emph{Colombani v.\ European External Action Service}, a European Union official sought assistance for alleged collective psychological harassment. To trigger an administrative investigation, the official had to offer prima facie evidence of each alleged participant's own conduct and of some coordination among them \citep[paras.~26--31]{Colombani2026}. For each target-level review that corroborates a pattern, an employer could record whether separate evidence established who directed the conduct. The denominator for the share attributed to an organizer would include all corroborated patterns, even cases closed without identifying an organizer.

\section{Concluding remarks}
\label{sec:conclusion}

A worker may enlist colleagues to harass a rival even when they have no interest in her departure and must be compensated for the sanctions they expect to bear. When a finding requires two records against the same person, dividing the harassment can reduce the probability of a finding against anyone. Linking records of conduct against the same target removes this advantage without changing the incentives of a worker acting alone. Whether deterring recruitment eliminates harassment altogether depends on the underlying cost structure. In the supplement, we show that it can do so if the organizer needs an accomplice to cover a fixed cost of initiating harassment. Conversely, if sharing the work saves enough effort, recruitment can remain profitable even when the employer always reviews records jointly.\footnote{In \Cref{supp:scope}, we also examine concave real conduct costs, where economies of scale in effort favor concentrating harassment on a single perpetrator. We also note that the same cost comparison applies when the organizer divides conduct across separately assessed incidents, channels, or venues rather than colleagues.}

The distinction between the penalty and the evidence required to impose it is therefore central to deterrence. A higher penalty makes recruitment more attractive when a pair faces a finding less often than a lone organizer, taking into account how much harassment each chooses. If the organizer responds by enlisting a colleague, the target can face more harassment even as each perpetrator does less. In the supplement, a similar non-monotonicity arises when potential accomplices privately know their participation costs: although the organizer may have to pay a recruit more than her cost to elicit a truthful report, recruitment can remain most likely at intermediate levels of individual accountability. Moreover, target-level review still requires separate evidence of who organized the conduct, and if the organizer is harder to identify in a larger group, as we show in the supplement, more frequent joint review can induce her to add an accomplice.

Designing internal enforcement requires balancing these incentives against administrative and error costs. Investigating related incidents together takes resources and can lead to erroneous findings, so it may be worth reducing harassment within a group even when preventing recruitment altogether would cost too much. When we allow the employer in the supplement to choose reporting protection, penalties, and the evidence rule jointly, the least costly way to eliminate harassment is to expand access to protected reporting. When a single rule must apply to all targets, however, it may be too costly to deter recruitment against the few whose departure the organizer values most.

Complaint counts alone can mislead employers evaluating these reforms. Some targets who would have left in silence may stay and report, whereas others may experience less harassment and see little prospect of substantiating a complaint. Indeed, in two examples developed in the supplement, switching from individual to joint review more than halves the probability of departure, yet complaints rise in one case and fall to zero in the other. Either way, assessing a reform requires information on workers who leave without reporting.

Finally, the stakes extend to whom the employer promotes. More accurate assessment helps the stronger candidate if she stays, but also gives her rival a stronger incentive to force her out. The same improvement in assessment can raise expected output when the rival must act alone, and lower it when she can recruit. In the benchmark promotion contest, stronger rivals face at least as much harassment as weaker ones, so when exit rates vary with productivity, those who leave are on average more productive than those who stay. As we show in the supplement, this comparison can reverse if targets value promotion: once harassment reaches its limit, stronger candidates have more to gain from staying.


\section*{Disclosure}\phantomsection\addcontentsline{toc}{section}{Disclosure}
We used OpenAI's ChatGPT for general-purpose research assistance and language editing, and Google's Deep Review for technical feedback. We reviewed and revised all content and take full responsibility for the accuracy, integrity, and originality of the manuscript.


\clearpage
\phantomsection
\addcontentsline{toc}{section}{References}
\begingroup
\setlength{\RaggedRightRightskip}{0pt plus 3em}
\RaggedRight
\makeatletter
\providecommand{\doi}[1]{\unskip\@ifnextchar.{\@gobble}{}}
\makeatother
\bibliographystyle{plainnat}
\bibliography{Harassment_biblio}
\endgroup

\clearpage
\appendix
\numberwithin{proposition}{section}
\numberwithin{corollary}{section}
\numberwithin{assumption}{section}
\numberwithin{lemma}{section}
\phantomsection
\hypersetup{bookmarksdepth=0}
\addcontentsline{toc}{section}{Appendix}
\hypersetup{bookmarksdepth=}

\crefalias{section}{appendix}
\crefalias{subsection}{appendix}
\crefalias{subsubsection}{appendix}

\numberwithin{equation}{section}

\etocdepthtag.toc{appendix}
\pdfbookmark[0]{Appendix}{appendix-overview}

\begin{center}
{\LARGE\bfseries Appendix\par}
\end{center}

\bigskip
\begingroup
\singlespacing
\hypersetup{linkcolor=black}
\etocsettagdepth{supplement}{none}
\renewcommand{\contentsname}{Contents of the appendix}
\etocsettagdepth{introduction}{none}
\etocsettagdepth{main}{none}
\etocsettagdepth{appendix}{subsection}
\tableofcontents
\endgroup
\clearpage


\section{Recruitment and bounded harassment}
\label{app:recruitment}

\subsection{Raw actions and bounded harassment}
\label{app:recruitment:raw}

Each participant chooses a raw action $x_\ell\in[0,1]$ at real cost $\chi x_\ell$. Let $s=\sum_\ell x_\ell$ denote the raw total. Exposure and accountability depend on the bounded individual contributions and their total,
\[
\eta_\ell=\frac{x_\ell}{\max\{1,s\}},
\]
where $\eta=\min\{s,1\}$. When $s\leq1$, raw actions coincide with bounded contributions. Among profiles that yield the same payoff, the organizer chooses the one with the smallest raw total. This determines the choice when extra raw effort is costless (i.e., $\chi=0$).

\subsection{Implementing the coalition problem}
\label{app:recruitment:implementation}

Each potential accomplice $\ell$ has a known fixed participation cost $r_\ell\geq0$ and an outside payoff of zero. For a set $S$ of participants that includes the organizer, write $\Gamma(S)$ for the recruits' participation costs plus the organizer's coordination expenditure. Then, $\Gamma_n$ is the lowest $\Gamma(S)$ among groups of size $n$. The organizer offers each recipient a raw assignment $\overline x_\ell\in[0,1]$ and a premium $u_\ell\geq0$. She commits to paying
\begin{equation}
T_\ell(x_\ell,\overline x_\ell,u_\ell)
=
\begin{cases}
r_\ell+\chi\overline x_\ell+\dfrac{\kappa}{2}\overline x_\ell^2+u_\ell,
&\text{if }x_\ell=\overline x_\ell,\\[4pt]
0,&\text{otherwise}.
\end{cases}
\label{eq:app:recruitment:contract}
\end{equation}
The parties need only verify whether the recipient performed her own assignment. When indifferent, the recipient accepts the offer and, after acceptance, carries out her assignment.

\begin{proposition}
\label{prop:app:implementation}
Suppose $\kappa>0$. The organizer can attain maximum joint private surplus in \cref{eq:core:equilibrium} in a subgame-perfect equilibrium. Each recruited accomplice participates voluntarily and earns zero expected rent. Under the interiority condition in \cref{eq:core:interiority}, \cref{eq:core:eta-n,eq:core:value} give conduct and the organizer's payoff, and \cref{eq:core:nstar} gives coalition size.
\end{proposition}

\subsection{The organizer's offers and continuation play}
\label{app:proof:implementation}

\begin{proof}[Proof of \Cref{prop:app:implementation}]
Fix a set $S$ of $n$ participants. Let $W_S(\boldsymbol x)$ denote their joint private surplus after transfers cancel. Replace each raw action by its bounded contribution. The new profile preserves exposure and accountability and saves $\chi(s-\eta)\geq0$ in real costs. Hence, $W_S(\boldsymbol x)\leq\pi_n(\boldsymbol\eta(\boldsymbol x))$. Equality holds for a least-cost group of size $n$ when the raw total is at most one. When choosing her initial offers, the organizer can assign the bounded contributions directly. Even if the cost saving is zero, she selects a raw total of at most one.

Consider any offers and any set of acceptances. A recruit who performs her assignment supplies raw action $\overline x_\ell$. Her bounded contribution is at most $\overline x_\ell$. The transfer in \cref{eq:app:recruitment:contract} covers her costs and leaves her at least $u_\ell$. Any other action earns no payment and incurs nonnegative costs. Whatever the others do, compliance is a best response and acceptance guarantees at least the outside payoff. The recipient accepts and complies when indifferent. Both choices are strictly optimal if $u_\ell>0$. Given the accepted assignments, the organizer's payoff is continuous in her own raw action on $[0,1]$ and attains a maximum. These choices specify optimal continuation play after every offer and every set of acceptances.

Now take a least-cost group of the maximizing size and a feasible assignment that maximizes its joint surplus. Offer each recruit her assigned component with zero premium. At that profile each recruit earns zero and the organizer receives the entire surplus. If the organizer changes her own action, each recruit still earns at least zero. The organizer can receive at most the joint surplus at the new profile. Her assigned action is a best response. Voluntary participation puts the same upper bound on her payoff under any alternative offer. Choosing the smallest maximizing coalition and applying the conduct tie rules implements \cref{eq:core:equilibrium}.
\end{proof}

At full linkage (i.e., $\kappa=0$), recruitment yields no gross gain in the benchmark. With nonnegative recruitment costs, the organizer either strictly prefers to act alone or chooses to do so at a tie. She needs no accomplice contract.

\section{Fragmentation and recruitment}
\label{app:core}

Throughout this section $\kappa>0$ and the interiority condition in \cref{eq:core:interiority} holds.


\begin{proof}[Proof of \Cref{prop:core:fragmentation}]
For any allocation of total conduct $\eta$, the sum of squared deviations from equal shares satisfies
\[
\sum_{\ell=1}^n(\eta_\ell-\eta/n)^2
=\sum_{\ell=1}^n\eta_\ell^2-\eta^2/n\geq0.
\]
Equality holds exactly when every contribution equals $\eta/n$. With $\kappa>0$, equal shares uniquely minimize the sanction at each total. The group's payoff as a function of total conduct in \cref{eq:core:gross-value} is strictly concave with derivative $\widetilde\beta-a_n\eta$. Under \cref{eq:core:interiority} the unique optimum is $\eta_n=\widetilde\beta/a_n$. Dividing by $n$ gives individual conduct in \cref{eq:core:eta-person}, and evaluating that payoff at $\eta_n$ and subtracting recruitment costs gives \cref{eq:core:value}. Adding a participant strictly lowers $a_n$ and raises total conduct. The denominator in \cref{eq:core:eta-person}, $n a_n=\kappa+\tau n$, increases if $\tau>0$ and stays constant if $\tau=0$. Individual conduct falls in the first case and stays constant in the second.
\end{proof}



\begin{proof}[Proof of \Cref{prop:core:recruitment}]
Both factors in the denominator of \cref{eq:core:delta} increase with $n$ if $\tau>0$ and stay constant if $\tau=0$. The gross gain $\Delta_n$ falls in the first case and stays constant in the second. The incremental cost $\gamma_n$ is weakly increasing. Once the gain from one recruit fails to cover her cost, no later recruit can yield a positive net gain. Hiring exactly those for whom $\Delta_n>\gamma_n$ gives the smallest size that maximizes $G_n-\Gamma_n$, as in \cref{eq:core:nstar}. A higher $\widetilde\beta$ raises every $\Delta_n$ and a higher $\tau$ lowers each one. If incremental costs rise without changing their order, the number of strictly profitable recruits weakly falls.
\end{proof}


\section{Evidence linkage and individual penalties}
\label{app:mapping}

\subsection{How linkage changes conduct and recruitment}
\label{app:proof:linkage}

\begin{proof}[Proof of \Cref{prop:link:linkage}]
Let $G_n$ denote gross value in \cref{eq:core:gross-value} and write $a_n=\Lambda[\alpha+(1-\alpha)/n]$. For $\widetilde\beta>0$, optimal conduct $\eta_n=\min\{\widetilde\beta/a_n,1\}$ is positive. It weakly increases with $n$ and weakly decreases with $\alpha$. If $\alpha<1$, equal contributions uniquely minimize individual accountability at this total. The envelope theorem gives
\[
\frac{\partial G_n}{\partial\alpha}
=-\frac{\Lambda}{2}\left(1-\frac1n\right)\eta_n^2 .
\]
The formula also holds where the cap starts to bind because optimal conduct is unique. The derivative is zero at $n=1$. At larger sizes, $1-1/n$ strictly increases and $\eta_n$ is positive and weakly increasing. Linkage strictly reduces every gross gain $G_{n+1}-G_n$ and every payoff difference $\Pi_m-\Pi_n$ with $m>n$. Once the organizer chooses a smaller coalition, a rise in linkage cannot make a larger one optimal. Total conduct weakly falls for two reasons. Each size chooses weakly less conduct as linkage rises, and a smaller coalition chooses weakly less conduct at the same share.

At full linkage, $a_n=\Lambda$ at every size. Every division of the optimal total yields the same payoff before recruitment costs. Because recruitment costs are nonnegative, the organizer either strictly prefers to act alone or selects the solo option at a tie. If $\widetilde\beta\leq0$, each group chooses zero conduct and the organizer again acts alone.
\end{proof}


\begin{proof}[Proof of \Cref{prop:link:minimum}]
Fix linkage and allow size in \cref{eq:core:gross-value} to take real values $x\in[1,N]$. Let $G_x$ be the resulting gross value. The objective $\widetilde\beta\eta-\tau\eta^2/2-\kappa\eta^2/(2x)$ is jointly concave in $(\eta,x)$ because $\eta^2/x$ is jointly convex for $x>0$. Consider a weighted average of two sizes. The same weighted average of their optimal totals is feasible at that size. By joint concavity, this choice yields at least the weighted average of the two gross values. Thus, $G_x$ is concave even if conduct reaches its cap, and successive gains $G_{n+1}-G_n$ weakly decrease. If the first gain is at most $\gamma_1$, weakly increasing incremental costs make every further net gain nonpositive. If it exceeds $\gamma_1$, hiring one accomplice strictly improves on acting alone.

For $\widetilde\beta>0$, the gain $G_2-G_1$ falls continuously to zero at full linkage by \Cref{prop:link:linkage}. A smallest share with $G_2-G_1\leq\gamma_1$ exists. At equality the organizer chooses the smaller coalition. The minimum share can also be zero when acting alone is strictly better even under individual corroboration. For $\widetilde\beta\leq0$ the gain is zero at all shares. If $0<\widetilde\beta\leq\Lambda/2$, the unconstrained conduct choices for sizes one and two are feasible at every share, including equality at the cap. Substituting $n=1$ in \cref{eq:link:delta-alpha} gives the condition $\widetilde\beta^2(1-\alpha)\leq2\Lambda\gamma_1(1+\alpha)$. The smallest nonnegative share satisfying it is \cref{eq:link:alpha-bar}.
\end{proof}

\subsection{Holding pattern accountability fixed}
\label{app:proof:induced}

Hold reporting access $\rho>0$, pattern accountability $\tau>0$, the net return to conduct and recruitment costs fixed. Raising individual accountability $\kappa$ increases the penalty per finding, $\lambda/2=(\kappa+\tau)/(2\rho)$, and reduces the share of investigations using joint corroboration, $\alpha=\tau/(\kappa+\tau)$. This joint change can induce recruitment even when attachment is uniform and both groups choose interior conduct. In this case the decline in linkage is essential, as \Cref{prop:severity} and \cref{eq:link:delta-alpha} show.

\begin{proposition}
\label{prop:core:induced}
Suppose $N=2$, $\tau>0$, $0<\widetilde\beta<\tau$, and
\begin{equation}
0<\gamma_1<\frac{\widetilde\beta^2}{2\tau\left(1+\sqrt{2}\right)^2}.
\label{eq:core:induced-condition}
\end{equation}
Write $\Delta_1(\kappa)$ for the gross gain from the first recruit at individual accountability $\kappa$. The equation $\Delta_1(\kappa)=\gamma_1$ has two positive solutions, say $\underline\kappa<\overline\kappa$. The organizer recruits the accomplice if and only if $\underline\kappa<\kappa<\overline\kappa$. Let $\eta^*(\kappa)$ denote total harassment under the selected coalition. At the lower threshold,
\begin{equation}
\lim_{\kappa\downarrow\underline\kappa}\eta^*(\kappa)
-\eta^*(\underline\kappa)=\frac{2\gamma_1}{\widetilde\beta}>0.
\label{eq:core:harm-jump}
\end{equation}
At the upper threshold, total harassment falls by the same amount.
\end{proposition}

At low levels of individual accountability, the saving from dividing conduct falls short of the recruitment cost. At intermediate levels, the saving covers that cost. At sufficiently high levels both groups choose so little conduct that recruiting ceases to pay. Panel A of \Cref{fig:induced} shows where the gross gain equals the recruitment cost. Panel B shows how conduct falls with $\kappa$ at each fixed size and jumps when the organizer changes the size of the group.

\setcounter{figure}{0}
\renewcommand{\thefigure}{C.\arabic{figure}}
\renewcommand{\theHfigure}{appendixC.\arabic{figure}}
\begin{figure}[htbp]
\centering
\begin{tikzpicture}[
    gain/.style={black,line width=1.05pt},
    selected/.style={black,line width=1.1pt},
    comparison/.style={black!65,line width=0.8pt,dash pattern=on 3pt off 2pt},
    axis/.style={black!80,line width=0.55pt},
    tick/.style={black!80,line width=0.5pt},
    every node/.style={inner sep=1pt,font=\footnotesize}
]
\path[use as bounding box] (0,-0.95) rectangle (15.48,4.09);
\pgfmathsetmacro{\kLower}{3-sqrt(7)}
\pgfmathsetmacro{\kUpper}{3+sqrt(7)}

\begin{scope}
  \node[anchor=west,font=\small\bfseries] at (0,3.96) {A. Gain and cost of recruiting};
  \begin{scope}[shift={(0.92,0)},x=0.85cm,y=100cm]
    \draw[axis] (0,0.0355) -- (0,0) -- (7,0);
    \foreach \x in {0,2,4,6} {
      \draw[tick] (\x,0) -- ++(0,-1.8pt) node[below=2pt] {$\x$};
    }
    \foreach \y/\value in {0/0,0.01/0.01,0.02/0.02,0.03/0.03} {
      \draw[tick] (0,\y) -- ++(-1.8pt,0) node[left=2pt] {$\value$};
    }
    \draw[comparison] (0,0.02) -- (7,0.02);
    \draw[gain] plot[domain=0:7,samples=135,variable=\k]
      (\k,{0.18*\k/((\k+1)*(\k+2))});
    \fill (\kLower,0.02) circle[radius=1.45pt];
    \fill (\kUpper,0.02) circle[radius=1.45pt];
    \node[anchor=south west] at (1.78,0.0311) {Recruitment gain};
    \node[anchor=north] at (2.72,0.0188) {Recruitment cost};
  \end{scope}
  \node at (3.90,-0.70) {Individual accountability, $\kappa$};
\end{scope}

\begin{scope}[shift={(7.85,0)}]
  \node[anchor=west,font=\small\bfseries] at (0,3.96) {B. Total harassment};
  \begin{scope}[shift={(0.92,0)},x=0.85cm,y=5.45cm]
    \draw[axis] (0,0.6514) -- (0,0) -- (7,0);
    \foreach \x in {0,2,4,6} {
      \draw[tick] (\x,0) -- ++(0,-1.8pt) node[below=2pt] {$\x$};
    }
    \foreach \y/\value in {0/0,0.2/0.2,0.4/0.4,0.6/0.6} {
      \draw[tick] (0,\y) -- ++(-1.8pt,0) node[left=2pt] {$\value$};
    }
    \draw[comparison] plot[domain=0:\kLower,samples=14,variable=\k]
      (\k,{1.2/(\k+2)});
    \draw[comparison] plot[domain=\kLower:\kUpper,samples=100,variable=\k]
      (\k,{0.6/(\k+1)});
    \draw[comparison] plot[domain=\kUpper:7,samples=25,variable=\k]
      (\k,{1.2/(\k+2)});
    \draw[selected] plot[domain=0:\kLower,samples=14,variable=\k]
      (\k,{0.6/(\k+1)});
    \draw[selected] plot[domain=\kLower:\kUpper,samples=100,variable=\k]
      (\k,{1.2/(\k+2)});
    \draw[selected] plot[domain=\kUpper:7,samples=25,variable=\k]
      (\k,{0.6/(\k+1)});
    \foreach \k in {\kLower,\kUpper} {
      \draw[fill=white,line width=0.75pt] (\k,{1.2/(\k+2)}) circle[radius=1.85pt];
      \fill (\k,{0.6/(\k+1)}) circle[radius=1.85pt];
    }
    \node[anchor=south west] at (2.21,0.298) {Two perpetrators};
    \node[anchor=north east] at (3.16,0.142) {Organizer alone};
  \end{scope}
  \node at (3.90,-0.70) {Individual accountability, $\kappa$};
\end{scope}
\end{tikzpicture}
\caption{Individual accountability and recruitment at fixed pattern accountability. In Panel A, the gross gain from a recruit exceeds her cost precisely for $\underline\kappa<\kappa<\overline\kappa$, with $\underline\kappa=3-\sqrt7$ and $\overline\kappa=3+\sqrt7$. In Panel B, solid segments show selected exposure, and dashed segments show exposure under the other coalition size. At either threshold the organizer acts alone (filled point). The two-person outcome (open point) is higher by $1/15$. Parameters are $N=2$, $\widetilde\beta=0.6$, $\tau=1$, and $\gamma_1=0.02$.}
\label{fig:induced}
\end{figure}
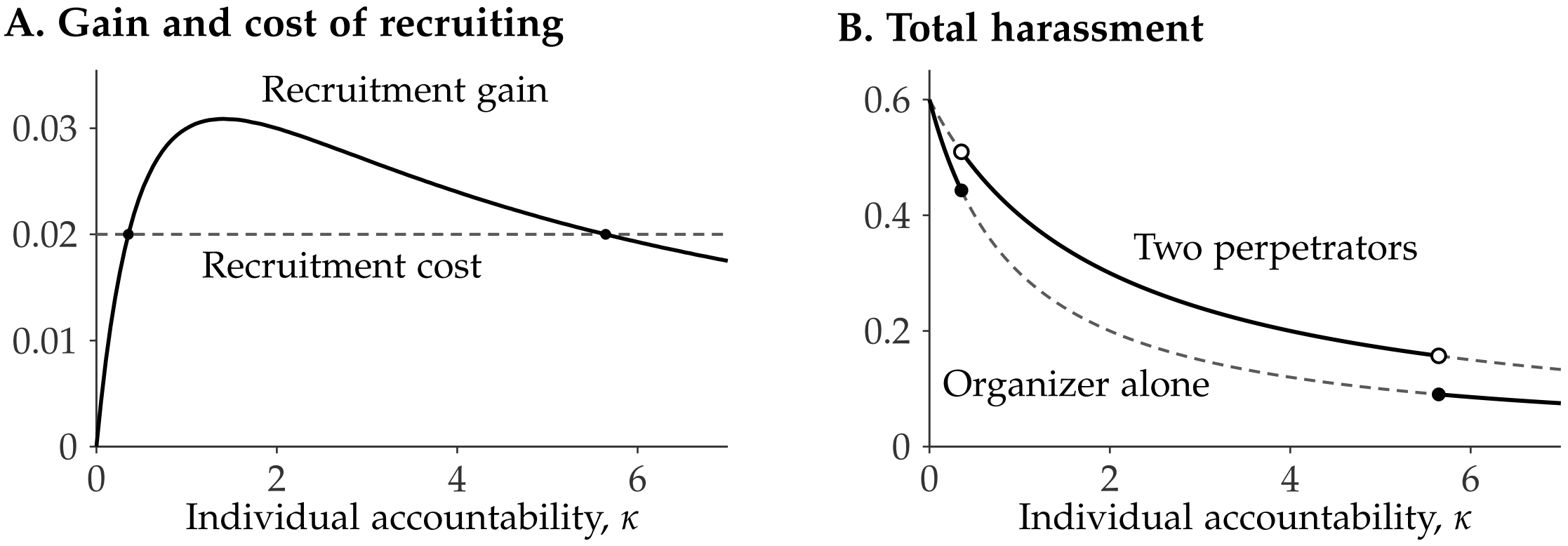

\begin{proof}[Proof of \Cref{prop:core:induced}]
Differentiation of \cref{eq:core:delta} shows that $\partial\Delta_n/\partial\kappa$ has the sign of $\tau^2 n(n+1)-\kappa^2$. With $N=2$ and $0<\widetilde\beta<\tau$, both sizes choose interior conduct for every $\kappa>0$. The gain $\Delta_1$ tends to zero as $\kappa\downarrow0$ and as $\kappa\to\infty$. It increases strictly up to $\kappa=\sqrt{2}\tau$ and decreases strictly thereafter. Its maximum is $\widetilde\beta^2/[2\tau(1+\sqrt{2})^2]$. Under \cref{eq:core:induced-condition}, exactly two values of $\kappa$ equate the gain and the recruitment cost. Hiring is profitable between them.

The conduct choice at each size varies continuously with $\kappa$. At either crossing, \cref{eq:core:delta} gives $\eta_2-\eta_1=2\gamma_1/\widetilde\beta$. The organizer acts alone at equality. At the lower crossing, the right-hand limit of conduct exceeds conduct at the crossing by this amount, as in \cref{eq:core:harm-jump}. At the upper crossing, conduct falls by the same amount from its left-hand limit.
\end{proof}

\subsection{The cost of preventing recruitment}

\begin{proof}[Proof of \Cref{prop:supp:design-frontier}]
For $\Lambda>0$, \Cref{prop:link:minimum} gives recruitment below $\bar\alpha$ and solo conduct at or above it. If $\Lambda=0$ or $\widetilde\beta\leq0$, all sizes have the same optimized gross payoff. Nonnegative recruitment costs and the preference for the smaller coalition give $\bar\alpha=0$. At a zero threshold the organizer may strictly prefer to act alone.

Fix $(\rho,\lambda)$ and omit the common protection and enforcement costs. Loss at or above $\bar\alpha$ is $H(\eta_1,\rho)+C(\alpha)$. Because $C$ strictly increases, $\bar\alpha$ uniquely minimizes loss among shares preventing recruitment. Below $\bar\alpha$, loss is $H(\eta_2(\alpha),\rho)+\gamma_1+C(\alpha)$. If $\gamma_1>0$ and $\bar\alpha>0$, continuity of $C$ and of the bounded two-person conduct schedule gives the drop in loss from the left limit as
\[
H(\eta_2(\bar\alpha),\rho)-H(\eta_1,\rho)+\gamma_1\geq\gamma_1>0.
\]
The inequality holds because the pair chooses $\eta_2(\bar\alpha)\geq\eta_1$ by \Cref{prop:app:capped}, and $H_\eta=(1-\rho)(A-\eta)+\chi\geq0$ on $[0,1]$. Loss falls strictly at $\bar\alpha$ and rises with any further increase in linkage. This gives a strict local minimum even when both coalitions choose the cap.

Comparing loss at $\bar\alpha$ with loss at every lower share gives \cref{eq:policy:prevention}. If $\bar\alpha=0$, there are no lower shares to compare. At an interior threshold with $0<\widetilde\beta<\rho\lambda/2$ and $\gamma_1>0$, the share in \cref{eq:link:alpha-bar} is $(1-r)/(1+r)$, where $r=2\rho\lambda\gamma_1/\widetilde\beta^2$. Increasing either instrument raises $r$ and lowers the share. In particular, the positive net return $\widetilde\beta=(1-\rho)\beta-\chi$ falls with $\rho$ and is independent of $\lambda$.
\end{proof}


\section{Reporting and promotion}

\subsection{Reporting and exit}
\label{supp:proof:rich-target}

\begin{proof}[Proof of \Cref{prop:supp:rich-target}]
Write $r=r(q)$. A worker with filing cost $\xi_R<r$ prefers reporting to staying silent. She reports if her attachment satisfies $\vartheta\geq\eta-r+\xi_R$ and otherwise exits. A worker with $\xi_R\geq r$ stays silent if $\vartheta\geq\eta$ and otherwise exits. Each attachment cutoff lies in $[0,1]$ on the relevant filing-cost range. Indifference at either cutoff has probability zero.

Integrating over the independent uniform distributions of filing cost and attachment gives $R=\int_0^r(1-\eta+r-\xi_R)\,\dd\xi_R=r(1-\eta)+r^2/2$ and $S=(1-r)(1-\eta)$. The remaining workers exit, giving $X=1-R-S=\eta-r^2/2$. At zero exposure, $q=r=0$ and every worker stays silent. At fixed exposure, $\partial R/\partial r=1-\eta+r$ and $\partial X/\partial r=-r$. Because $r(q)$ is nondecreasing and strictly increases where positive, a higher probability of substantiation weakly raises reporting and weakly reduces exit. Both changes are strict where $r(q)>0$.
\end{proof}


\subsection{Recruitment under costly reporting}
\label{supp:proof:rich-conduct}

\begin{proof}[Proof of \Cref{prop:supp:rich-conduct}]
At a given conduct profile, an investigation substantiates a complaint with probability
\[
q=(1-\alpha)\sum_\ell\eta_\ell^2+\alpha\eta^2.
\]
Each perpetrator's expected individual sanction is $\lambda_R R(\eta,q)(1-\alpha)\eta_\ell^2$. Summing these sanctions and the organizer's pattern sanction $\lambda_R R(\eta,q)\alpha\eta^2$ gives the coalition's expected sanction $\lambda_R R(\eta,q)q$.

Let $r_\ell$ be an accomplice's fixed participation cost and $f_\ell\geq0$ the fixed payment she receives if she performs her assignment. The organizer also reimburses her real cost and expected individual sanction. Her total payment upon compliance is $f_\ell+\chi_R x_\ell+\lambda_R(1-\alpha)R(\eta,q)\eta_\ell^2$, with exposure and contributions bounded as in \Cref{app:recruitment:raw}. Her net payoff is $f_\ell-r_\ell$ whatever the others do. A deviation earns no payment and leaves her at most $-r_\ell$. Compliance is a best response because $f_\ell\geq0$. Given her choices at indifference, the accomplice accepts exactly when $f_\ell\geq r_\ell$ and then performs her assignment. After any set of acceptances, the organizer's payoff under compliance is continuous in her own raw action on $[0,1]$ and has a maximizer. Rescaling raw actions whose sum exceeds one preserves exposure and accountability and weakly reduces real costs. Offering $f_\ell=r_\ell$ to each recruit and assigning an optimal bounded profile gives the organizer maximum joint private surplus. Voluntary participation precludes a higher payoff under any alternative offer.

At fixed exposure, a higher $q$ weakly lowers the exit benefit $\beta_R X$ and weakly raises the expected sanction $\lambda_R Rq$ by \Cref{prop:supp:rich-target}. The resulting payoff strictly decreases where $r(q)>0$. Equal division minimizes $q$ because $\sum_\ell\eta_\ell^2\geq\eta^2/n$, with equality only at equal shares. If $\alpha<1$, any unequal division strictly raises $q$. It strictly lowers the payoff whenever reporting is active at equal shares.

Substituting $X=\eta-r^2/2$ in \cref{eq:supp:rich:offender} gives
\[
\mathcal U_n(\eta,\alpha)=B_R\eta-\frac{\beta_R}{2}r^2-\lambda_R q R-\Gamma_n,
\qquad q=b_n(\alpha)\eta^2,
\quad r=r(q).
\]
This objective is continuous on $[0,1]$. If $B_R\leq0$, no total yields more than $-\Gamma_n$, the payoff at zero. At each size, the organizer chooses zero, the smallest maximizing exposure. With nonnegative recruitment costs she chooses the solo option, which takes precedence at a tie. If $B_R>0$, the bounds $0\leq r\leq q\leq\eta^2$ give $R=O(\eta^2)$ near zero. Both $r^2$ and $qR$ are $O(\eta^4)$, and the positive right derivative $B_R$ rules out zero conduct at every size.

For $n>1$, increasing linkage raises $b_n$ and weakly raises $q$ at each total. Because the payoff weakly falls at each feasible total, its maximum also weakly falls. For $n=1$, $b_1=1$ at every share and the payoff is constant in linkage. Once the organizer chooses to act alone, no higher share can make recruitment preferable. At full linkage, $b_n=1$ for all sizes and $V_n^\dagger(1)=V_1^\dagger(1)-\Gamma_n$. The organizer acts alone because recruitment costs are nonnegative and she chooses the smaller coalition at a tie.
\end{proof}


\subsection{Output and assessment precision}
\label{app:proof:meritocracy}

\begin{proof}[Proof of \Cref{prop:promotion:precision}]
Conditional on the two candidates' qualities, the score errors are independent of the retention decision. The stronger candidate stays with probability $1-e_n$ and wins conditional on staying with probability $p$. Her probability of filling the vacancy is $p(1-e_n)$, which gives expected output in \cref{eq:supp:promotion:Y}. Per unit of the quality difference, a marginal increase in $p$ raises output by $1-e_n$ through selection among retained candidates and lowers it by $p e_n'(p)$ through additional exits. At fixed size and positive conduct below the cap, exit is affine in $p$ with intercept $-d_n$. Hence, $p e_n'=e_n+d_n$. Substitution from \cref{eq:supp:promotion:exit} yields \cref{eq:supp:promotion:derivative}, including a zero slope when $2e_n+d_n=1$. At a recruitment threshold where the organizer switches from $n$ to $m>n$, compare the two output schedules at the same $p$. With positive net return and $a_m<a_n$, \cref{eq:supp:promotion:exit} gives $e_m>e_n$. Expected output falls by $(\omega-\omega_0)p[e_m(p)-e_n(p)]$ just above the threshold.
\end{proof}

\section{Conduct caps and zero harassment}
\label{app:robustness}

The organizer's problem in \cref{eq:core:gross-value} also determines conduct and recruitment when the cap binds, when formal accountability vanishes, and when harassment yields a nonpositive net return.

\subsection{Capped conduct and coalition values}
\label{app:robustness:capped}

Let $\eta_n^c$ and $\Pi_n^c$ denote the selected total and the corresponding private payoff when conduct is subject to the cap.

\begin{proposition}
\label{prop:app:capped}
For $\kappa,\tau\geq0$ and $a_n=\tau+\kappa/n>0$, a coalition of size $n$ chooses
\begin{equation}
\eta_n^c=\max\left\{0,\min\left\{\widetilde\beta/a_n,1\right\}\right\}.
\label{eq:app:robustness:capped-conduct}
\end{equation}
The coalition earns $\Pi_n^c=G_n-\Gamma_n$, where its payoff before recruitment costs is
\begin{equation}
G_n=
\begin{cases}
0, &\widetilde\beta\leq0,\\[2pt]
\widetilde\beta^2/(2a_n), &0<\widetilde\beta<a_n,\\[2pt]
\widetilde\beta-a_n/2, &\widetilde\beta\geq a_n.
\end{cases}
\label{eq:app:robustness:capped-value}
\end{equation}
If $a_n=0$, then $G_n=\max\{\widetilde\beta,0\}$. The coalition chooses the cap if $\widetilde\beta>0$ and zero otherwise. At any size, conduct weakly increases with the net return and weakly decreases with $a_n$. At fixed accountability coefficients and net return, conduct weakly increases with size.
\end{proposition}

\begin{proof}[Proof of \Cref{prop:app:capped}]
When $\kappa>0$, equal division minimizes the sanction at each total. When $\kappa=0$, all divisions of that total have the same cost. In both cases the choice of total conduct solves \cref{eq:core:gross-value}. For $a_n>0$, the derivative $\widetilde\beta-a_n\eta$ gives the constrained maximum in \cref{eq:app:robustness:capped-conduct}. Evaluating at zero, the interior optimum, or one gives \cref{eq:app:robustness:capped-value}. The adjacent expressions agree at both boundaries. For $a_n=0$ the objective is linear. At $\widetilde\beta=0$, the organizer's preference for the smallest maximizing total selects zero. The comparisons follow from these choices and from $a_n=\tau+\kappa/n$, which weakly decreases with size.
\end{proof}

The organizer chooses the smallest size maximizing $G_n-\Gamma_n$. This comparison also applies when only some coalitions reach the cap.

For $N\geq2$ and weakly increasing incremental recruitment costs, \Cref{prop:link:minimum} reduces the decision to act alone to a comparison of sizes one and two. Fix $\Lambda>0$, the net return, and recruitment costs. Then, $a_1=\Lambda$ and $a_2=\Lambda(1+\alpha)/2$. The minimum share preventing recruitment is
\[
\bar\alpha^c
=
\min\left\{
\alpha\in[0,1] \;\text{ such that } \;
\Pi_2^c(\alpha)\leq\Pi_1^c(\alpha)
\right\}.
\]
The organizer recruits at least one accomplice below this share and acts alone at or above it. If $0<\widetilde\beta\leq\Lambda/2$, \Cref{prop:link:minimum} gives the threshold explicitly. If $\widetilde\beta\geq\Lambda$, both sizes choose the cap. Their gross payoff difference is $\Lambda(1-\alpha)/4$ and the threshold is $\bar\alpha^c=\max\{0,1-4\gamma_1/\Lambda\}$. For $\widetilde\beta\leq0$, the organizer acts alone at every share.

\paragraph{Zero formal accountability.}

If $\Lambda=\rho\lambda=0$, then $\kappa=\tau=0$ at every linkage share. All sizes attain the same gross value by \Cref{prop:app:capped}. The organizer acts alone because recruitment costs are nonnegative and she chooses the smaller coalition at a tie. The organizer chooses the cap if $\widetilde\beta>0$ and zero otherwise. When $\lambda=0$ but $\rho>0$, protected targets still receive full relief and stay, which reduces the return to harassment.

\subsection{Nonpositive returns and no harassment}
\label{app:robustness:no-harassment}

The organizer chooses zero conduct exactly when $\widetilde\beta\leq0$. At such returns all sizes earn zero before recruitment costs and the organizer chooses the solo option. At any positive return a sufficiently small solo action yields a positive payoff because its benefit is linear in conduct and its sanction is quadratic. Under the benchmark reporting and enforcement institutions, the condition for zero harassment is $(1-\rho)\beta\leq\chi$.

In the promotion application, substituting $\beta=Vp$ gives the condition $p\leq\chi/[(1-\rho)V]$ for zero harassment when $\rho<1$. At $\rho=1$, every target has protected access and stays. The net return $\widetilde\beta=-\chi\leq0$ gives zero conduct.


\section{Generality of the fragmentation mechanism}
\label{app:generality}

\paragraph{Nonlinear benefits and accountability.}

Let $B\zeta(\eta)$ denote the benefit of total harassment $\eta\in[0,\overline\eta]$, with $B,\overline\eta>0$. Each participant who contributes $x$ incurs real cost $c(x)$ and individual accountability cost $a\varphi(x)$. The organizer also incurs pattern accountability cost $d\varphi(\eta)$. Let $a>0$ and $d\geq0$. Write $g_a(x)=c(x)+a\varphi(x)$ for the combined real and accountability costs of an individual contribution. The coalition maximizes
\[
B\zeta(\eta)-\sum_{\ell=1}^n g_a(\eta_\ell)-d\varphi(\eta)-\Gamma_n,
\qquad \eta=\sum_{\ell=1}^n\eta_\ell.
\]
The benchmark sets $\zeta(\eta)=\eta$, $B=\widetilde\beta+\chi$, $c(x)=\chi x$, $\varphi(x)=x^2/2$, $a=\kappa$, and $d=\tau$.\footnote{The two-record investigation yields quadratic expected accountability. The function $\varphi$ here specifies the expected accountability schedule directly.}

Assume $\zeta$, $c$, and $\varphi$ are twice continuously differentiable, with $\zeta(0)=\varphi(0)=\varphi'(0)=0$, $\zeta'>0$, $\zeta''\leq0$, $\varphi''>0$, and $g_a''>0$. The combined individual cost must be strictly convex even if real cost alone is linear or concave. Let $\eta_n$ and $V_n$ denote the optimal total and private payoff at size $n$. We consider parameters for which $0<\eta_n<\overline\eta$ at every size. To vary linkage, set $a=\Lambda(1-\alpha)$ and $d=\Lambda\alpha$ and change $\alpha$ at fixed $\Lambda>0$ and fixed remaining primitives.

\begin{assumption}
\label{ass:app:general}
Under the preceding smoothness and curvature conditions, the following endpoint inequalities suffice for every coalition to choose positive conduct below the cap.
\[
 B\zeta'(0)>g_a'(0)+d\varphi'(0),
\]
\[
 B\zeta'(\overline\eta)<g_a'(\overline\eta/N)+d\varphi'(\overline\eta).
\]
\end{assumption}

\begin{proposition}
\label{prop:general:generality}
Suppose every coalition chooses positive interior conduct. The unique optimal allocation for size $n$ assigns $\eta_n/n$ to each participant. A larger coalition chooses strictly greater total harassment and weakly less conduct per person. Conduct per person strictly falls if $d>0$ or $\zeta$ is strictly concave.

Consider any interval of linkage shares on which $g_a''>0$ and every coalition chooses positive interior conduct. Solo conduct and value are constant on that interval. Increasing linkage strictly reduces conduct within each coalition of two or more and strictly reduces the payoff difference $V_m-V_n$ for every $m>n$.
\end{proposition}

At a given total, strict convexity of $g_a$ makes equal contributions least costly. The coalition chooses its total by equating marginal benefit and marginal cost,
\begin{equation}
B\zeta'(\eta_n)=g_a'(\eta_n/n)+d\varphi'(\eta_n).
\label{eq:general:foc}
\end{equation}
An additional participant lowers the marginal cost of individual contributions at a given total, inducing the group to increase harassment. A shift in accountability from individuals to the pattern puts more weight on the difference between the pattern assessment and the sum of the individual assessments,
\begin{equation}
\varphi(\eta)-n\varphi(\eta/n).
\label{eq:general:gap}
\end{equation}
At positive conduct, this difference increases with membership. For a coalition of two or more, it also increases with the total. A larger coalition loses more from shifting accountability to the pattern.

\begin{proof}[Proof of \Cref{prop:general:generality}]
Strict convexity gives $\sum_\ell g_a(\eta_\ell)\geq n g_a(\eta/n)$, with equality exactly when all contributions are equal. The resulting payoff,
\[
u_n(\eta)=B\zeta(\eta)-n g_a(\eta/n)-d\varphi(\eta)-\Gamma_n,
\]
is strictly concave because $u_n''=B\zeta''-g_a''(\eta/n)/n-d\varphi''<0$. Under \Cref{ass:app:general}, $u_n'(0)>0$ at every size. At the upper endpoint, the second inequality gives $u_N'(\overline\eta)<0$. Because $g_a'(\overline\eta/n)\geq g_a'(\overline\eta/N)$, the derivative is negative for every smaller coalition as well. These conditions ensure an interior maximum. Whenever the maximum is interior, it satisfies \cref{eq:general:foc}.

For $m>n$ and $\eta>0$, $g_a'(\eta/m)<g_a'(\eta/n)$. At the smaller group's optimum, the larger group still has a positive marginal payoff, $u_m'(\eta_n)>0$. Its optimal total satisfies $\eta_m>\eta_n$. Rearranging \cref{eq:general:foc} gives $g_a'(\eta_n/n)=B\zeta'(\eta_n)-d\varphi'(\eta_n)$. The right side weakly decreases with total conduct, strictly so if $d>0$ or $\zeta$ is strictly concave. Because $g_a'$ is strictly increasing, conduct per person weakly falls with size and strictly falls in either stated case.

With $a=\Lambda(1-\alpha)$ and $d=\Lambda\alpha$, a solo actor's total cost is $c(\eta)+\Lambda\varphi(\eta)$ at every share. For $n>1$ and positive conduct, a rise in linkage raises marginal cost at rate $\Lambda[\varphi'(\eta)-\varphi'(\eta/n)]>0$. Strict concavity implies that optimal group conduct falls. Let $F_n(\eta)$ denote the difference in \cref{eq:general:gap}. The envelope theorem gives $\partial V_n/\partial\alpha=-\Lambda F_n(\eta_n)$. Strict convexity and $\varphi(0)=0$ make $\varphi(x)/x$ strictly increasing for $x>0$. At a fixed positive total, $n\varphi(\eta/n)$ strictly decreases with $n$ and $F_n(\eta)$ strictly increases. In addition, $F_1=0$ and $F_n'(\eta)=\varphi'(\eta)-\varphi'(\eta/n)>0$ for $n>1$ and $\eta>0$. Together with $\eta_m>\eta_n$ for $m>n$, these comparisons imply $F_m(\eta_m)>F_n(\eta_n)$. The envelope derivatives now give the strict decline in $V_m-V_n$.
\end{proof}

\paragraph{Recruitment with linear real costs.}

Individual accountability can induce recruitment even with nonlinear benefits. Take $N=2$ and $c(x)=\chi x$ and hold the pattern weight $d>0$ fixed. Suppose $B\zeta'(0)>\chi$ and $B\zeta'(\overline\eta)<\chi+d\varphi'(\overline\eta)$. These inequalities keep conduct positive and interior at every individual weight $a\geq0$. Write $G_n(a)$ for the optimized payoff before recruitment costs and $\Delta(a)=G_2(a)-G_1(a)$ for the gain from an accomplice. At $a=0$, both sizes choose the same total $\eta_0>0$ and $\Delta(0)=0$. Equal division attains the gross value at zero and uniquely minimizes costs for $a>0$. Applying the envelope theorem to the equal-division objectives from the right at zero gives
\[
\Delta'(0+)=\varphi(\eta_0)-2\varphi(\eta_0/2)>0.
\]
The derivative is continuous from the right. For every sufficiently small positive recruitment cost, $\Delta(a)$ crosses that cost from below as $a$ rises from zero. At either size and a given positive total, marginal cost increases with $a$ at rate $\varphi'(\eta/n)>0$. At the switch to hiring, the pair chooses a strictly higher total than the solo actor at that weight by \Cref{prop:general:generality}. For sufficiently large $a$, the organizer acts alone again. The individual accountability cost $an\varphi(\eta/n)$ grows without bound on any range of totals bounded away from zero. Optimal totals approach zero. The bound $0\leq G_n(a)\leq B\zeta(\eta_n)$  implies that both gross payoffs approach zero. The conclusion of exactly two crossings in \Cref{prop:core:induced} uses the single peak of the quadratic recruitment gain.

\paragraph{The role of real conduct costs.}

With linear real costs, every division of total conduct $\eta$ costs $\chi\eta$ in effort. At full linkage every coalition also pays the same pattern cost $\Lambda\varphi(\eta)$. A group can match the solo actor's gross payoff with any division of the optimal total. The organizer acts alone because recruitment costs are nonnegative and she chooses the smaller coalition at a tie.

With nonlinear real costs, dividing the same total among more people can change its cost even at full linkage. Concave real costs favor concentration. Equal sharing can still be optimal if individual accountability carries enough weight to offset that advantage, as in \Cref{prop:general:generality}. If $c(0)=0$ and real costs are strictly convex, dividing a positive total saves real resources even at full linkage.

\subsection{Penalty severity at a fixed evidence rule}
\label{app:severity:fixed-rule}

\begin{proof}[Proof of \Cref{prop:severity}]
The change in the attachment distribution affects only the return to total exposure. The implementation argument in \Cref{app:recruitment} continues to apply. Equal division minimizes the expected sanction at any given total. Write $b_1=1$ and $b_2=b=(1+\alpha)/2<1$. Before recruitment costs, size $n\in\{1,2\}$ yields
\[
G_n(\Lambda)=\max_{0\leq\eta\leq 1}
  \left\{R(\eta)-\frac{\Lambda b_n}{2}\eta^2\right\}.
\]
For $\Lambda>0$ the objective is strictly concave and its derivative at zero is positive. The unique optimum is one if $R'(1)\geq\Lambda b_n$. Otherwise it solves $R'(\eta_n)=\Lambda b_n\eta_n$. Since $R'$ is nonincreasing, $\eta_n$ weakly decreases in $\Lambda$, strictly so while interior. At any interior solo choice the pair's marginal payoff is positive, so $\eta_2>\eta_1$. The envelope theorem gives $G_n'=-b_n\eta_n^2/2$, including where the cap starts to bind. Subtracting the two derivatives gives \cref{eq:severity:gain}.

Now suppose $R$ is strictly concave and $R'(1)<0$. Both choices are interior and converge as $\Lambda\downarrow0$ to the unique maximizer $\eta_0\in(0,1)$ of $R$. Hence $\Delta_1(0)=0$ and $\Delta_1'(0+)=(1-b)\eta_0^2/2>0$. By continuity of the derivative, $\Delta_1$ is strictly increasing on $[0,\delta]$ for some $\delta>0$. For $0<\gamma_1<\Delta_1(\delta)$, the first crossing of $\Delta_1=\gamma_1$ therefore occurs in $(0,\delta)$. The organizer acts alone at equality and recruits just above it. Continuity of each $\eta_n$ and $\eta_2>\eta_1$ give the upward jump. Finally, $\eta_n\leq R'(0)/(\Lambda b_n)$ implies $\eta_n\to0$ as $\Lambda\to\infty$. Since $R(0)\leq G_n\leq R(\eta_n)$, the gain from recruitment tends to zero.
\end{proof}

\paragraph{Uniform attachment.}
For $\widetilde\beta>0$, \Cref{prop:app:capped} gives
\[
\Delta_1(\Lambda)=
\begin{cases}
(1-b)\Lambda/2, &0\leq\Lambda\leq\widetilde\beta,\\
\widetilde\beta-b\Lambda/2-\widetilde\beta^2/(2\Lambda),
   &\widetilde\beta<\Lambda<\widetilde\beta/b,\\
(1/b-1)\widetilde\beta^2/(2\Lambda), &\Lambda\geq\widetilde\beta/b.
\end{cases}
\]
The gain increases up to $\Lambda=\widetilde\beta/\sqrt b$ and decreases thereafter. At the peak it equals $\widetilde\beta(1-\sqrt b)$. At $\Lambda=\widetilde\beta$, where solo conduct first leaves the cap as the penalty rises, it equals $(1-b)\widetilde\beta/2$. Thus the first switch to recruitment raises exposure if and only if
\[
 \frac{1-b}{2}\widetilde\beta<\gamma_1<\widetilde\beta(1-\sqrt b).
\]
At lower costs, including equality at the lower bound, both choices coincide at the cap when recruitment starts. At or above the upper bound the organizer never recruits. Under individual corroboration, $b=1/2$ and the gain rises while only the pair is capped precisely for $\widetilde\beta<\Lambda<\sqrt{2}\widetilde\beta$.

\paragraph{An interior switch.}

In \Cref{fig:severity}, $\rho=1/2$ and $\alpha=0$, so the penalty per finding $\lambda/2$ coincides with $\Lambda$. Set $N=2$, $\beta=2$, and $\chi=1$. For $F(\theta)=(3\theta-\theta^2)/2$, the probability of departure is $(1-\rho)F(\eta)$ and $R(\eta)=(\eta-\eta^2)/2$. The unique maximizer at size $n$ is $\eta_n=1/[2(1+\Lambda/n)]$, with gross payoff $G_n=\eta_n/4$. Both sizes choose interior conduct that strictly decreases with the penalty.

If the accomplice costs $\gamma_1=1/48$ to recruit, the organizer's net gain from hiring is
\[
G_2-G_1-\gamma_1
=-\frac{(\Lambda-1)(\Lambda-2)}{48(\Lambda+1)(\Lambda+2)}.
\]
The organizer hires exactly when $1<\Lambda<2$. As $\Lambda$ rises through one, selected exposure jumps from $1/4$ at the point of indifference to a right-hand limit of $1/3$. At the switch, the solo finding probability is $(1/4)^2=1/16$ and the pair's is $(1/3)^2/2=1/18$, conditional on investigation. At $\Lambda=2$, exposure falls from a left-hand limit of $1/4$ to $1/6$.

\paragraph{Private participation costs.}
Now let the recruit privately observe her participation cost. Set the fixed coordination cost to zero and draw her cost $z$ uniformly on $[\gamma_1-\varepsilon,\gamma_1]$, with $\varepsilon=1/1200$. Only the recruit's participation cost is private. The reimbursement for a given conduct assignment is the same for all types. Under the critical-payment rule, the organizer pays a recruit the cutoff participation cost in addition to the reimbursement. She hires when the gross gain $D=G_2-G_1$ exceeds the recruit's virtual cost $v(z)=2z-(\gamma_1-\varepsilon)$. Near $\Lambda=1$, this condition gives recruitment probability $P=(D-\gamma_1+\varepsilon)/(2\varepsilon)$. Evaluating at $\Lambda=1$ gives $P=1/2$, $D'=1/288$, $\eta_1'=-1/8$, and $\eta_2'=-1/9$, where primes denote derivatives with respect to $\Lambda$. Mean exposure per target is $X=(1-P)\eta_1+P\eta_2$, with derivative
\[
X'=\tfrac12\eta_1'+\tfrac12\eta_2'+P'(\eta_2-\eta_1)=\tfrac1{18}>0.
\]
Each workplace has one active organizer and, with probability $P$, one active accomplice. Mean conduct across active perpetrators is $X/(1+P)$. At $\Lambda=1$ its derivative is $-151/648$. By continuity, mean exposure per target rises and mean conduct per active perpetrator falls throughout a neighborhood of that penalty.

\clearpage

\etocdepthtag.toc{main}
\phantomsection
\hypersetup{bookmarksdepth=0}
\addcontentsline{toc}{section}{Supplement}
\hypersetup{bookmarksdepth=}
\pdfbookmark[0]{Supplement}{supplement-overview}
\etocdepthtag.toc{supplement}

\setcounter{section}{0}
\renewcommand{\thesection}{S\arabic{section}}
\renewcommand{\theHsection}{supplement.\arabic{section}}

\crefalias{section}{supplement}
\crefalias{subsection}{supplement}
\crefalias{subsubsection}{supplement}
\crefalias{appendix}{supplement}
\crefalias{subappendix}{supplement}
\crefalias{subsubappendix}{supplement}

\begin{center}
{\LARGE\bfseries Supplement\par}
\medskip
{\large The Organization of Harassment\par}
\medskip
\end{center}

\bigskip
\begingroup
\singlespacing
\hypersetup{linkcolor=black}
\renewcommand{\contentsname}{Contents of the supplement}
\etocsettagdepth{introduction}{none}
\etocsettagdepth{main}{none}
\etocsettagdepth{appendix}{none}
\etocsettagdepth{supplement}{subsection}
\tableofcontents
\endgroup
\clearpage


\section{Reporting access and numerical illustrations}
\label{supp:reporting}

In the benchmark, only targets with protected access can file a complaint. We allow the institution to extend that access and derive its cost of protecting a larger share of workers. We return to the filing decision in \Cref{sec:reporting-choice}, where all targets can report, to calculate how many file or leave under alternative evidence rules.

\paragraph{Protected access and reporting barriers.}

Each target privately observes her barrier $\xi\in[\underline\xi,\overline\xi]$ to protected reporting. The barrier is independent of attachment. Perpetrators know its distribution $H$, which has positive density $h$ on this interval. Before recruitment, the institution chooses the level of reporting protection $\varsigma\in[\underline\xi,\overline\xi]$ at cost $C_R(\varsigma)$. A worker gains access if her barrier is at most $\varsigma$ and then faces the benchmark reporting payoffs. Assume that $H$ and $C_R$ are twice continuously differentiable, $C_R'\geq0$, and $C_R(\underline\xi)=0$.

\begin{proposition}
\label{prop:supp:reporting-access}
The share of workers with protected access is $\rho=H(\varsigma)$. Choosing protection $\varsigma$ is equivalent to choosing the protected share $\rho\in[0,1]$ at cost $\mathcal C_R(\rho)=C_R(H^{-1}(\rho))$. This cost is weakly increasing in $\rho$. It is convex if and only if $C_R'(\xi)/h(\xi)$ is nondecreasing in $\xi$.

\end{proposition}

Raising protection admits workers whose barriers just exceed the current level. At level $\xi$, the institution's cost rises at rate $C_R'(\xi)$ and access expands at rate $h(\xi)$. The marginal cost per additional worker protected is $C_R'(\xi)/h(\xi)$, as \Cref{supp:proof:reporting-access} shows. With uniform barriers on $[0,1]$ and $C_R(\varsigma)=\mu\varsigma^2/2$ for $\mu>0$, protecting share $\rho$ costs $\mu\rho^2/2$, as in \Cref{supp:design}.

\subsection{Complaint incidence and exit}
\label{supp:reporting:incidence}

When targets choose whether to file, individual review ($\alpha=0$) and full linkage ($\alpha=1$) can rank differently by the number of complaints and by the amount of harassment. In both examples in \Cref{tab:supp:complaints}, full linkage reduces exposure and exit. Complaints rise in the first example and fall in the second. Both use the recruitment problem in \Cref{prop:supp:rich-conduct}, with $N=4$, $\beta_R=0.45$, $\chi_R=0.05$, $\lambda_R=10$, and $\Gamma_n=0.005(n-1)$. The target's gain from a successful complaint and her loss from an unsuccessful one are $(\iota,\varpi)=(0.25,0)$ in the first case and $(0.60,0.15)$ in the second. Within each case, only the linkage share changes.

For a group of given size, the organizer must consider the exposure at which the target first finds filing worthwhile. Write $d=\iota+\varpi$ and $b=b_n(\alpha)$. A complaint succeeds with probability $q=b\eta^2$. Up to and including $\eta_c=\sqrt{\varpi/(db)}$, no worker files and the group's payoff in \cref{eq:supp:rich:offender} is affine in exposure. Above $\eta_c$, the expected gain from filing before its cost is $r=db\eta^2-\varpi$, and the group's payoff is a polynomial of degree six. With $B_R=\beta_R-\chi_R$ and $R$ the probability of filing, its interior stationary points above $\eta_c$ solve
\[
B_R+\lambda_R q r
=2b\eta\bigl[\beta_R d r+\lambda_R R+\lambda_R d q(1-\eta+r)\bigr].
\]
At each size we compare the payoffs at all such points, at zero and one, and at $\eta_c$ if it lies in $[0,1]$. The organizer chooses the highest of the four maximized payoffs. At a tie she takes the smaller group and, within a group, the lowest maximizing exposure.

\begin{table}[htbp]
\centering
\caption{Equilibrium reporting and exit under stronger linkage}
\label{tab:supp:complaints}
\small
\begin{tabular}{@{}lcccccc@{}}
\toprule
Case & $\alpha$ & $n^\dagger$ & $\eta^\dagger$ & $q^\dagger$ & $R$ & $X$ \\
\midrule
Reports rise & $0$ & $4$ & $1.0000$ & $0.2500$ & $0.0020$ & $0.9980$ \\
             & $1$ & $1$ & $0.4301$ & $0.1850$ & $0.0274$ & $0.4291$ \\
\addlinespace
Reports fall & $0$ & $4$ & $1.0000$ & $0.2500$ & $0.0007$ & $0.9993$ \\
             & $1$ & $1$ & $0.4472$ & $0.2000$ & $0.0000$ & $0.4472$ \\
\bottomrule
\end{tabular}
\par\smallskip
\begin{minipage}{\linewidth}
\footnotesize
\raggedright
\textit{Notes.} The selected group size $n^\dagger$ includes the organizer. Total exposure is $\eta^\dagger$. The probability of substantiation, $q^\dagger$, is conditional on filing. The filing and exit probabilities $R$ and $X$ are unconditional. Probabilities and exposure are rounded to four decimal places.
\end{minipage}
\end{table}

An organizer who already recruits can add an accomplice as linkage rises. Take $N=3$, $\beta_R=1$, $\chi_R=0$, $\lambda_R=100$, $\iota=\varpi=1/2$, and $\Gamma_n=0.06(n-1)$. Compare $\alpha=0.1$ and $\alpha=0.2$. When three people divide exposure equally, they reach the cap without inducing a complaint at either share because $b_3(\alpha)<1/2$. Their maximized payoff is $1-0.12=0.88$. A pair chooses the highest exposure at which nobody files, $\sqrt{1/[2b_2(\alpha)]}$. The pair earns $\sqrt{10/11}-0.06>0.88$ at $\alpha=0.1$ and $\sqrt{5/6}-0.06<0.88$ at $\alpha=0.2$. The organizer earns $1/\sqrt{2}$ acting alone at either share. Raising linkage from $0.1$ to $0.2$ makes recruiting a third participant profitable, and the target's exposure rises from $\sqrt{10/11}$ to one.

The pair and the lone organizer stop at the filing cutoff because further exposure would cost them more in expected sanctions than it would earn them from exit. At either size, $b=b_n(\alpha)\geq0.55$. Up to $y=1/\sqrt{2b}$ the target never files, and an additional unit of exposure earns one. Above $y$, the expected gain from filing before costs is $r=b(\eta-y)(\eta+y)\geq\eta-y$ because $2by=\sqrt{2b}\geq1$. The term $1-\eta+r/2$ weakly decreases over $[y,1]$ and at one equals $(b-1/2)/2\geq0.025$. Because $q\geq1/2$, the expected sanction $100qR=100qr(1-\eta+r/2)$ is at least $1.25(\eta-y)$. The additional exit benefit is at most $\eta-y$. For the three-person group, $b<1/2$ and no feasible exposure induces a complaint. Its payoff increases up to the cap.


\section{Promotion competition, retention, and output}
\label{supp:promotion}

When the target has a better chance of promotion, her departure is worth more to the incumbent. If the target also values promotion, she gives up more by leaving. As in \Cref{sec:promotion}, we first hold the distribution of the target's net attachment to the job fixed as her promotion prospects change. We give the target a separate promotion prize to examine how much harassment she is willing to endure to keep her chance of winning.

\subsection{The contest}
\label{sec:promotion:environment}

The incumbent can organize harassment against the only other candidate for an internal promotion. The incumbent would produce $\omega_0$ in the position, and the target would produce $\omega\geq\omega_0$. The workers know both qualities. The committee must fill the position from these two candidates. It commits to promoting the higher-scoring candidate if both stay, and it promotes the incumbent for certain if the target leaves. Potential accomplices are outside the contest and receive no independent benefit from the target's departure.

A monetary sanction leaves either candidate eligible for promotion. If a finding disqualified the incumbent, a target who reported and stayed could gain the promotion through that finding. Both the incumbent's gain from her rival's departure and expected output in the promoted position would then depend on the finding. The target's attachment and access to protected reporting are described in \Cref{sec:core} and are independent of quality and assessment precision.\footnote{ \Cref{supp:promotion:target-prize} allows career prospects to enter the target's payoff separately.}

The committee observes scores only after the target decides whether to stay. With noise level $\sigma>0$ and score errors $\varepsilon_T$ and $\varepsilon_0$ for the target and incumbent, their respective scores are $\omega+\sigma\varepsilon_T$ and $\omega_0+\sigma\varepsilon_0$. The errors are independent draws from the same continuous distribution and are independent of qualities, attachment, and protected access. Harassment, reports, and sanctions leave the scores unchanged. Let $G$ be the distribution function of $\varepsilon_0-\varepsilon_T$. Conditional on staying, the target wins with probability
\[
p(\omega,\sigma)=G\bigl((\omega-\omega_0)/\sigma\bigr).
\]
Assume that $G$ has a continuous density that is positive at every value of $(\omega-\omega_0)/\sigma$ in the comparison. At fixed noise, a higher-quality target is more likely to win. At fixed qualities, reducing noise raises the target's chance of winning if $\omega>\omega_0$. At equal qualities, each candidate wins with probability one-half at every precision.\footnote{\citet{Lazear1989}, \citet{chen2003}, and \citet{Muenster2007} study sabotage in tournaments and promotion contests. \citet{ChowdhuryGuertler2015} review this literature. \citet{GuertlerEtAl2013} study the information available to tournament participants. Here the workers know the qualities, and precision changes how well the committee can distinguish the candidates.}

The incumbent values promotion at $V>0$. The target's departure raises the incumbent's chance of winning from $1-p$ to one. A departure adds $Vp$ to the incumbent's expected payoff. Only unprotected targets leave in response to harassment. The departure benefit and net marginal return to conduct are
\begin{align}
\beta(\omega,\sigma)&=Vp(\omega,\sigma), \label{eq:promotion:gross-benefit}\\
\widetilde\beta(\omega,\rho,\sigma)&=(1-\rho)Vp(\omega,\sigma)-\chi. \label{eq:promotion:net-benefit}
\end{align}
At fixed institutional policy with $\rho<1$, a higher-quality target gives the incumbent more to gain from exclusion.\footnote{\citet{FriebelRaith2004} analyze how managers threatened by capable subordinates can distort recruitment and development. Hierarchical communication can limit that abuse in their setting. Here the incumbent recruits other workers to induce a rival to leave.}

\paragraph{Competitive threat and recruitment.}

When $\widetilde\beta\leq0$, the marginal benefit of exclusion is no greater than the real marginal cost of conduct. The incumbent chooses zero harassment. For $\rho<1$, the condition is
\begin{equation}
p(\omega,\sigma)
\leq
\frac{\chi}{(1-\rho)V}.
\label{eq:promotion:no-harassment}
\end{equation}
At $\rho=1$, all targets have protected access and stay. The incumbent chooses zero conduct.

Let $n^*(\omega)$ and $\eta^*(\omega)$ denote the selected group size and intensity. When a group chooses positive conduct below the cap, its intensity is proportional to the net return to harassment. If the group with one additional member would also choose positive conduct below the cap, the gross gain from that recruit is proportional to the squared return, by \cref{eq:core:eta-n,eq:core:delta}.

\begin{proposition}
\label{prop:promotion:selection}
Hold the incumbent's quality, prize, score noise, costs, and institutional policy fixed, with $\rho<1$ and $\kappa>0$. The following comparisons hold as target quality increases.
\begin{enumerate}[label=(\roman*)]
\item Selected group size and total harassment are weakly increasing in target quality, including when the cap binds. Conduct is zero at nonpositive net returns. At fixed size, positive conduct below the cap rises strictly with quality. At a recruitment threshold with positive net return, the incumbent selects the smaller group at equality, and total intensity jumps upward immediately above the threshold.
\item Suppose $N\geq2$, marginal recruitment costs are weakly increasing, $\Lambda>0$, and $0<\widetilde\beta<\Lambda/2$. The minimum linkage share in \Cref{prop:link:minimum} strictly increases with target quality wherever that share lies in $(0,1)$.
\end{enumerate}
\end{proposition}

A stronger target can face both a larger group and more conduct from each perpetrator. At fixed size and positive conduct below the cap, the incumbent responds to a higher return to exclusion by assigning more conduct to everyone in the group. The higher return can also make an additional recruit profitable.\footnote{Let $N=2$, $\kappa=\tau=1$, and $\gamma_1=0.03$. A target generating $\widetilde\beta=0.2$ faces solo intensity $0.1$. At $\widetilde\beta=0.8$, two perpetrators each contribute $4/15$. Both choices are interior.} Once equilibrium intensity reaches one, it stays there as quality rises. \Cref{app:proof:promotion} gives the proof.

\subsubsection{Retention and lost output}
\label{sec:promotion:retention}

Suppose target quality varies across the population, with the incumbent's quality fixed at $\omega_0$ in every contest. Hold the other primitives fixed. Protected targets stay, and the share of unprotected targets who leave equals the selected intensity. A target of quality $\omega$ departs with probability $e^*(\omega)=(1-\rho)\eta^*(\omega)$.

\begin{proposition}
\label{prop:promotion:retention}
In the benchmark, suppose $\E[|\omega|]<\infty$ and $e^*(\omega)$ varies across the population with positive probability. Average quality among departing targets exceeds the population mean, and average quality among retained targets falls below it. Let $\bar e=\E[e^*(\omega)]$ denote the share who leave. The difference in mean quality is
\begin{equation}
\E[\omega\mid\text{exit}]-\E[\omega\mid\text{remain}]
=\frac{\Cov(\omega,e^*(\omega))}{\bar e(1-\bar e)}>0.
\label{eq:promotion:quality-gap}
\end{equation}
\end{proposition}

A target with a high probability of exit receives more weight among departing workers and less among those who stay. Because stronger rivals face weakly more harassment, departures give greater weight to higher qualities whenever exit probabilities vary. A recruitment threshold can create such variation even between workers of similar quality. If exit probabilities are constant, as when conduct is zero or capped throughout the population, the average quality of those who stay equals the population mean whenever some workers stay.\footnote{\Cref{app:proof:retention} covers discrete and continuous quality distributions.}

Conditional on staying, the target wins with probability $p$ and produces $\omega-\omega_0$ more than the incumbent when promoted. Her departure costs the organization
\begin{equation}
\delta(\omega,\sigma)=p(\omega,\sigma)(\omega-\omega_0)
\label{eq:promotion:output-loss}
\end{equation}
in expected output in the promoted position. Relative to retaining every candidate under the same assessment rule, expected lost output is $\E[e^*(\omega)\delta(\omega,\sigma)]$. This loss is strictly positive when a strictly better candidate departs with positive probability. At fixed protection, enforcement scale, score noise, and distribution of qualities, stronger linkage weakly reduces this loss by reducing conduct within a group or discouraging recruitment. An employer who can fill the vacancy externally would also need to account for the replacement's output.

\paragraph{Assessment precision and linked evidence.}

Whether more accurate assessment raises expected output depends on how many targets leave before the committee sees their scores. \Cref{prop:promotion:precision} gives the local effect at a fixed group size and the output loss when the incumbent recruits another worker. Changing the evidence rule can change both harassment and departures at the same assessment precision.

\paragraph{Linkage and the return to precision.}

Use the benchmark in \Cref{sec:promotion:environment} and fix a pair of qualities with $\omega>\omega_0$ for the comparison across linkage shares. Suppose $0<\rho<1$, $\Lambda=\rho\lambda>0$, and $0<\widetilde\beta<\Lambda/N$. Under the last condition every group chooses positive conduct below the cap at every linkage share. When comparing the minimum linkage share across target qualities or levels of score noise, vary only the quality or noise in question.

\begin{corollary}
\label{cor:supp:quality-linkage}
At fixed target quality and score noise, stronger linkage weakly reduces the equilibrium exit probability $e^*$ and the cost adjustment for the selected coalition $d^*=d_{n^*}$ in \cref{eq:supp:promotion:exit}. For $N\geq2$ with weakly increasing marginal recruitment costs, the minimum linkage share needed to prevent recruitment strictly increases with quality and strictly decreases with score noise wherever that share is interior. This threshold comparison requires only $0<\widetilde\beta<\Lambda/2$ in place of $0<\widetilde\beta<\Lambda/N$.
\end{corollary}

Stronger linkage reduces the gain from sharing conduct. At a given assessment precision, the incumbent can respond by reducing total harassment at the same size or by dropping recruits. Both the exit probability and the cost adjustment then weakly fall. The condition $2e^*+d^*>1$ for an increase in precision to lower output at constant group size becomes harder to satisfy. A more productive rival gives the incumbent more to gain from exclusion and can require a higher linkage share to prevent recruitment. \Cref{supp:proof:quality-linkage} gives the proof.

For example, let $N=2$, $\Lambda=1$, and $\gamma_1=0.015$. Consider two target qualities that give the incumbent net returns of $0.2$ and $0.3$, respectively. The minimum linkage shares that prevent recruitment are $1/7$ and $1/2$. Both targets face a group for $\alpha<1/7$. Only the stronger target faces a group for $1/7\leq\alpha<1/2$. Both face the incumbent alone for $\alpha\geq1/2$.

\subsection{An explicit promotion payoff for the target}
\label{supp:promotion:target-prize}

Now give the target a known promotion prize $V_T\geq0$. Retain the same contest, reporting protection, linear conduct cost, and compensation contracts. Let the target's attachment to the job apart from promotion, $\theta_0$, be uniform on $[0,1]$ and independent of quality, score errors, and reporting access. Only the target knows her attachment and access before the perpetrators choose conduct. Write $c_\rho=1-\rho$ for the unprotected share and $p=p(\omega,\sigma)$ for the probability that the target wins if she stays. By staying she preserves an expected promotion gain $h=V_Tp$. A protected target who reports receives $\theta_0+h$. Staying silent gives $\theta_0+h-\eta$, and leaving gives zero. At positive conduct, protected workers report and stay. An unprotected target leaves if $\theta_0<\eta-h$. The resulting exit probability is
\begin{equation}
e(\eta,p)=c_\rho \, \max\{\eta-h,0\}.
\label{eq:supp:target-prize:exit}
\end{equation}
At zero conduct, everyone stays silent. Because $\eta\leq1$ and $h\geq0$, the fraction $\max\{\eta-h,0\}$ cannot exceed one.

The organizer gains $Vp$ from a departure and receives an expected gross benefit $Vp\,e(\eta,p)$ from harassment. Reporting and the evidence rule still give a group of size $n$ the cost coefficient $a_n=\tau+\kappa/n$. Write $b=c_\rho Vp-\chi$ for the benchmark net marginal return. Whenever harassment induces departures, the target's career incentive lowers the probability of exit by $c_\rho h$ at a given intensity. It reduces the organizer's expected benefit by $H=c_\rho Vp\,h$ relative to the benchmark. For each size, let $\eta_n^c(b)$ be the benchmark intensity and $\Pi_n^c(b)$ the corresponding private payoff, including recruitment cost $\Gamma_n$, as in \Cref{prop:app:capped}. The organizer can earn zero by forgoing harassment.

\begin{proposition}
\label{prop:supp:target-prize}
Assume nonnegative, weakly increasing recruitment costs with $\Gamma_1=0$, and use the benchmark selection and contracting rules.
\begin{enumerate}[label=(\roman*)]
\item At size $n$, the organizer's maximized payoff is $\max\{-\Gamma_n,\Pi_n^c(b)-H\}$. She initiates harassment if and only if $\max_n\Pi_n^c(b)>H$. When she initiates, she chooses the benchmark group and intensity, and that intensity exceeds $h$. Otherwise, she recruits nobody and chooses zero conduct. In particular, $h\geq1$ precludes exit and harassment.
\item Holding $p$, protection, the enforcement scale, and costs fixed, increasing linkage weakly reduces initiation, selected size, intensity, and exit. At full linkage the organizer acts alone or forgoes harassment.
\item Suppose $c_\rho>0$, $\kappa>0$, and $0<b<a_N$. A campaign profitable at one $p$ remains profitable as $p$ rises within the range $0<b<a_N$. Each profitable coalition chooses $\eta_n^c>2h$. Once the organizer initiates harassment, selected size is weakly increasing in $p$. Exit rises on every interval of constant size and jumps upward immediately above a threshold at which the group increases in size.
\item Fix $\omega>\omega_0$. For a profitable coalition with positive interior intensity, the precision test in \cref{eq:supp:promotion:derivative} applies with $e_n=c_\rho(\eta_n^c-h)$ and $d_n=c_\rho\chi/a_n$. Recruitment between two profitable interior choices again lowers output immediately above the threshold.
\end{enumerate}
\end{proposition}

At a given $p$, the target's prize reduces the return to every exit-inducing campaign by the same amount $H$. It can prevent the organizer from initiating harassment. Among profitable coalitions the organizer's ranking is unchanged. If all groups choose positive interior conduct and the selected campaign is profitable, the incumbent increases harassment as $p$ rises by enough to outweigh the target's stronger incentive to stay. Once conduct reaches the cap, the target can still gain from a better chance of promotion. Departures can become less likely among more productive targets. \Cref{supp:proof:target-prize} gives the proof.

\subsection{Equal-prize examples and capped intensity}
\label{supp:promotion:target-prize:examples}

In the equal-prize comparison in \Cref{sec:promotion}, $\rho=0.2$, $\lambda=1$, $\alpha=0$, $V=V_T=1/8$, $\chi=0$, and $p=0.8$. The net marginal return is $b=0.08$, the target's expected prize from staying is $h=0.1$, and the reduction in the organizer's expected benefit is $H=0.008$. The cost coefficients are $a_1=0.2$ and $a_2=0.1$. The lone incumbent earns $b^2/(2a_1)-H=0.008$. With one potential accomplice and $\gamma_1=0.01$, she earns $b^2/(2a_2)-H-\gamma_1=0.014$ by recruiting and strictly prefers the pair. Full linkage sets $a_2=a_1=0.2$ and leaves the recruitment cost positive, making solo conduct more profitable.

Suppose the same group runs a profitable campaign at the conduct cap over a range of promotion probabilities. Conduct stays at one throughout this range. For $\omega>\omega_0$, substituting this intensity into the exit probability and into expected output gives
\begin{equation}
e_n=c_\rho(1-V_Tp),
\; \text{ and }\;
\frac{1}{\omega-\omega_0}\frac{\partial Y_n}{\partial p}
=\rho+2c_\rho V_Tp\geq0,
\label{eq:supp:target-prize:capped-output}
\end{equation}
provided that $V_Tp<1$. At the point where intensity first reaches one, the displayed derivative is the derivative from the capped side. Within the capped range, exit strictly decreases in $p$ if $c_\rho V_T>0$. The target gains from a better chance of promotion, but the incumbent cannot raise harassment further.

For an equal-prize example, let $N=1$, $\rho=0.2$, $\lambda=1.5$, $V=V_T=0.6$, and $\chi=0.01$, giving $a_1=0.3$. The two target qualities are equally likely. Conditional on staying, the target wins with probability $0.65$ at the lower quality and $0.70$ at the higher quality. In both cases the incumbent chooses intensity one and earns a strictly positive payoff, as shown in \Cref{tab:supp:target-prize:cap}.
\begin{table}[htbp]
\centering
\caption{Target promotion incentives at capped harassment intensity}
\label{tab:supp:target-prize:cap}
\begin{tabular}{@{}lccc@{}}
\toprule
Win probability if she stays, $p$ & Intensity & Campaign payoff & Exit probability \\
\midrule
$0.65$ & $1$ & $0.03032$ & $0.488$ \\
$0.70$ & $1$ & $0.03488$ & $0.464$ \\
\bottomrule
\end{tabular}
\end{table}

The higher-quality target leaves with probability $0.464$, compared with $0.488$ for the lower-quality target. For example, independent standard normal score errors, $\sigma=1$, and $\omega_0=0$ give qualities $\sqrt{2}\Phi^{-1}(0.65)$ and $\sqrt{2}\Phi^{-1}(0.70)$, where $\Phi$ is the standard normal distribution function. The covariance of quality and exit is negative. Average quality among workers who leave falls below the population mean, and average quality among those who stay exceeds it. At a given competitive threat, stronger linkage still weakly reduces exit, as in \Cref{prop:supp:target-prize}.


\section{Recruitment with private participation costs}
\label{supp:recruitment}

An accomplice who privately knows her participation cost may receive more than that cost to join. The organizer must commit to a compensation rule before workers report their costs. She needs to give each worker a reason to disclose her costs truthfully and to carry out the assigned conduct. Reporting to the employer and the evidence rule remain as in the benchmark.

\paragraph{Information and recruitment contracts.}

Assume $\kappa>0$ and the positive interior condition in \cref{eq:core:interiority}. The return to conduct, its real cost, and the accountability coefficients are public. As in \Cref{app:recruitment:implementation}, the organizer and a recipient can both verify whether that recipient carried out her assignment. The organizer can commit to payments conditional on compliance and faces no binding financing constraint.

Each of the $N-1$ potential accomplices privately observes the fixed cost $z_j$ that she incurs if she joins. The costs are independent draws from a common distribution $F_z$ on $[\underline z,\overline z]$, where $0\leq\underline z<\overline z<\infty$. Assume $F_z$ is continuously differentiable with strictly positive density $f_z$.

In addition to the workers' participation costs, a group of size $n$ costs the organizer a publicly known amount $C_n$ to coordinate. We assume $C_1=0$ and nonnegative, weakly increasing increments. The organizer may need to pay a recruit more than her participation cost to elicit a truthful report.

Before workers report their costs, the organizer commits to a mechanism that specifies whom she recruits, what each recruit will do, and how much she will pay. She maximizes her expected private payoff subject to truthful reporting and voluntary participation. For every vector of other reports, each worker must find it optimal to report her own cost truthfully. A worker recruited after a truthful report must receive a nonnegative expected payoff. She can earn zero by refusing.

The cost reports determine the participation payment $p_j\geq0$ and assigned raw action $\overline x_j$ of each selected worker $j$. The assigned actions sum to at most one. If a recruit chooses raw action $x_j$, she receives the transfer
\begin{equation}
T_j(x_j,\overline x_j,p_j)
=
\begin{cases}
p_j+\chi\overline x_j+\dfrac{\kappa}{2}\overline x_j^2,
& \text{if }x_j=\overline x_j,\\[4pt]
0,
& \text{otherwise}.
\end{cases}
\label{eq:supp:procurement:transfer}
\end{equation}
A recruit who carries out her assignment earns at least $p_j-z_j$ because her bounded contribution cannot exceed her assigned raw action. Deviating forfeits the transfer and gives at most $-z_j$. When the recruits comply, the organizer can choose her own action to keep the raw total within the cap. Exceeding it leaves the exit benefit, pattern sanction, and transfers unchanged and can only raise her own costs. After any set of acceptances, the rule that selects the lowest-maximizing raw total keeps conduct within the cap. Each worker who accepts earns exactly $p_j-z_j$.

To calculate the cost of hiring workers with private information, we use the single-parameter method of \citet{myerson1981}. It accounts for the expected payments needed to elicit costs truthfully by assigning a worker with cost $z$ the \emph{virtual participation cost}
\begin{equation*}
v(z)=z+\frac{F_z(z)}{f_z(z)}.
\end{equation*}
The term $F_z(z)/f_z(z)$ captures the payments above actual participation costs that truthful reporting requires in expectation.

\begin{assumption}
\label{ass:supp:regular-costs}
The virtual participation cost $v(z)$ is strictly increasing.
\end{assumption}

Under this assumption, ranking workers by their reported participation costs also ranks them by virtual cost. At any fixed group size, selecting the workers who report the lowest costs minimizes the sum of the recruits' virtual costs.

\paragraph{Optimal recruitment.}

The organizer ranks potential recruits by their reported costs, lowest first. Adding the $r$th accomplice expands the group from $r$ to $r+1$ perpetrators. The gross gain $\Delta_r$ in \cref{eq:core:delta} must cover the worker's virtual participation cost and the additional coordination cost $C_{r+1}-C_r$. Successive gross gains weakly fall and both costs weakly rise. If the next worker yields no positive net gain, hiring more workers cannot raise the organizer's payoff.

\begin{proposition}
\label{prop:supp:private-recruitment}
Under \Cref{ass:supp:regular-costs}, let $z_{(1)}\leq\cdots\leq z_{(N-1)}$ be the ordered cost reports. An optimal truthful and voluntary recruitment mechanism selects the $m^*$ lowest-cost accomplices, where
\begin{equation}
m^*
=
\sum_{r=1}^{N-1}
\ind\!\left\{
\Delta_r
>
v\!\left(z_{(r)}\right)
+
C_{r+1}-C_r
\right\}.
\label{eq:supp:procurement:rule}
\end{equation}
The indicator in \cref{eq:supp:procurement:rule} equals one when the gain from a recruit strictly exceeds her virtual participation cost plus the additional coordination cost, and zero otherwise. The mechanism takes fewer recruits at a tie and uses a fixed priority rule for identical reports.

Holding all other reports fixed, each worker who is recruited receives a participation payment equal to the supremum of the cost reports for which she would be recruited. A worker recruited at every admissible report receives $\overline z$. Workers who are not recruited receive zero. Together with reimbursement for assigned conduct in \cref{eq:supp:procurement:transfer}, these payments make truthful reporting optimal and participation voluntary at every cost profile. The $n^*=1+m^*$ perpetrators divide conduct equally, each with assignment $\eta_{n^*}/n^*$.
\end{proposition}

A recruit whose cost is strictly below her cutoff keeps the difference between the cutoff payment and her own cost. Paying this rent can make an additional worker unprofitable to recruit even when the gross gain would cover her actual participation cost and the extra cost of coordination. The gross conduct gain is the same as in the benchmark. \Cref{supp:proof:private-recruitment} derives the payment rule.


\subsection{Individual accountability and recruitment}
\label{supp:recruitment:accountability}

Consider an organizer with one potential accomplice ($N=2$). Vary individual accountability $\kappa>0$, holding $\widetilde\beta$, $\tau>0$, $C_2$, and the cost distribution fixed. Assume $0<\widetilde\beta<\tau$, which keeps conduct positive and below the cap at both sizes throughout the comparison. The organizer's gain from sharing conduct now determines which cost types she recruits and how often recruitment occurs.

\Needspace{4\baselineskip}
\begin{proposition}
\label{prop:supp:private-induced}
Under \Cref{ass:supp:regular-costs}, the organizer recruits a worker of cost $z$ exactly when $v(z)+C_2<\Delta_1(\kappa)$, with $\Delta_1$ given by \cref{eq:core:delta}. Write $t=\Delta_1(\kappa)-C_2$. The recruitment probability equals $F_z(v^{-1}(t))$ for $v(\underline z)<t<v(\overline z)$, zero for $t\leq v(\underline z)$, and one for $t\geq v(\overline z)$. It weakly increases up to $\kappa=\sqrt{2}\tau$ and weakly decreases thereafter. On either side the change is strict when the cutoff lies inside the support. Recruitment has positive probability at some $\kappa$ if and only if $C_2+v(\underline z)<\Delta_1(\sqrt{2}\tau)$.

For any cost $z$ with $0<C_2+v(z)<\Delta_1(\sqrt{2}\tau)$, the organizer recruits if and only if $\kappa$ lies strictly between the two solutions of $\Delta_1(\kappa)=C_2+v(z)$. She acts alone at both thresholds. Total intensity jumps up immediately above the lower threshold and down at the upper threshold. Each jump has magnitude $2[C_2+v(z)]/\widetilde\beta$.

\end{proposition}

At low individual accountability, an increase in $\kappa$ raises the amount the organizer can save by sharing conduct. At high accountability, the perpetrators reduce total conduct enough that the gain from sharing falls. A worker joins only if that gain exceeds her virtual participation cost plus the cost of coordination.

For a worker whose participation cost satisfies the proposition's two-threshold condition, total conduct jumps as the organizer begins to recruit just above the lower threshold. Workers with different costs reach that threshold at different values of $\kappa$. With a continuous cost distribution, both the probability of recruitment and average conduct are continuous in $\kappa$, even though average conduct need not fall throughout. \Cref{supp:proof:private-induced} gives the proof.

\section{Institutional design}
\label{supp:design}

In \Cref{sec:policy:welfare}, the institution chooses how often to link records at given levels of reporting protection and enforcement. Here it chooses all three instruments before recruitment. It sets the share of targets with protected reporting access, $\rho\in[0,1]$, the share of investigations using target-level corroboration, $\alpha\in[0,1]$, and the enforcement scale, $\lambda\in[0,\overline\lambda]$, with $0<\overline\lambda<\infty$. Then, the organizer chooses group size and conduct subject to the cap in \Cref{prop:app:capped}. We hold fixed the organizer's private value of exit $\beta$, the marginal real cost of conduct $\chi$, and the publicly known recruitment costs $\Gamma_n$.

Here and in \Cref{supp:heterogeneous}, targets have the payoffs in \Cref{sec:core}. Their attachment is uniform on $[0,1]$ and independent of access to protection. \Cref{supp:promotion:target-prize} considers a separate promotion prize for the target. The proofs for institutional design are in \Cref{supp:proofs:design}.


\subsection{Social loss and the costs of linkage}
\label{supp:design:loss}

At total conduct $\eta$, let $h_A(\eta)$ denote the expected loss from an unprotected target's decision to stay or leave. An unprotected target with attachment $\theta<\eta$ leaves, gives up $\theta$, and imposes an additional exit loss $A-1\geq0$. One who stays bears the conduct loss $\eta$. Integrating over attachment gives
\[
h_A(\eta)=\int_0^\eta(A-1+\theta)\,\dd\theta+\int_\eta^1\eta\,\dd\theta
=A\eta-\eta^2/2.
\]
Protected targets receive relief from the modeled continuation loss. Any irreversible harm incurred before relief would enter separately. The loss from conduct in \Cref{sec:policy:welfare} is $H(\eta,\rho)=(1-\rho)h_A(\eta)+\chi\eta$, including the resources participants spend on conduct. The institution pays $C(\alpha)=\upsilon\alpha+\psi\alpha^2/2$ for linkage, $\mu\rho^2/2$ for protection, and $\nu\lambda^2/2$ for enforcement, with $\upsilon\geq0$ and $\psi,\mu,\nu>0$. Up to policy-independent constants, social loss for a group of size $n$ is
\begin{equation}
\mathcal L_n=H(\eta_n,\rho)+\Gamma_n+C(\alpha)+\frac{\mu}{2}\rho^2+\frac{\nu}{2}\lambda^2.
\label{eq:supp:design:loss}
\end{equation}
Recruitment costs $\Gamma_n$ cover real participation and coordination costs. A monetary promotion prize of fixed size is a transfer. In the promotion application, we measure output in the position even when candidates value promotion differently.

Erroneous findings can account for the linear term in the cost of linkage. Suppose the same evidence rule applies to a separate, fixed unit mass of background investigations with no underlying misconduct. Their volume is independent of complaints by the modeled target, reporting protection, and the sanction per finding. Each investigation produces two independent records about the same target. A record contains a spurious trace with probability $\epsilon\in[0,1]$. Conditional on a trace, the record names one of $J\geq2$ employees uniformly, independently across records. An erroneous finding that misconduct occurred imposes a real loss $\ell_0>0$, even if no employee is sanctioned. Individual corroboration requires both traces to name the same employee. Target-level corroboration, used with probability $\alpha$, accepts any two traces.

\begin{lemma}
\label{lem:supp:false}
In a background investigation, the probabilities of an erroneous finding under individual and target-level corroboration are $q_{\mathrm I}^0=\epsilon^2/J$ and $q_{\mathrm P}^0=\epsilon^2$, respectively. Relative to individual corroboration in all cases, the mixed rule adds expected loss $\upsilon\alpha$, where $\upsilon=\ell_0\epsilon^2(1-1/J)$.
\end{lemma}


\paragraph{Policy choices for a fixed coalition.}

Fix a coalition of size $n$. Its members face a net marginal return of $B=(1-\rho)\beta-\chi$ and an accountability coefficient of $a_n=\Lambda m_n/n$, where $\Lambda=\rho\lambda$ and $m_n=1+\alpha(n-1)$. When $0<B<a_n$, they choose total conduct $\eta_n=B/a_n$ by \Cref{prop:app:capped}. On this interior range, increasing protection or enforcement reduces conduct at fixed size. Increasing linkage reduces conduct for $n>1$ and leaves solo conduct unchanged. The marginal social loss from conduct is
\[
M(\eta,\rho)=(1-\rho)(A-\eta)+\chi.
\]

\begin{proposition}
\label{prop:supp:design-wedge}
At any fixed policy and size, zero conduct minimizes social loss if the institution can choose conduct directly. At an equilibrium with positive conduct below the cap, the marginal social loss from conduct is strictly positive. If adjacent coalitions tie in private payoff and $0<\eta_n<\eta_{n+1}<1$, the larger coalition imposes strictly greater social loss.
\end{proposition}

\begin{proposition}
\label{prop:supp:design-policy}
Consider an interior local policy optimum with positive conduct below the cap. Suppose the selected size $n$ is constant in a neighborhood of the optimum. Writing $M=M(\eta_n,\rho)$, the first-order conditions for the three instruments are
\begin{align}
\upsilon+\psi\alpha &= M\eta_n(n-1)/m_n, \notag\\
\nu\lambda &= M\eta_n/\lambda, \label{eq:supp:design:foc-lambda}\\
\mu\rho &=h_A(\eta_n)+M\eta_n(\beta/B+1/\rho). \label{eq:supp:design:foc-rho}
\end{align}
At fixed $(\rho,\lambda,n)$, loss is strictly convex in linkage on any interval of positive interior conduct with $\eta_n\leq2/3$ throughout. Such an interval has at most one stationary point. Conditional on $n=1$, loss is minimized at $\alpha=0$.
\end{proposition}

At a positive interior choice, greater enforcement reduces conduct within the coalition. Greater linkage does so only when the organizer recruits. The marginal benefit of each instrument is the amount of conduct it prevents at the margin multiplied by the marginal social loss from conduct. Increasing protection also gives newly protected targets relief from the expected loss $h_A(\eta_n)$. This direct benefit accounts for the first term on the right of \cref{eq:supp:design:foc-rho}. Linkage can be worth paying for even when the organizer acts alone if a lower share would induce her to recruit.


\subsection{Policy mix and conditional comparative statics}

\begin{corollary}
\label{cor:supp:design-mix}
At an interior local optimum as in \Cref{prop:supp:design-policy}, with $n>1$, the policy mix satisfies
\begin{align*}
(\upsilon+\psi\alpha)m_n &=\nu\lambda^2(n-1),
\\
\mu\rho &=h_A(\eta_n)+\nu\lambda^2(\beta/B+1/\rho).
\end{align*}
Hold $(\rho,\lambda,n)$ fixed with $n>1$. At a conditional local minimum $\widehat\alpha\in(0,1)$ with positive interior conduct and $\mathcal L_{n,\alpha\alpha}>0$, optimal linkage locally decreases with $\upsilon$ and $\psi$, and increases with $A$, holding other primitives fixed. It also increases with $\beta$ whenever $(1-\rho)(A-2\eta_n)+\chi>0$ at $\widehat\alpha$. In particular, this condition holds when $\eta_n<1/2$.
\end{corollary}

When the organizer values the target's exit more, a fixed multi-person group chooses more conduct. At that higher intensity, a marginal increase in linkage prevents more conduct, but each unit prevented saves less social loss. The inequality in the corollary identifies when the first effect is larger and the institution chooses more linkage, holding protection, enforcement, and coalition size fixed.

\paragraph{Global institutional choice.}

At each policy $\mathbf p=(\rho,\alpha,\lambda)\in\mathcal P=[0,1]^2\times[0,\overline\lambda]$, the organizer chooses her preferred coalition and its conduct subject to the cap. She chooses the smaller coalition at a tie in private payoff and the lowest maximizing conduct within a coalition. Let $\mathcal L(\mathbf p)$ be the social loss in \cref{eq:supp:design:loss} at those choices. The institution minimizes this loss over all policies, including policies at which the group changes size, conduct reaches its cap, or a policy instrument reaches an endpoint.

\begin{proposition}
\label{prop:supp:design-global}
An optimal policy exists for every finite $N$. The least costly policy eliminating conduct is $(\rho^0,0,0)$, where $\rho^0=\max\{0,1-\chi/\beta\}$. Its loss is $\mu(\rho^0)^2/2$. If $\beta\leq\chi$, the zero policy is globally optimal. If $\beta>\chi$, every optimal policy has positive reporting access.
\end{proposition}

At a private tie, the smaller coalition incurs weakly lower recruitment costs and chooses weakly less conduct. Selecting that coalition and its lowest privately optimal conduct minimizes social loss among the organizer's optima. This includes the case $B=a_n=0$, when she chooses zero conduct. Loss at a switch can fall to the value from the smaller coalition, which allows a minimum to be attained even when group size changes discontinuously.

With $N=2$, let $\afront(\rho,\lambda)=\bar\alpha$ be the minimum linkage share that prevents recruitment at the specified protection and enforcement levels. Once the organizer acts alone, further linkage costs more without changing conduct. The institution need only compare policies that permit recruitment with those using exactly $\afront(\rho,\lambda)$, allowing protection and enforcement to vary in each case. If $\beta>\chi$, even at zero enforcement a small increase in protection from zero gives newly protected targets relief. This gain is first order in the share gaining access, whereas the cost of protection is quadratic.

\section{Common policy across target types}
\label{supp:heterogeneous}

\paragraph{Target heterogeneity and recruitment thresholds.}

The institution must choose the same reporting protection and linkage for all targets, before it learns the target's type $t\in\{\mathrm L,\mathrm H\}$. The organizer and her one potential accomplice ($N=2$) observe the type before the organizer offers to recruit and before either participant chooses conduct. Fix enforcement at $\lambda>0$ and let $\pi\in(0,1)$ be the probability of type $\mathrm H$. Both types have the same access to protection and the same uniform distribution of attachment. The organizer faces the same conduct cost $\chi$ and recruitment cost $\gamma_1=\Gamma_2\geq0$ for either type. The organizer values a high type's exit more, $\beta_{\mathrm H}>\beta_{\mathrm L}>0$, and that exit imposes at least as much additional social loss, $A_{\mathrm H}\geq A_{\mathrm L}\geq1$.\footnote{In the promotion application, $\beta_t=Vp(\omega_t,\sigma)$. If lost output is the only additional exit loss, $A_t=1+\delta(\omega_t,\sigma)$. With common score noise and $\omega_{\mathrm H}>\omega_{\mathrm L}\geq\omega_0$, both orderings follow from \cref{eq:promotion:gross-benefit,eq:promotion:output-loss}.}

Write $B_t=(1-\rho)\beta_t-\chi$ for the net return to conduct against type $t$. At each protection level $\rho$, let $\afront_t(\rho)$ be the smallest linkage share at which the organizer acts alone against this type. For $\rho>0$, \Cref{prop:link:minimum} compares the first recruit's cost with the gain from recruiting her under the bounded payoffs in \Cref{prop:app:capped}. The threshold is zero if $B_t\leq0$. It is also zero at $\rho=0$, when neither coalition faces an expected sanction. Both types face positive conduct below the cap at every linkage share whenever
\begin{equation}
0<B_{\mathrm L}<B_{\mathrm H}<\rho\lambda/2.
\label{eq:supp:hetero:interiority}
\end{equation}
In this region, substituting $B_t$ for $\widetilde\beta$ in \cref{eq:link:alpha-bar} gives the threshold for each type.

\Needspace{4\baselineskip}
\begin{corollary}
\label{cor:supp:hetero-thresholds}
For every $\rho\in[0,1]$, $0\leq\afront_{\mathrm L}(\rho)\leq\afront_{\mathrm H}(\rho)\leq1$. Type $t$ faces recruitment below its threshold and the solo option at or above it. Under \cref{eq:supp:hetero:interiority}, the condition $0<\gamma_1<B_{\mathrm L}^2/(2\rho\lambda)$ gives
\begin{equation}
0<\afront_{\mathrm L}(\rho)<\afront_{\mathrm H}(\rho)<1.
\label{eq:supp:hetero:ordered}
\end{equation}
\end{corollary}

A common policy can prevent recruitment against both types, against the low type alone, or against neither. At any fixed share, a pair chooses weakly more conduct than the organizer alone. Increasing the value of exit raises the pair's optimized payoff by at least as much as it raises the solo payoff. Whenever recruiting is strictly more profitable than acting alone against the low type, it is also strictly more profitable against the high type.

\paragraph{Choosing linkage when the target type is unknown.}

Let $\ell_t(\alpha,\rho)$ denote social loss in \cref{eq:supp:design:loss} when the target is type $t$. It uses the type's exit loss $A_t-1$ and the coalition and conduct the organizer chooses at that type's return $B_t$. The institution minimizes expected loss
\[
\mathcal L(\alpha,\rho)=(1-\pi)\ell_{\mathrm L}(\alpha,\rho)+\pi\ell_{\mathrm H}(\alpha,\rho)
\]
over $[0,1]^2$. Expected loss counts the common policy costs once because the weights sum to one. The proofs appear in \Cref{supp:proofs:heterogeneous}.

\begin{proposition}
\label{prop:supp:hetero-candidates}
An optimal common policy exists, and every optimum satisfies $\alpha\leq\afront_{\mathrm H}(\rho)$. Fix $\rho$ satisfying \cref{eq:supp:hetero:interiority,eq:supp:hetero:ordered}. Write $\afront_t=\afront_t(\rho)$ at this protection level. The coalition sizes $(n_{\mathrm L},n_{\mathrm H})$ are
\[
(2,2)\text{ on }[0,\afront_{\mathrm L}),\quad
(1,2)\text{ on }[\afront_{\mathrm L},\afront_{\mathrm H}),\quad
(1,1)\text{ on }[\afront_{\mathrm H},1].
\]
If expected loss is strictly convex in linkage within each of the first two regimes, every optimal linkage share at this $\rho$ belongs to
\begin{equation}
\{0,\widehat\alpha_{22}(\rho),\afront_{\mathrm L},\widehat\alpha_{12}(\rho),\afront_{\mathrm H}\}.
\label{eq:supp:hetero:candidates}
\end{equation}
Here $\widehat\alpha_{22}$ and $\widehat\alpha_{12}$ denote stationary points strictly inside the first and second regimes, respectively. Include each only if it exists. A sufficient condition for strict convexity is $\eta_{2,\mathrm H}(0)\leq2/3$, where $\eta_{2,\mathrm H}(0)$ is the pair's conduct against the high type at zero linkage and the given $\rho$.
\end{proposition}

At either threshold the organizer acts alone against the type whose threshold she has reached. Use that type's solo loss, including the saving on recruitment, when comparing the candidates. To choose protection and linkage jointly, compare the lowest attainable losses across protection levels. Where the interiority, threshold ordering, or convexity conditions fail, evaluate the loss using the bounded payoffs and the coalition they select at each share.

\paragraph{When prevention against one type is optimal.}

To examine how the frequency of the high type affects policy, hold enforcement, the remaining primitives, and the nonempty compact feasible set $\mathcal Z\subseteq[0,1]^2$ fixed as $\pi$ varies. A policy $z=(\alpha,\rho)$ is \emph{selective} if it prevents recruitment against the low type alone. These policies form the set
\[
\mathcal S=\{z\in\mathcal Z \mid \afront_{\mathrm L}(\rho)\leq\alpha<\afront_{\mathrm H}(\rho)\}.
\]
Suppose $\mathcal S$ and its complement in $\mathcal Z$ are both nonempty. Define the low-type loss penalty outside $\mathcal S$ and the high-type loss range as
\begin{align}
g_{\mathrm L}&=\inf_{\mathcal Z\setminus\mathcal S}\ell_{\mathrm L}-\min_{\mathcal Z}\ell_{\mathrm L},\label{eq:supp:hetero:gap}\\
d_{\mathrm H}&=\sup_{\mathcal Z}\ell_{\mathrm H}-\inf_{\mathcal Z}\ell_{\mathrm H}.\label{eq:supp:hetero:range}
\end{align}

\begin{proposition}
\label{prop:supp:hetero-rare}
If $g_{\mathrm L}>0$ and $0<\pi<g_{\mathrm L}/(g_{\mathrm L}+d_{\mathrm H})$, every optimal common policy on $\mathcal Z$ is selective.
\end{proposition}

When $g_{\mathrm L}>0$, every policy outside $\mathcal S$ increases low-type loss by at least $g_{\mathrm L}$ relative to its minimum. If high types are sufficiently rare, even the largest feasible reduction in high-type loss cannot offset that increase in expected loss. The bound on $\pi$ can be conservative because it uses the high type's entire loss range.

\begin{corollary}
\label{cor:supp:hetero-composition}
Fix a selective policy $z^S$ and a feasible policy $z^F$ preventing recruitment against both types. Write $d_t^F=\ell_t(z^F)-\ell_t(z^S)$ and suppose $d_{\mathrm L}^F>0>d_{\mathrm H}^F$. Holding these policies and other primitives fixed, $z^F$ has lower expected loss if and only if
\[
\pi>\pi^*=\frac{d_{\mathrm L}^F}{d_{\mathrm L}^F-d_{\mathrm H}^F}.
\]
The selective policy has lower loss below the cutoff, with indifference at equality.
\end{corollary}

A larger reduction in high-type loss lowers the share of high types needed for the common policy that prevents recruitment against both types to be preferred, holding the low-type loss difference fixed. The comparison concerns the two specified policies.


\section{Alternative cost assumptions and scope}
\label{supp:scope}

\subsection{Concave real conduct costs}
\label{sec:general:costs}

Suppose a participant who contributes $x$ incurs real cost $c(x)=\chi x-\xi x^2/2$, with $\xi>0$. The restriction $\chi\geq\xi\overline\eta$, where $\overline\eta$ is the cap on total conduct, keeps real cost nonnegative and nondecreasing. Concentrating a positive total on one person minimizes real cost because the marginal real cost of conduct falls as her contribution rises. Adding quadratic individual accountability gives each participant a combined cost of $\chi x+(\kappa-\xi)x^2/2$. If $\kappa>\xi$, equal division uniquely minimizes this combined cost and the interior comparisons in \Cref{prop:general:generality} apply.

If $\kappa=\xi$, every allocation of a fixed total costs the same. If $\kappa<\xi$, concentration minimizes combined cost. In both cases, the organizer can attain the group's best payoff before recruitment costs by supplying the entire total herself. She acts alone under the smaller-coalition tie rule. With $\Lambda>0$ fixed and $\kappa=\Lambda(1-\alpha)$, any share $\alpha\geq\max\{0,1-\xi/\Lambda\}$ suffices to prevent recruitment, including when conduct reaches its cap.

\subsection{Quadratic real conduct costs}
\label{supp:alternative}

Suppose a participant's real cost is $\xi_q\eta_\ell^2/2$, with $\xi_q>0$. Retain full relief and complete-information recruitment. Equal division now saves real resources at any positive total. Full linkage makes the expected sanction independent of how the group divides conduct. The saving in real costs can still make recruitment worthwhile.

With quadratic costs in place of the linear real cost, the net marginal return before quadratic costs is $B_q=(1-\rho)\beta$. The accountability weights still sum to $\Lambda=\rho\lambda$. In the organizer's payoff, the coefficient on the individual quadratic term is $\xi_q+\Lambda(1-\alpha)$ and the coefficient on the pattern term is $\Lambda\alpha$. Write $K_q=\xi_q+\Lambda$ for their sum. The fraction $\Lambda\alpha/K_q$ applies to the pattern. The benchmark formulas for private choices and payoffs apply with $K_q$ in place of $\Lambda$ and $\Lambda\alpha/K_q$ in place of $\alpha$. Social loss includes the real conduct cost $\xi_q\eta^2/(2n)$ under equal division, even at full linkage.

\begin{proposition}
\label{prop:supp:alternative-linkage}
Suppose $N=2$, $\Lambda>0$, and $0<B_q<K_q/2$. The gross recruitment gain
\begin{equation}
\Delta_1^q(\alpha)=
\frac{B_q^2}{2K_q}\frac{K_q-\Lambda\alpha}{K_q+\Lambda\alpha}
\label{eq:supp:alternative:delta}
\end{equation}
falls strictly from $\Delta_1^q(0)=B_q^2/(2K_q)$ to $\Delta_1^q(1)=B_q^2\xi_q/[2K_q(\xi_q+2\Lambda)]>0$. If $\gamma_1\geq\Delta_1^q(0)$, the organizer acts alone at every linkage share. If $\gamma_1<\Delta_1^q(1)$, she recruits at every share. For $\Delta_1^q(1)\leq\gamma_1<\Delta_1^q(0)$, she recruits below
\begin{equation}
\overline\alpha_q=
\frac{K_q}{\Lambda}\frac{B_q^2-2\gamma_1 K_q}{B_q^2+2\gamma_1 K_q}
\label{eq:supp:alternative:threshold}
\end{equation}
and acts alone at and above it. The threshold equals one at $\gamma_1=\Delta_1^q(1)$.

At an interior threshold, holding $B_q,\Lambda,\gamma_1$ fixed, $\partial\overline\alpha_q/\partial\xi_q$ is positive, zero, or negative as $B_q^2/(2\gamma_1 K_q)$ is greater than, equal to, or less than $1+\sqrt{2}$.
\end{proposition}

Increasing $\xi_q$ raises the saving from sharing any fixed total but reduces the total the group chooses. Which effect is larger determines whether prevention requires more or less linkage. \Cref{supp:proof:alternative-linkage} derives the threshold. When conduct reaches its cap, the same individual and pattern cost coefficients enter the bounded payoff in \Cref{prop:app:capped}.

\subsection{Fixed initiation costs}
\label{supp:initiation}

Return to linear real costs and suppose the organizer must pay $\phi>0$ to initiate harassment, whatever the coalition size or positive intensity. Inaction gives her zero, and she chooses it when indifferent. Write $\Pi_n^c$ for her benchmark payoff at size $n$, net of recruitment costs and before the initiation cost. \Cref{prop:app:capped} covers interior conduct, the conduct cap, and zero accountability.

\begin{proposition}
\label{prop:supp:initiation}
With the common initiation cost $\phi$, the organizer obtains
\begin{equation}
\Pi^{\mathrm{init}}=\max\bigl\{0,\max_n\Pi_n^c-\phi\bigr\}.
\label{eq:supp:initiation:value}
\end{equation}
Harassment occurs exactly when $\max_n\Pi_n^c>\phi$. Conditional on initiation, coalition size, total conduct, and its allocation follow the benchmark. At fixed reporting access, relief, enforcement scale, and remaining primitives, linkage weakly reduces the highest private value before initiation costs. Once inaction is selected, it remains optimal at every higher linkage share.
\end{proposition}

Linkage leaves the payoff from acting alone unchanged. A solo campaign worth more than $\phi$ survives any increase in linkage. If the solo payoff is at most $\phi$, linkage stops harassment once even the best recruiting group earns no more than $\phi$ before paying the initiation cost. The proof is in \Cref{supp:proof:initiation}.

\subsection{Scope and interpretation}
\label{supp:boundaries}
\label{sec:implications:scope}

In the main model, $n$ counts people in a coalition and $\ell$ indexes their contributions. The same cost comparison can describe dividing conduct across separately assessed incidents, channels, or venues if unit-specific costs and cumulative pattern costs have the specified form. In that interpretation, $n$ counts separately assessed units and $\Gamma_n$ is the cost of using them. Voluntary participation and recruitment contracts apply when the units are people.

Intensity $\eta$ measures total harassment during one period. Under uniform attachment, an exposed target who receives no relief leaves with probability $\eta$. If a share $\rho$ has protected access and relief succeeds with probability $s$ for those who file, a target facing intensity $\eta$ leaves with unconditional probability $(1-\rho s)\eta$. This probability also gives the expected share of equally exposed targets who leave.\footnote{A continuous-time departure hazard would require a time horizon and a mapping to exit probability. The present target response is a one-period choice.}

If it is harder to establish who organized a larger group, stronger linkage can induce the organizer to add an accomplice. Take $N=3$, $\widetilde\beta=0.2$, $\Lambda=1$, $\Gamma_2=0.010$, and $\Gamma_3=0.031$. Conditional on a usable pair under target-level review, the institution establishes the organizer's responsibility with certainty in a two-person coalition and with probability $1/8$ in a three-person coalition. All other evidence and charging assumptions are as in \Cref{sec:link:attribution}. For each size $n$, replace $\alpha$ by $\alpha p_{\mathrm A}(n)$ in the accountability coefficient $a_n$, where $p_{\mathrm A}(n)$ is the conditional probability of establishing responsibility at that size, and evaluate \cref{eq:core:gross-value}.

At $\alpha=0$, the net payoffs for sizes one, two, and three are $0.020$, $0.030$, and $0.029$, respectively. The organizer hires one accomplice and total exposure is $2/5$. At $\alpha=1/2$, the payoffs in the same order are $60/3000$, $50/3000$, and $67/3000$. Both recruiting groups earn less than before, but the three-person group's payoff falls less. The organizer hires two accomplices and total exposure rises to $8/15$. At full linkage the two recruiting groups earn $0.010$ and $0.017$, respectively, below the unchanged solo payoff of $0.020$.

Applying the recruitment results requires additive exposure, privately verifiable conduct, credible compensation, and the specified evidence technology. Recruitment based solely on shared preferences would require a different account of participation. A reform that changes witness effort or credibility would require a model of the witnesses' responses. \Cref{sec:reporting-choice} changes the target's reporting decision explicitly. The alternative costs examined here change the organizer's incentive to share conduct.

At zero harassment, the selected solo option has no active perpetrator. At positive intensity in the benchmark with linear real conduct costs, the allocation at a given group size is unique when $\kappa>0$. When $\kappa=0$, every division of a given total among the members of a fixed coalition has the same cost. Any permutation of identical accomplices yields the same intensity, corroboration probabilities, and payoffs. The smaller-coalition and lowest-intensity rules govern payoff ties throughout, including the policy thresholds in \Cref{supp:design}.

\section{Numerical illustrations}
\label{supp:numerical}

\paragraph{Numerical examples in the figures.}

\Cref{tab:supp:figure-checks} reports three comparisons with $N=2$ and positive interior conduct. In \Cref{fig:linkage}, the linkage share varies at $\widetilde\beta=0.3$, $\Lambda=1$, and $\gamma_1=0.015$. In \Cref{fig:severity}, the penalty per finding varies at $\rho=1/2$ and $\alpha=0$, so $\Lambda=\lambda/2$. In \Cref{fig:induced}, individual accountability varies at $\widetilde\beta=0.6$, $\tau=1$, and $\gamma_1=0.02$.

\begin{table}[htbp]
\centering
\caption{Conduct and recruitment in the accountability comparisons}
\label{tab:supp:figure-checks}
\begin{tabular}{@{}lccc@{}}
\toprule
& Solo conduct & Two-person conduct & Two participants selected \\
\midrule
\Cref{fig:linkage} & $0.3$ & $0.6/(1+\alpha)$ & $0\leq\alpha<1/2$ \\
\Cref{fig:severity} & $1/[2(1+\Lambda)]$ & $1/(2+\Lambda)$ & $1<\Lambda<2$ \\
\Cref{fig:induced} & $0.6/(\kappa+1)$ & $1.2/(\kappa+2)$ & $3-\sqrt7<\kappa<3+\sqrt7$ \\
\bottomrule
\end{tabular}
\end{table}

In \Cref{fig:linkage,fig:induced}, the gross recruitment gain is $\widetilde\beta(\eta_2-\eta_1)/2$. At a recruitment threshold, this gain equals $\gamma_1$ and the difference between two-person and solo conduct is $2\gamma_1/\widetilde\beta$. In \Cref{fig:linkage}, exposure approaches $0.4$ as the linkage share rises toward $\alpha=1/2$ and falls to the solo level of $0.3$ at the threshold. In \Cref{fig:induced}, the increase in exposure immediately above the lower threshold and the decrease at the upper threshold both equal $1/15$.

In \Cref{fig:severity}, $\beta=2$, $\chi=1$, $F(\theta)=(3\theta-\theta^2)/2$ and $\gamma_1=1/48$. As shown in \Cref{app:severity:fixed-rule}, the gross gain equals $(\eta_2-\eta_1)/4$. Dividing by the recruitment cost gives $6\Lambda/[(1+\Lambda)(2+\Lambda)]$, which exceeds one exactly when $1<\Lambda<2$. The jump in exposure has magnitude $1/12$ at either threshold.

\Cref{fig:promotion} uses the equal-prize calibration in \Cref{supp:promotion:target-prize:examples}. The target's probability of winning if she stays, $p$, varies from $0.52$ to $0.98$. Over this interval the incumbent earns $0.0125p^2$ if she acts alone and $0.0375p^2-0.01$ if she recruits. Recruiting is more profitable for $p>\sqrt{2/5}$. The target leaves with probability $0.3p$ under solo conduct and $0.7p$ with recruitment. Her overall probabilities of promotion are $p(1-0.3p)$ and $p(1-0.7p)$, respectively. Immediately above the recruitment threshold, her promotion probability drops by $0.4p^2=0.16$, evaluated at the threshold. When an accomplice is available, the incumbent recruits throughout a neighborhood of $p=5/7$, where the target's probability of promotion reaches a local maximum.

\paragraph{Recruitment thresholds with five potential accomplices.}

Set $N=6$, $\widetilde\beta=0.6$, $\tau=1$, and $\Gamma_n=0.008(n-1)$. A group of size $n$ chooses $\eta_n=0.6n/(\kappa+n)$ and earns $\widetilde\beta\eta_n/2-\Gamma_n$. For the $r$th recruit, $r=1,\ldots,5$, the organizer is indifferent between sizes $r$ and $r+1$ when $(\kappa+r)(\kappa+r+1)=22.5\kappa$. This equation has roots
\[
\kappa_r^\pm=(43-4r\pm\sqrt{1849-360r})/4.
\]
Adding the $r$th recruit increases the organizer's payoff strictly between the two roots in the corresponding row of \Cref{tab:supp:staircase}.

\begin{table}[htbp]
\centering

\caption{Recruitment thresholds in the six-person calibration}
\label{tab:supp:staircase}
\begin{tabular}{@{}ccc@{}}
\toprule
Coalitions tied
&
Lower threshold $\kappa_r^-$
&
Upper threshold $\kappa_r^+$
\\
\midrule
$1$ and $2$ & $0.103$ & $19.397$ \\
$2$ and $3$ & $0.350$ & $17.150$ \\
$3$ and $4$ & $0.817$ & $14.683$ \\
$4$ and $5$ & $1.694$ & $11.806$ \\
$5$ and $6$ & $4.000$ & $7.500$ \\
\bottomrule
\end{tabular}
\end{table}

As $\kappa$ increases, the organizer adds a participant immediately above each lower threshold and drops one at each upper threshold. She selects the smaller group at equality. All six participate for $4<\kappa<7.5$, and five participate at either endpoint. Each switch changes exposure by $2(0.008)/0.6=2/75$ in absolute value. Between switches, exposure falls with $\kappa$.

\subsection{Optimal linkage at fixed protection and enforcement}
\label{supp:numerical:policy}

Set $N=2$, $\rho=0.5$, $\lambda=2$, $\beta=0.8$, $\chi=0.1$, $A=1.5$, $\gamma_1=0.015$, $\upsilon=0.005$, and $\psi=0.5$. These values reproduce the conduct and recruitment choices in \Cref{fig:linkage}. Subtracting the common reporting and enforcement cost $C_0=\mu/8+2\nu$ from \cref{eq:supp:design:loss} gives
\[
\mathcal L_n(\alpha)-C_0
=0.85\eta_n-0.25\eta_n^2+\Gamma_n+0.005\alpha+0.25\alpha^2.
\]
Where the organizer recruits, conduct satisfies $\eta_2\leq0.6<2/3$ and loss is strictly convex in linkage by \Cref{prop:supp:design-policy}. The unique stationary point solves $0.005+0.5\alpha=0.51/(1+\alpha)^2-0.18/(1+\alpha)^3$, which gives $\widehat\alpha_2\simeq0.38584$. The second derivative there is $0.73683$ to five decimals. As \Cref{tab:supp:policy-check} shows, preventing recruitment at $\alpha=0.5$ yields lower social loss than the best policy that permits recruitment.

\begin{table}[htbp]
\centering
\caption{Conduct and loss at fixed protection and enforcement}
\label{tab:supp:policy-check}
\small
\begin{tabular}{@{}>{\raggedright\arraybackslash}p{0.45\textwidth}ccc@{}}
\toprule
Policy or limit
&
Coalition
&
Conduct
&
Loss net of $C_0$
\\
\midrule
Zero linkage, $\alpha=0$
& $2$ & $0.60000$ & $0.43500$ \\[4pt]
Best choice with recruitment,
$\alpha\simeq0.38584$
& $2$ & $0.43295$ & $0.37529$ \\[4pt]
Recruitment prevention, $\alpha=0.5$
& $1$ & $0.30000$ & $0.29750$ \\
\midrule
Two-person limit, $\alpha\uparrow0.5$
& $2$ & $0.40000$ & $0.38000$ \\
\bottomrule
\end{tabular}
\end{table}

At $\alpha=0.5$, the loss attributable to conduct falls by $0.0675$ and real recruitment cost falls by $0.015$ relative to the left limit. In the higher-cost comparison in \Cref{sec:policy:welfare}, setting $\psi=2$ adds $(2-0.5)(0.5)^2/2=0.1875$ at the threshold and adds zero at $\alpha=0$.

\paragraph{When loss is convex in linkage.}

Set $N=2$, $\rho=0.5$, $\lambda=2$, $\beta=0.9$, $\chi=0$, $A=1$, and $\gamma_1=0.01$. These values give $B=0.45$, $\Lambda=1$, and $\eta_2=0.9/(1+\alpha)$. At zero linkage the gross recruitment gain of $0.10125$ exceeds the cost of $0.01$. Because the gain is continuous in linkage, the organizer also recruits at small positive shares. By \cref{eq:supp:design:alpha-second}, the second derivative of loss with respect to linkage at zero equals
\[
\psi+0.9[1-1.5(0.9)]=\psi-0.315 .
\]
For $\psi=0.01$, the second derivative is $-0.305$ at zero and stays negative for small positive linkage shares. Raising $\psi$ to $0.4$ makes the second derivative at zero positive, $0.085$, even though conduct exceeds $2/3$. The conduct bound in \Cref{prop:supp:design-policy} suffices for strict convexity. Above that bound, loss can have positive or negative curvature depending on the cost of linkage. \Cref{prop:supp:design-global} establishes existence of an optimal policy in either case.

\section{Proofs for the supplement}
\label{supp:proofs}



\subsection{The cost of extending reporting protection}
\label{supp:proof:reporting-access}

\begin{proof}[Proof of \Cref{prop:supp:reporting-access}]
A worker can report under protection exactly when $\xi\leq\varsigma$, an event with probability $H(\varsigma)$. Positive density makes $H$ a strictly increasing bijection from its support onto $[0,1]$. For $0<\rho<1$, the chain rule gives $\mathcal C_R'(\rho)=C_R'(\xi)/h(\xi)\geq0$ at $\xi=H^{-1}(\rho)$. Because $H^{-1}$ is increasing, the marginal cost of protection is nondecreasing in $\rho$ exactly when the ratio is nondecreasing in $\xi$. Continuity extends convexity to the endpoints.

\end{proof}




\subsection{Recruitment as target quality rises}
\label{app:proof:promotion}

\begin{proof}[Proof of \Cref{prop:promotion:selection}]
Write $b=\widetilde\beta$ and $a_n=\tau+\kappa/n$. Higher target quality raises the probability $p$ of winning promotion. By \cref{eq:promotion:net-benefit}, this raises the organizer's net return $b$. By \Cref{prop:app:capped}, $\eta_n^c(b)=\min\{1,\max\{0,b/a_n\}\}$ weakly increases in $b$ and $n$ and strictly increases in $b$ whenever conduct is positive and below the cap. The derivative of the maximized payoff $\Pi_n^c$ with respect to $b$ equals $\eta_n^c$, including at the cap. For $m>n$, the derivative is weakly larger at size $m$. Thus, a rise in $b$ weakly increases the payoff advantage of $m$ over $n$. When the organizer chooses $m$, she strictly prefers it to every smaller size by the tie rule. She retains that preference at higher $b$. Both her chosen size and total intensity are weakly increasing in $b$.

Consider a positive return at which the organizer chooses $n$ and switches to $m>n$ immediately to the right. The two sizes give the same payoff at the threshold. If size $n$ were at the conduct cap, both sizes would stay at the cap as $b$ rose and their payoff difference would remain zero. The tie rule would preclude the switch. Thus, the smaller coalition is below the cap, and $a_m<a_n$ implies strictly higher intensity for the larger coalition at the threshold. Because intensity is continuous at each fixed size, the switch causes an upward jump immediately above the threshold. The interior minimum share in \cref{eq:link:alpha-bar} strictly increases in $b$ by \Cref{prop:link:minimum}.
\end{proof}


\subsection{Quality among departing and retained workers}
\label{app:proof:retention}

\begin{proof}[Proof of \Cref{prop:promotion:retention}]
By \Cref{prop:promotion:selection}, exit probability weakly increases with target quality. If $\kappa=0$, the organizer acts alone and solo intensity remains weakly increasing in the net return by \Cref{prop:app:capped}. If $\rho=1$, exit is constant. When exit probabilities vary across types, their mean satisfies $0<\bar e<1$. Relative to its population weight, a type receives weights $e^*(\omega)/\bar e$ and $(1-e^*(\omega))/(1-\bar e)$ among leavers and stayers, respectively. Subtracting the two conditional means gives \cref{eq:promotion:quality-gap}. For an independent draw $\omega'$, twice the covariance is
\[
\E[(\omega-\omega')(e^*(\omega)-e^*(\omega'))].
\]
The integrand is nonnegative and is positive when the exit probabilities differ, an event of positive probability. The finite first moment guarantees that the covariance exists because the exit probabilities are bounded. A strictly positive covariance puts mean quality among leavers above mean quality among stayers. Population mean quality lies strictly between the two group means because both groups have positive mass.
\end{proof}

The productive loss conditional on exit also increases with target quality. From \cref{eq:promotion:output-loss}, $\partial\delta/\partial\omega =p(\omega,\sigma)+(\omega-\omega_0)\partial p/\partial\omega>0$ on the relevant support. Because exit probability rises weakly with quality, the departing population gives more weight to targets whose exit costs more output.



\subsubsection{Linkage and departures in the promotion contest}
\label{supp:proof:quality-linkage}

\begin{proof}[Proof of \Cref{cor:supp:quality-linkage}]
With the net return fixed, \cref{eq:supp:promotion:exit} makes $e_n$ and $d_n$ nonnegative multiples of $1/a_n=n/\{\Lambda[1+\alpha(n-1)]\}$. This factor weakly decreases with linkage at fixed size and weakly increases with size at fixed linkage. Stronger linkage also weakly reduces the organizer's chosen coalition size by \Cref{prop:link:linkage}. Thus, both the exit probability $e_n$ and the cost adjustment $d_n$ weakly fall in equilibrium. For an interior prevention share, \cref{eq:link:alpha-bar} is strictly increasing in the positive net return. That return rises with $p$, which increases with quality and decreases with score noise for $\omega>\omega_0$.
\end{proof}

\subsubsection{The target's incentive to stay for promotion}
\label{supp:proof:target-prize}

\begin{proof}[Proof of \Cref{prop:supp:target-prize}]
Expected accountability is unchanged because the target still reports with probability $\rho$ at every positive intensity. The new exit benefit enters only the organizer's payoff. The recruits face the same conduct incentives as before, and the contracts in \Cref{app:recruitment} still implement the joint optimum.

The target's exit probability in \cref{eq:supp:target-prize:exit} gives the organizer's payoff at a fixed size before recruitment costs. This payoff is the larger of $-\chi\eta-a_n\eta^2/2$ and $b\eta-a_n\eta^2/2-H$. Maximizing each of these two expressions gives the stated value. A positive campaign payoff requires $\eta>h$ because conduct at or below that cutoff produces no exit benefit. When harassment induces exit, subtracting the common $H$ preserves the benchmark ranking of coalition sizes. The organizer can choose inaction at size one and does so when the best campaign also pays zero. If $h\geq1$, no feasible conduct induces exit.

At fixed $p$, stronger linkage leaves $H$ unchanged and weakly raises $a_n$ at every size. Thus, the largest benchmark payoff weakly falls as linkage rises. If the organizer starts a campaign, she chooses the benchmark size and intensity. Both choices weakly decrease with linkage, including at the cap, by \Cref{prop:link:linkage}. Exit probability weakly falls with the reduction in intensity. Once inaction is optimal, it remains so at higher linkage. The tie rule selects the solo option at full linkage. If $\Lambda=0$, all sizes have the same gross cost and the organizer selects the solo option at every share.

To examine an increase in promotion prospects, write $x=\eta_n^c=b/a_n$ on the interval where every coalition chooses positive conduct below the cap. If the organizer initiates harassment with $n$ participants, her payoff is
\[
Q_n=\tfrac12 a_nx^2-(a_nx+\chi)h-\Gamma_n .
\]
If $Q_n>0$, nonnegative costs imply $x>2h$. Differentiation gives $Q_n'(p)=c_\rho V(x-2h)>0$ wherever profit is positive. Once $Q_n$ is positive, it cannot fall to zero as $p$ increases within the interval. The inequality $x=(c_\rho Vp-\chi)/a_n>2V_Tp$ implies $c_\rho V/a_n>2V_T$. Thus, $e_n=c_\rho(x-h)$ rises strictly with $p$. After initiation, subtracting the common $H$ preserves the benchmark group, whose size weakly increases with $p$ by \Cref{prop:promotion:selection}. At a recruitment threshold, the larger group raises conduct immediately above the threshold. Because the target's cutoff $h$ is continuous there, exit probability also jumps upward.

The exit probability $e_n=c_\rho[(c_\rho V/a_n-V_T)p-\chi/a_n]$ is affine in $p$ and has the same intercept $-d_n$ as benchmark exit. The affine-exit argument in \Cref{app:proof:meritocracy} gives the stated precision test and the drop in output when exit jumps. For a fixed group running a profitable campaign at the cap, substituting $e_n=c_\rho(1-V_Tp)$ in \cref{eq:supp:promotion:Y} gives \cref{eq:supp:target-prize:capped-output}.
\end{proof}

\subsection{Recruitment with private participation costs}
\label{supp:proofs:recruitment}

\subsubsection{Recruitment and payments under private costs}
\label{supp:proof:private-recruitment}

\begin{proof}[Proof of \Cref{prop:supp:private-recruitment}]
Fix the other workers' reports. Let $I(z)$ be a worker's recruitment probability and $P(z)$ her expected participation payment when she reports $z$. An unselected worker receives zero. Reimbursement exactly covers her direct conduct costs in the assigned continuation, even if she misreports her type. A type $z$ who reports truthfully earns $u(z)=P(z)-zI(z)$. Truthful reporting requires $I$ to be weakly decreasing and gives the single-parameter envelope $u(z)=u(\overline z)+\int_z^{\overline z}I(t)\,\dd t$. Integrating over $z$ and exchanging the integrals gives
\[
\E[P(z)]=\E[zI(z)]+\int_{\underline z}^{\overline z}F_z(t)I(t)\,\dd t+u(\overline z)
=\E[v(z)I(z)]+u(\overline z).
\]
Because workers' costs are independent, the distribution $F_z$ is the same for every vector of other truthful reports. Voluntary participation requires $u(\overline z)\geq0$. Thus, expected gross conduct value less coordination and virtual participation costs bounds the organizer's expected payoff from above.

For a given number $m$ of recruits, regularity ensures that the $m$ lowest reports have the smallest virtual costs. The $r$th recruit adds $\Delta_r-(C_{r+1}-C_r)-v(z_{(r)})$. The increments weakly decrease with recruit rank. Thus, hiring exactly the recruits with positive increments maximizes virtual surplus and selects the smaller coalition at equality. This gives \cref{eq:supp:procurement:rule}. A selected worker remains selected if she lowers her report because doing so strictly increases the value of every group containing her relative to every group that excludes her.

If the organizer selects a worker at some report, her cutoff is the supremum of the reports at which she is selected, at most $\overline z$. A selected worker receives this cutoff as her participation payment. She earns nonnegative rent below it and zero at equality. A worker with cost above the cutoff would lose by reporting a lower cost to obtain the assignment. A worker who is never selected receives zero. Truthful reporting and voluntary participation follow even at the cutoff and under the fixed priority rule. A worker with the highest possible cost earns zero rent even if the organizer selects her at every report. These payments attain the envelope bound together with the equal-share assignments in \Cref{prop:core:fragmentation}. The transfer in \cref{eq:supp:procurement:transfer} implements each assignment.

\end{proof}

\subsubsection{Accountability thresholds under private costs}
\label{supp:proof:private-induced}

\begin{proof}[Proof of \Cref{prop:supp:private-induced}]
With one possible recruit, \cref{eq:supp:procurement:rule} gives $m^*=1$ exactly when $\Delta_1>C_2+v(z)$. Strict monotonicity and continuity of $v$ give the cost cutoff for recruitment. The probability at each endpoint follows because $F_z$ has no atoms. By \Cref{prop:core:induced}, $\Delta_1$ rises strictly to its maximum at $\sqrt{2}\tau$ and then falls strictly. It approaches zero as $\kappa$ tends to zero or infinity. Recruitment probability weakly rises and then weakly falls with $\kappa$, strictly when the cutoff lies inside the support. It is positive at some $\kappa$ exactly when the maximum gain exceeds $C_2+v(\underline z)$.

For a given type, apply the same two-threshold comparison with recruitment cost $C_2+v(z)$. By \cref{eq:core:eta-n,eq:core:delta}, $\eta_2-\eta_1=2\Delta_1/\widetilde\beta$, which gives the common jump magnitude at the two crossings. If $P(\kappa)$ denotes the recruitment probability, average conduct is $\eta_1(\kappa)+P(\kappa)[\eta_2(\kappa)-\eta_1(\kappa)]$. Average conduct remains continuous even where individual types switch because both fixed-size conduct levels and $P(\kappa)$ are continuous.

\end{proof}


\subsection{Institutional design}
\label{supp:proofs:design}

\begin{proof}[Proof of \Cref{lem:supp:false}]
In a background investigation, both records contain a spurious trace with probability $\epsilon^2$ by independence. Conditional on both traces occurring, the two names match with probability $1/J$. Linkage also accepts pairs with different names. Multiplying the probability of those additional pairs by the linkage share $\alpha$ and the loss $\ell_0$ per finding gives the additional expected loss.
\end{proof}


\begin{proof}[Proof of \Cref{prop:supp:design-wedge}]
The derivative of \cref{eq:supp:design:loss} with respect to conduct is $M(\eta,\rho)\geq0$ on $[0,1]$. Positive interior conduct requires $B>0$, which implies $\rho<1$. It follows that $M>0$ for $\eta<1$. Thus, raising interior conduct raises loss even before adding the larger coalition's nonnegative recruitment cost increment $\gamma_n$.
\end{proof}


\begin{proof}[Proof of \Cref{prop:supp:design-policy}]
Taking log derivatives of $\eta_n=Bn/(\rho\lambda m_n)$ gives
\[
\frac{1}{\eta_n}(\eta_{n,\alpha},\eta_{n,\lambda},\eta_{n,\rho})
=-\left(\frac{n-1}{m_n},\frac1\lambda,\frac{\beta}{B}+\frac1\rho\right).
\]
In \cref{eq:supp:design:loss}, each policy change affects loss through $M\,\dd\eta_n$, and protection also confers the direct benefit $h_A(\eta_n)\,\dd\rho$. Adding the derivatives of policy costs gives the three first-order conditions.

Differentiating the linkage derivative once more, using $M_\eta=-(1-\rho)$, gives
\begin{equation}
\mathcal L_{n,\alpha\alpha}
=\psi+\frac{(n-1)^2\eta_n}{m_n^2}
\bigl[2(1-\rho)A+2\chi-3(1-\rho)\eta_n\bigr].
\label{eq:supp:design:alpha-second}
\end{equation}
The bracket is nonnegative when $\eta_n\leq2/3$ because $A\geq1$ and $\chi\geq0$. Thus, $\psi>0$ gives strict convexity. When $n=1$, only the strictly increasing linkage cost varies with $\alpha$.
\end{proof}


\begin{proof}[Proof of \Cref{cor:supp:design-mix}]
Substitute $M\eta_n=\nu\lambda^2$ from \cref{eq:supp:design:foc-lambda} into the other two policy conditions. To determine how the optimal linkage share changes with costs and benefits at fixed coalition size, protection, and enforcement, let $F=\upsilon+\psi\alpha-(n-1)M\eta_n/m_n$. At the conditional minimum, $F=0$ and $F_\alpha=\mathcal L_{n,\alpha\alpha}>0$. For any parameter $t$ under comparison, implicit differentiation gives $\partial_t\widehat\alpha=-F_t/F_\alpha$. Here $F_\upsilon=1$, $F_\psi=\widehat\alpha$, and $F_A=-(n-1)(1-\rho)\eta_n/m_n<0$. The benefit parameter enters through
\[
\partial_\beta(M\eta_n)=\frac{(1-\rho)\eta_n}{B}
\bigl[(1-\rho)(A-2\eta_n)+\chi\bigr],
\]
where $\partial_\beta\eta_n=(1-\rho)\eta_n/B$. A positive bracket gives $F_\beta<0$. The bracket is positive for $\eta_n<1/2$. At $\eta_n=1/2$, it is positive precisely when $A>1$ or $\chi>0$.
\end{proof}

\subsection{Existence of an optimal policy and the choice of protection}
\label{supp:proof:design-global}

\begin{proof}[Proof of \Cref{prop:supp:design-global}]
For fixed policy $\mathbf p$, \Cref{prop:app:capped} shows that the lowest privately optimal conduct at each size weakly increases with $n$ because $a_n=\rho\lambda m_n/n$ weakly decreases with $n$. This includes zero accountability and binding conduct caps. Recruitment cost $\Gamma_n$ weakly increases with size, and the loss from conduct weakly increases with intensity because $M\geq0$ on $[0,1]$. Thus, the smallest maximizing coalition and its lowest privately optimal conduct minimize institutional loss among the organizer's optima. This also covers the ties at $B=a_n=0$.

Take any sequence $\mathbf p_k\to\mathbf p$ and a subsequence along which selected loss converges to its lower limit. Because there are finitely many sizes and conduct lies in $[0,1]$, a further subsequence has constant size and convergent conduct. Each private payoff is continuous in policy and conduct. Thus, the limiting choice earns at least the payoff of every feasible alternative at $\mathbf p$. The limiting choice is privately optimal there. Social loss in \cref{eq:supp:design:loss} is continuous in policy and conduct for that size. At $\mathbf p$, the tie rule selects the lowest loss among private optima. Hence, selected loss is at most the subsequence limit. This proves lower semicontinuity. A minimum exists because $\mathcal P$ is compact.

By \Cref{app:robustness:no-harassment}, the organizer chooses zero conduct exactly when $B\leq0$, equivalently $\rho\geq\rho^0$. Only policy costs remain in that case, and $(\rho^0,0,0)$ minimizes them. If $\beta\leq\chi$, this gives zero loss, the global lower bound. If $\beta>\chi$, every policy with $\rho=0$ induces capped solo conduct. The cheapest such policy is $(0,0,0)$. For sufficiently small $h>0$, $(h,0,0)$ preserves capped solo conduct and changes loss by $-(A-1/2)h+\mu h^2/2<0$. For $N=2$, \Cref{prop:supp:design-frontier} rules out policies above the minimum linkage share that prevents recruitment. Thus, the global minimum is the lesser of the infimum over the recruitment region and the infimum along the threshold. The full policy set attains this value even if one region fails to attain its own infimum. We take $\inf\varnothing=+\infty$.
\end{proof}


\subsection{Common policy across target types}
\label{supp:proofs:heterogeneous}


\begin{proof}[Proof of \Cref{cor:supp:hetero-thresholds}]
At $\rho=0$, both thresholds vanish because all sizes have the same gross payoff and the tie rule favors acting alone. For $\rho>0$, apply \Cref{prop:link:minimum} at each $B_t$. The solo and pair coefficients are $a_1=\rho\lambda>0$ and $a_2=\rho\lambda(1+\alpha)/2>0$. Each size has a unique conduct optimum. The envelope theorem gives the derivative of the gross recruitment gain with respect to $B$ as $\eta_2^c-\eta_1^c\geq0$ by \Cref{prop:app:capped}, including when either size reaches the cap. Because $B_{\mathrm H}\geq B_{\mathrm L}$ and the recruitment cost is the same for both types, the organizer recruits against the high type whenever she recruits against the low type. For strict ordering, the stated bound on $\gamma_1$ makes both thresholds interior. At fixed $\rho\lambda\gamma_1>0$, the interior threshold in \cref{eq:link:alpha-bar} is strictly increasing in $B>0$, which gives \cref{eq:supp:hetero:ordered}.
\end{proof}


\begin{proof}[Proof of \Cref{prop:supp:hetero-candidates}]
By the argument in \Cref{supp:proof:design-global}, each type's loss $\ell_t$ is lower semicontinuous. Their weighted sum attains a minimum on the compact set $[0,1]^2$. Above $\afront_{\mathrm H}$ the organizer chooses the solo option against either type, including zero conduct when applicable. Moving to $\afront_{\mathrm H}$ leaves both outcomes unchanged and saves linkage cost.

At the indicated $\rho$, \Cref{cor:supp:hetero-thresholds} gives the three regimes, including their endpoints. Equilibrium loss is smooth inside each regime. At each threshold, the organizer acts alone against the type whose threshold she reaches. By \Cref{prop:supp:design-wedge}, this reduces loss for that type, and the other type's loss is continuous there. Expected loss at either threshold includes this reduction. Strict convexity permits at most one stationary point in each of the first two open intervals. Together with the endpoints, these points give the candidates in \cref{eq:supp:hetero:candidates}. For the sufficient convexity condition, $\eta_{2,\mathrm H}(0)$ bounds conduct for both types and sizes at every $\alpha$. Thus, \Cref{prop:supp:design-policy} gives strict convexity for each type under the stated bound.
\end{proof}


\begin{proof}[Proof of \Cref{prop:supp:hetero-rare}]
By lower semicontinuity and compactness, low-type and expected loss attain their minima on $\mathcal Z$. Let $z_{\mathrm L}$ minimize low-type loss. This policy is selective because $g_{\mathrm L}>0$. The range $d_{\mathrm H}$ is finite by bounded conduct and policy costs. For every $z\in\mathcal Z\setminus\mathcal S$, \cref{eq:supp:hetero:gap,eq:supp:hetero:range} give
\[
\mathcal L(z)-\mathcal L(z_{\mathrm L})\geq(1-\pi)g_{\mathrm L}-\pi d_{\mathrm H}>0
\]
under the stated bound on $\pi$. Thus, every policy minimizing expected loss lies in $\mathcal S$.
\end{proof}


\begin{proof}[Proof of \Cref{cor:supp:hetero-composition}]
The expected-loss difference is $\mathcal L(z^F)-\mathcal L(z^S)=d_{\mathrm L}^F-\pi(d_{\mathrm L}^F-d_{\mathrm H}^F)$. Because $d_{\mathrm L}^F>0>d_{\mathrm H}^F$, the difference decreases strictly in $\pi$ and crosses zero at the stated $\pi^*\in(0,1)$.
\end{proof}


\subsection{Alternative conduct costs and initiation}
\label{supp:proofs:scope}

\subsubsection{Sharing convex conduct costs}
\label{supp:proof:alternative-linkage}

\begin{proof}[Proof of \Cref{prop:supp:alternative-linkage}]
After substituting $K_q$ and $\Lambda\alpha/K_q$ for the benchmark scale and share, the lone organizer and the pair choose $\eta_1=B_q/K_q$ and $\eta_2=2B_q/(K_q+\Lambda\alpha)$. Both are interior by $0<B_q<K_q/2$. Setting $n=1$ in \cref{eq:link:delta-alpha} gives \cref{eq:supp:alternative:delta} directly. This gain is strictly decreasing in $\alpha$. Evaluating it at zero and one gives the stated endpoint cases because the organizer acts alone at equality. Solving $\Delta_1^q(\alpha)=\gamma_1$ gives \cref{eq:supp:alternative:threshold}.

At an interior threshold, $\gamma_1>0$. Set $R=B_q^2/(2\gamma_1K_q)$. Then, $\overline\alpha_q=(K_q/\Lambda)(R-1)/(R+1)$ and $\partial R/\partial K_q=-R/K_q$. Because $\partial K_q/\partial\xi_q=1$,
\[
\frac{\partial\overline\alpha_q}{\partial\xi_q}
=\frac{R^2-2R-1}{\Lambda(R+1)^2}.
\]
The positive root of the numerator is $1+\sqrt{2}$.
\end{proof}

\Needspace{14\baselineskip}
\subsubsection{The decision to initiate harassment}
\label{supp:proof:initiation}

\begin{proof}[Proof of \Cref{prop:supp:initiation}]
If $\widetilde\beta\leq0$, $\max_n\Pi_n^c=0$ and inaction is optimal. If the net return is positive, the marginal payoff at zero conduct before initiation costs is positive for every size. The organizer pays the same $\phi$ at every positive intensity and coalition size. Subtracting it from each size's best positive-conduct payoff preserves the ranking of sizes and the optimal conduct at each size. Comparing the largest such payoff with inaction and selecting zero conduct at equality gives \cref{eq:supp:initiation:value}.

Under equal division, the cost coefficient for a fixed total is $\Lambda[\alpha+(1-\alpha)/n]$. This coefficient weakly increases with linkage for every $n$. Thus, stronger linkage weakly reduces the payoff at every fixed total. Taking the maximum first over feasible totals in $[0,1]$ and then over coalition sizes preserves that ordering.
\end{proof}

\end{document}